\documentclass[a4paper,11pt]{article}
\usepackage{jmehppub}

\usepackage[T1]{fontenc}
\usepackage[utf8]{inputenc}
\usepackage{mathtools}
\usepackage{physics}
\usepackage{dsfont,tensor,mathbbol,mathdots}
\usepackage{graphicx,subcaption}
\usepackage[export]{adjustbox}
\usepackage[dvipsnames,table]{xcolor}
\usepackage[normalem]{ulem}
\usepackage[centertableaux]{ytableau}
\usepackage{sidenotes,comment,booktabs,placeins}
\usepackage{tikz,tikz-3dplot}
\usetikzlibrary{calc,arrows.meta,decorations.markings,decorations.pathmorphing,decorations.pathreplacing,patterns}
\usepackage{setspace}
\colorlet{darkgreen}{green!50!black}

\newcommand{\be}{\begin{equation}}
\newcommand{\ee}{\end{equation}}
\newcommand{\beq}{\begin{equation}}
\newcommand{\eeq}{\end{equation}}

\graphicspath{{Figures/}}

\title{The Single-Trace Structure of the Strongly Coupled Infinite-$N$ BMN Ground State}
\author[a]{Alexander Frenkel}
\affiliation[a]{Simons Center for Geometry and Physics, Stony Brook University, Stony Brook, NY 11794, USA}
\emailAdd{afrenkel@scgp.stonybrook.edu}

\abstract{
We use a combination of the single-trace ansatz, resummation of perturbation theory, and positivity bounds to study the infinite-$N$ ground state of BMN matrix quantum mechanics. We do so by expanding the single-trace data into free cumulants and irreducible vertices, then resumming these basic components individually. We get trustworthy quantitative results (with estimated relative error at or below $0.01$ for many single-trace moments through length 8) through $\lambda/\mu^3 \sim 1$, far outside the estimated radius of convergence of ordinary perturbation theory at $\lambda_\star/\mu^3\simeq 7.915\times 10^{-4}$. The success of the resummation is traced back to a logarithmic branch point at negative coupling at $-\lambda_{\star}/\mu^3$, which along with the strong-coupling singularity appears to dominate much of the analytic structure of the theory. Lastly, we use our resummation to study how the fermionic components of the wavefunction reorganize themselves at strong coupling as they become strongly correlated with the bosonic matrix configuration.

}
\date{}

\begin{document}
\maketitle
\addtocontents{toc}{\protect\setstretch{0.98}}

\section{Introduction}\label{sec:introduction}

Holographic matrix quantum mechanics (MQM) distills the problem of understanding how gravity and string theory emerge from large-$N$ degrees of freedom. The primary models of interest are BFSS~\cite{Banks:1997BFSS} and BMN~\cite{Berenstein:2002BMN}, which are members of the family of Dp-brane holography~\cite{Maldacena:1997AdSCFT,Itzhaki:1998Supergravity} and are dual to $10d$ type IIA superstring theory or $11d$ M-theory depending on the regime we study. BMN, the focus of this paper, is a gauged quantum mechanics of nine bosonic and sixteen fermionic $N\times N$ Hermitian matrices, defined by the Hamiltonian

\be
    \begin{aligned}
    H=N\Tr\Bigg[&
    \frac12 P^iP^i
    +\frac12\left(\frac{\mu}{3}\right)^2\sum_{a=1}^3(X^a)^2
    +\frac12\left(\frac{\mu}{6}\right)^2\sum_{m=4}^9(X^m)^2
    -\frac{i\mu}{8}\psi_\alpha(\gamma^1\gamma^2\gamma^3)_{\alpha\beta}\psi_\beta\\
    &-\frac{\lambda}{4}[X^i,X^j]^2
    -\frac{i\mu\sqrt{\lambda}}{3}\epsilon_{abc}X^aX^bX^c
    +\sqrt{\lambda}\,X^i\psi_\alpha\gamma^i_{\alpha\beta}\psi_\beta
    \Bigg].
    \end{aligned}
    \label{eqn:bmn-hamiltonian}
\ee
The BMN mass deformation preserves maximal supersymmetry and lifts the flat directions of BFSS, rendering the spectrum discrete.
BMN has a rich family of supersymmetric vacua~\cite{Berenstein:2002BMN,Dasgupta:2002Protected} (see a brief recap in \S\ref{sec:strategy}); in this paper we focus on the trivial vacuum around $X^i=0$, although we expect our methods to generalize to the rest as well. In particular, we do \textit{not} expect the ground state we study to approach BFSS at infinite coupling.

A wide variety of approaches have been used to study these models. Lattice Monte Carlo simulations of BFSS have reproduced the supergravity prediction for the energy of the black D0-brane, down to the coefficient of $T^{14/5}$~\cite{Berkowitz:2016Lattice}.
Turning on a small BMN mass lifts the flat directions of BFSS and allows one to push this comparison to still lower temperatures~\cite{Pateloudis:2023Precision}.
At zero temperature Lin and Zheng~\cite{Lin:2025MatrixTheory} applied the matrix bootstrap~\cite{Han:2020Bootstrap,Lin:2023D0Bootstrap} to BFSS at infinite $N$, imposing positivity together with the condition that all sixteen supercharges annihilate the ground state.
Their lower bound on the size of the ground state is already quite close to the low-temperature Monte Carlo estimates.
In the trivial vacuum of planar BMN, supersymmetric localization reduces the computation of an infinite family of ground state correlators to a single Hermitian matrix integral~\cite{Asano:2013Localization,Asano:2018Spherical}.
For example, take one of the six matrices of mass $\mu/6$ and one of the three of mass $\mu/3$.
Localization gives us the \emph{difference} of their second moments at arbitrary coupling, leaving the overall size of the ground state undetermined.
For $SU(2)$ it has recently been possible to compute the BFSS ground state wavefunction itself to high accuracy~\cite{Michel:2026GroundState,Bajaj:2026SU2,Sanjurjo:2026BoundStates}.
\cite{Matos:2026Localisation}, which studies $SU(2)$ BMN specifically using localization-enhanced bootstrap, appeared during the preparation of this work and proved very valuable as an independent check of our approach (see \S\ref{ssec:accuracy}).

In this paper we study the ground state of BMN at infinite $N$ using the medley of techniques 
considered in~\cite{Frenkel:2026Shape}. Therein we applied two distinct approaches to bosonic MQM -- a variational ansatz for the ground state wavefunction with a single trace in the exponent, and resummed quantum perturbation theory. These two independent approaches agreed well, and the variational ansatz furthermore matched spectacularly with precision bootstrap~\cite{Lin:2026Precision}. Surprisingly, while direct Pad\'e resummation became unreliable at strong coupling, \textit{frequency optimized} perturbation theory~\cite{Caswell:1979Oscillator,Seznec:1979Mappings,Stevenson:1981Optimized,Guida:1995Delta,Janke:1995Variational,Kabat:2000Approximations,Hynek:2016Optimized,Morita:2020Critical,Azuma:2023Rotating} continued to give results in remarkable agreement with the variational calculation, all the way to infinite coupling (\S\ref{ssec:analytic-bosonic}).

The BMN wavefunction depends on nine bosonic and eight Grassmann matrices, making it prohibitively expensive to optimize the single-trace ansatz variationally. Here we use the ansatz to decide what to resum -- the individual atomic components of single-trace moments, free cumulants and irreducible vertices~\cite{Speicher:1994Cumulants,Halpern:1999FreeAlgebra,Schwartz:1999Computations,Brezin:1978Planar,Cvitanovic:1982Planar,EbrahimiFard:2024Effective}. To obtain the free cumulant of a word we subtract from its moment all non-crossing products of shorter cumulants. From the cumulant we then subtract the planar trees made out of shorter vertices (\S\ref{ssec:irreducible-vertices}). What is left is an \emph{irreducible vertex}. For a single-trace wavefunction these vertices, with the external legs amputated, are the effective couplings of a matrix integral. We resum the vertices (after computing the single-trace moments through length eight in planar perturbation theory, going up to nine loops for the two-point functions) and put the trees and products back together. Finally we impose the known moments from localization, the supersymmetry Ward identities, and positivity. None of these steps requires the single-trace ansatz to be exact, but we find in \S\ref{ssec:single-trace-test} exactly how powerful the assumption is in its ability to minimize variance for many moment predictions and drastically improve agreement with positivity bounds.

Take the $68$ six-fermion moments of \S\ref{ssec:single-trace-test}. Resumming them directly, we find that our pessimistic estimate of the relative error stays below $0.05$ for only $9$ of them at all $18$ masses we sampled from $\mu=2$ down to $0.1$ ($\lambda=1$). This number rises to $18$ if we resum the free cumulants and to $56$ if we resum the irreducible vertices.

Our choice of expansion parameters is guided by the behavior of the moments at negative coupling. We find from localization that the difference of second moments discussed above has a logarithmic branch point at
\be
    \frac{\lambda}{\mu^3}=-\frac{\lambda_\star}{\mu^3}\simeq -7.915\times 10^{-4},
    \label{eqn:intro-critical-coupling}
\ee
which sets the radius of convergence of its weak coupling expansion. This branch point is accompanied by a qualitative change in the eigenvalue distribution implied by the protected moments (see Fig.~\ref{fig:bmn-negative-edge}). Interestingly, the perturbative coefficients of several \emph{unprotected} observables independently point to nearly the same location (see \S\ref{ssec:analytic-bmn}). It is therefore natural to organize perturbation theory in variables which themselves have a branch point at $-\lambda_\star$. The two we use are
\be
    t=1-\frac{2\mu}{3N}\left\langle\Tr\left[(X^4)^2-(X^1)^2\right]\right\rangle ,
    \qquad \frac{\lambda}{\lambda_\star}=\frac{3\sqrt{3}\,u}{2(1-u)^{3/2}} .
    \label{eqn:intro-protected-coordinate}
\ee
Both run from zero in the free theory to one at infinite coupling. Because $t$ is built from a protected moment, we call it the `protected coordinate.'

Even a low-order polynomial in either variable can capture non-analytic behavior which no finite polynomial in $\lambda$ can reproduce. For the propagators and cubic vertices we expand in $u$. This amounts to frequency optimized perturbation theory, with the frequency fixed by the location of the singularity. The function $u(\lambda)$ has a square root branch point at $-\lambda_\star$, where $u=-2$. Over the whole physical range $0\leq u\leq 1$ the contribution of this singularity is thus exponentially suppressed at high orders (\S\ref{ssec:analytic-resummation}). For the higher vertices we expand in $t$. With fewer perturbative coefficients available, it is particularly useful that even a term linear in $t$ captures the logarithmic form of the singularity. For example, matching the value and slope of the fourth moment of the localization matrix at $-\lambda_\star$ with a linear function of $t$ already accounts for about $92\%$ of the coefficient of its leading non-analytic term (\S\ref{ssec:analytic-bmn}). In \S\ref{ssec:analytic-resummation} we find that using $t$ in place of $u$ for the higher vertices improves our predictions for the fourth, sixth and eighth moments of the localization matrix at $\mu=\lambda=1$.

There is a second singularity right at infinite coupling. As $t$ approaches one, the fourth moment of the localization matrix divided by the square of its second moment approaches $9/4$ with a correction proportional to $\sqrt{1-t}$ (\S\ref{ssec:analytic-infinite}). Even a Pad\'e approximant in $t$ which gets $9/4$ exactly right will miss the infinite slope. The fourth moment itself is a linear combination of four single-trace moments of the BMN matrices~\eqref{eqn:protected-moments}. We can impose this combination exactly, but localization does not tell us how the singularity is distributed among the four. We leave this question to future work.

We get surprisingly far into the strongly coupled regime. Setting $\lambda=1$, we follow the trivial vacuum down to $\mu=0.1$, i.e.\ $\lambda/\mu^3=1000$. Consider the $864$ moments of length at least four selected in \S\ref{ssec:single-trace-test}. These are nonzero in the free theory and appreciable at $\mu=2$. At $\mu=2$ our pessimistic estimate of the relative error after the fit is below $0.01$ for $802$ of them, with a median of $0.0032$ over the whole sample. At $\mu=0.1$ the median rises to $0.021$. Including all $15{,}229$ nonzero moments brings the latter number up to $0.35$. These estimates measure the spread in our predictions as we vary the resummation (\S\ref{ssec:accuracy}). An error common to all the resummations would go undetected, which is why the independent checks against localization and positivity in \S\ref{ssec:accuracy} are essential.

\begin{figure}[!bp]
    \centering
    \includegraphics[width=.80\linewidth]{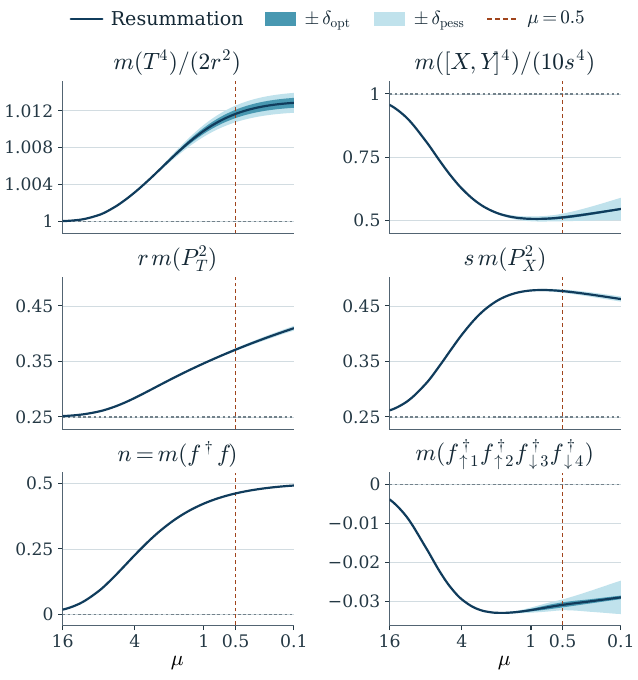}
    \caption{Take a triplet matrix $T$ and two distinct sextet matrices $X,Y$, with variances $r,s$ respectively. We write $m(w)=\langle\Tr w\rangle/N$. The first two rows show normalized fourth moments and products of position and momentum variances. The last row shows the occupation number and a moment of four creation operators with the indicated $SU(2)\times SU(4)$ indices. No two of them can contract, so the pairings give zero for any $n$. Horizontal lines mark free theory values. The inner and outer bands give the optimistic and pessimistic errors of \S\ref{ssec:accuracy}. At $\lambda=1$ we interpolate between $26$ masses on a scale linear in $\sinh^{-1}(2\sqrt{\mu})$. Vertical lines mark $\mu=0.5$.}
    \label{fig:intro-observables}
\end{figure}

Consider again the difference of second moments in~\eqref{eqn:intro-protected-coordinate}. We know from localization that it vanishes as $\sqrt{\mu}$ at fixed $\lambda$~\cite{Asano:2018Spherical}. Knowing this difference exactly leaves us just the average over the nine matrices to resum. At $\mu=1/8$, corresponding to $\lambda/\mu^3=512$, we find
\be
    W=\frac{1}{9N}\left\langle\Tr X^i X^i\right\rangle=0.4138(23) ,
    \label{eqn:intro-radius}
\ee
where the number in parentheses gives our pessimistic error estimate in the last two digits. Lowering $\mu$ from $1/8$ to $0.1$ changes the difference of second moments from $0.0647$ to $0.0583$, yet our central value for $W$ changes by only $0.00003$. Part of this flatness is built into our choice of approximants for $W$ (\S\ref{ssec:optimized-frequency}). In the first row of Fig.~\ref{fig:intro-observables} we compare two fourth moments with their free theory values at the same widths. At $\mu=0.5$ the ratio is $1.01165(90)$ for a triplet matrix and only $0.513(15)$ for the commutator of two sextet matrices.

We are also able to use our resummation to study the behavior of the fermions at strong coupling, once they become strongly correlated with the bosons. At $\mu=0.5$ acting on the ground state with a free fermion annihilation operator and with its adjoint gives nearly equal squared norms, $0.462$ and $0.538$. By mixing each with an operator linear in both the bosons and the fermions we can reduce these numbers to $0.049$ and $0.067$ respectively (\S\ref{ssec:strong-coupling-fermions}). Curiously, the small gain in going from cubic to quartic polynomials in the bosons depends on a near cancellation between six-point irreducible vertices and trees of shorter vertices.

During the preparation of this manuscript Van Raamsdonk and Vilar L\'opez~\cite{VanRaamsdonk:2026Miracle} independently observed how well perturbation theory works when organized around an analogous protected coordinate in polarized IKKT~\cite{Ishibashi:1997IKKT,Bonelli:2002Deformation,Hartnoll:2025Polarised,Komatsu:2025IntegralII,Najafian:2026Compact}. It would be interesting to see whether a similar branch cut at negative coupling accounts for this observation.

In \S\ref{sec:strategy} we explain how we use the single-trace structure to organize perturbation theory and give our prescription for the resummation. In \S\ref{sec:analytic-structure} we study the singularities at negative and infinite coupling and explain how they affect the resummation. In \S\ref{sec:results} we test our error estimates (\S\ref{ssec:accuracy}) and compare resumming moments, free cumulants and irreducible vertices (\S\ref{ssec:single-trace-test}). In \S\ref{ssec:ground-state-shape} we give our results for the ground state expectation values at finite mass. In \S\ref{ssec:strong-coupling-fermions} we use them to study how the fermionic components of the wavefunction reorganize at strong coupling. We conclude in \S\ref{sec:discussion} and discuss future directions.
\FloatBarrier

\section{Strategy}\label{sec:strategy}

In this section we build our approach to the perturbative resummation of BMN MQM. Let us first collect our conventions. Writing $\omega_a=\mu/3$ for $a=1,2,3$ and $\omega_m=\mu/6$ for $m=4,\ldots,9$, the Hamiltonian~\eqref{eqn:bmn-hamiltonian} takes the form
\be
    \begin{aligned}
    H=N\Tr\Bigg[&
    \frac12\sum_{i=1}^9\left((P^i)^2+\omega_i^2(X^i)^2\right)
    -\frac{\mu}{8}\psi_\alpha\Gamma_{\alpha\beta}\psi_\beta
    -\frac{\lambda}{4}[X^i,X^j]^2\\
    &-\frac{i\mu\sqrt{\lambda}}{3}\epsilon_{abc}X^aX^bX^c
    +\sqrt{\lambda}\,X^i\psi_\alpha\gamma^i_{\alpha\beta}\psi_\beta
    \Bigg],
    \end{aligned}
    \label{eqn:strategy-hamiltonian}
\ee
where $\lambda$ is the 't~Hooft coupling, the $\gamma^i$ are real symmetric $SO(9)$ gamma matrices and $\Gamma=i\gamma^1\gamma^2\gamma^3$.
All the matrices $X^i,P^i,\psi_\alpha$ transform in the adjoint of $U(N)$. We normalize their matrix elements so that
\be
    [(X^i)^r{}_s,(P^j)^u{}_v]=\frac{i}{N}\delta^{ij}\delta^r_v\delta^u_s,\qquad
    \{(\psi_\alpha)^r{}_s,(\psi_\beta)^u{}_v\}
    =\frac{1}{N}\delta_{\alpha\beta}\delta^r_v\delta^u_s .
    \label{eqn:ward-canonical}
\ee
Physical states are invariant under simultaneous conjugation of all the matrices, i.e. they satisfy Gauss' law
\be
    \mathcal G\ket{\mathrm{phys}}=0,\qquad
    \mathcal G=\mathbf 1+i\sum_i[X^i,P^i]+\sum_\alpha\psi_\alpha\psi_\alpha .
    \label{eqn:bmn-gauss}
\ee
The constant in~\eqref{eqn:bmn-gauss} is fixed by $\Tr\mathcal G=0$. With this ordering the bosons contribute $-9$ to $\Tr\mathcal G/N$ and the fermions $8$.

The mass deformation breaks the $SO(9)$ rotational symmetry of BFSS to $SO(3)\times SO(6)$. To include the fermions we label representations by $\mathrm{Spin}(3)\times \mathrm{Spin}(6)\simeq SU(2)\times SU(4)$.
The $X^a$ and $X^m$ transform in the $(\mathbf 3,\mathbf 1)$ and $(\mathbf 1,\mathbf 6)$ respectively.
The sixteen real fermions form a spinor of $\mathrm{Spin}(9)$. Upon complexifying, the two eigenspaces of $\Gamma$ transform in conjugate representations. Choosing the $\mathbf 4$ of $SU(4)$ to have positive chirality, we have
\be
    \psi_+=\frac{1+\Gamma}{2}\psi\ \sim\ (\mathbf 2,\mathbf 4),\qquad
    \psi_-=\frac{1-\Gamma}{2}\psi\ \sim\ (\mathbf 2,\overline{\mathbf 4}) .
    \label{eqn:bmn-spinors}
\ee
In the free theory the eight components of $\psi_+$ create fermions of energy $\mu/4$ and those of $\psi_-$ annihilate them~\cite{Kim:2002Spectrum}.
We see already that only the sextet can couple to a pair of creation operators in the Yukawa term, since $\mathbf 4\otimes\mathbf 4=\mathbf 6\oplus\mathbf{10}$ contains no $SU(4)$ singlet.

The sixteen dynamical supercharges transform in the same representations as the fermions. With $\gamma^{ij}=[\gamma^i,\gamma^j]/2$, they are given in our conventions by eq.~(3.1) of~\cite{Kim:2002Spectrum},
\be
    iQ_\alpha=N\Tr\left[\left(
    iP^i\gamma^i+\omega_i X^i\gamma^i\Gamma+
    \frac{\sqrt{\lambda}}{2}[X^i,X^j]\gamma^{ij}\right)_{\alpha\beta}\psi_\beta\right].
    \label{eqn:ward-supercharge}
\ee
On physical states the $Q_\alpha$, $H$ and the generators of rotations close into the $\mathfrak{su}(4|2)$ superalgebra~\cite{Dasgupta:2002Protected,Kim:2002Spectrum}. In particular, writing $Q_\pm=(1\pm\Gamma)Q/2$, we have
\be
    [H,Q_\pm]=\mp\frac{\mu}{12}Q_\pm,\qquad
    H=\frac{1}{16}\sum_{\alpha=1}^{16} Q_\alpha^2 .
    \label{eqn:bmn-superalgebra}
\ee
Taking the expectation value of the second equation in a state $\ket{\Omega}$ of zero energy gives a sum of sixteen norms squared which vanishes. Thus $Q_\alpha\ket{\Omega}=0$ for every $\alpha$. We use these conditions in \S\ref{ssec:positivity} to relate moments involving different numbers of bosons, fermions and momenta.

The supersymmetric vacua of BMN are labeled by $N$-dimensional representations of $SU(2)$, or equivalently by partitions of $N$~\cite{Berenstein:2002BMN,Dasgupta:2002MatrixPerturbation,Dasgupta:2002Protected}.
Let the column lengths of the corresponding Young diagram be the dimensions of the irreducible summands.
In the large-$N$ limit defining M-theory, keeping the number of columns fixed gives one spherical M2-brane per column. Keeping the number of rows fixed is conjectured to give one spherical M5-brane per row~\cite{Maldacena:2003Fivebranes,Asano:2018Spherical}.
In this paper we expand about the trivial vacuum $X^i=0$. Its Young diagram consists of a single row of length $N$.

Setting $\mu=0$ in~\eqref{eqn:strategy-hamiltonian} gives the BFSS Hamiltonian. It is less clear what becomes of the state. At finite $N$ the harmonic trap can hold together several clusters of D0-branes~\cite{Komatsu:2025FiniteMatrices}. Indeed, at $N=2$ Matos, Vilas Boas and Zhao~\cite{Matos:2026Localisation} find evidence that the state localized about the trivial vacuum at weak coupling describes two separated D0-branes at strong coupling.
We take $N\to\infty$ at fixed $\lambda$ and $\mu$ before decreasing $\mu$. For the trivial vacuum the subsequent $\mu\to0$ limit is conjectured to describe a single spherical M5-brane decoupled from bulk gravity~\cite{Maldacena:2003Fivebranes,Asano:2018Spherical}. We thus have little reason to expect to recover the BFSS threshold bound state~\cite{Banks:1997BFSS,Sethi:1998BoundStates}.

The infinite-$\mu$ (or zero $\lambda$) theory is free. Measuring energies in units of the sextet frequency $\omega=\mu/6$ and writing $Z^i=\sqrt{\omega}X^i$, we see from~\eqref{eqn:strategy-hamiltonian} that the Myers and Yukawa terms in $H/\omega$ each carry a factor of $\sqrt{x}$ and the commutator squared a factor of $x$, where
\be
    x=\frac{\lambda}{\omega^3}=\frac{216\lambda}{\mu^3} .
    \label{eqn:bmn-expansion-parameter}
\ee
Changing the sign of $\sqrt{x}$ amounts to sending $X^i\to-X^i$ and $P^i\to-P^i$.
Thus moments of an even number of $Z$'s have expansions in integer powers of $x$, while for an odd number we first have to factor out $\sqrt{x}$.

As we will see in \S\ref{ssec:analytic-bmn}, the expansion of the protected coordinate $t$ of~\eqref{eqn:intro-protected-coordinate} about $x=0$ has a radius of convergence $\rho\simeq 0.17096$, set by a branch point at $x=-\rho$.
The first few terms in the expansions of several unprotected moments point to the same singularity.
In units in which $\lambda=1$ we leave this disk of convergence as we lower $\mu$ past $10.81$. By $\mu=0.1$ we are trying to evaluate the series at $x=216{,}000$, more than a million times its radius of convergence. We will also have to contend with a second singularity, this time at infinite coupling.

In \S\ref{ssec:irreducible-vertices} we use the single-trace ansatz~\cite{Frenkel:2026Shape} to organize the moments into free cumulants~\cite{Halpern:1999FreeAlgebra} and then irreducible vertices. In \S\ref{ssec:optimized-frequency} and \S\ref{ssec:localization} we introduce the two changes of variables we use to resum them. We explain how we use positivity to test and improve our predictions in \S\ref{ssec:positivity} and put everything together in \S\ref{ssec:recipe}.

\subsection{Single-Trace Structure and Irreducible Vertices}\label{ssec:irreducible-vertices}

Following the intuition in \cite{Fliss:2026Topology,Frenkel:2026Shape,Agarwal:2003Fisher}, we would like the matrix integral computing the norm squared of our trial wavefunction to have a 't~Hooft expansion of its own.
For the moment let us consider a purely bosonic matrix quantum mechanics, in which we can arrange for this by making the single-trace ansatz~\cite{Agarwal:2003Fisher,Frenkel:2026Shape}
\be
    \Psi(X) = \mathcal{N}\exp\left(-N\sum_w g_w \Tr w(X)\right),
    \label{eqn:single-trace-ansatz}
\ee
where the sum runs over cyclically inequivalent words $w$ in the matrices $X^i$, normalized to have $O(1)$ eigenvalues.
Of course, even a Gaussian wavefunction gives nonzero expectation values for arbitrarily long words.
What is perhaps surprising is how little we have to add to the Gaussian to get these expectation values right even at strong coupling.
It was recently demonstrated in \cite{Frenkel:2026Shape} that this ansatz is incredibly efficient for capturing single-trace (and even multi-trace) expectation values in strongly coupled bosonic MQM.

The data we wish to extract from the planar wavefunction are the single-trace moments. More precisely, given a word of matrices $w$ we define
\begin{equation}\label{eqn:single-trace-moment}
m(w) = \lim_{N \rightarrow \infty} \frac{1}{N}\langle \Tr w \rangle.
\end{equation}
It was noted in~\cite{Frenkel:2026Shape}, using the technology of free probability~\cite{Speicher:1994Cumulants}, that a single-trace wavefunction is conveniently organized into free cumulants -- essentially a mechanism for breaking expectation values of long words into essential connected components. For this reason, in~\cite{Halpern:1999FreeAlgebra,Schwartz:1999Computations} they are referred to as \textit{planar connected parts}.

For a word $w=A_1\cdots A_n$ we define the free cumulants $\kappa(w)$ recursively by
\be
    m(w) = \sum_{\pi\in\mathrm{NC}(n)}\prod_{B\in\pi}\kappa(w|_B),
    \label{eqn:moment-cumulant}
\ee
where $\mathrm{NC}(n)$ is the set of non-crossing partitions of $\{1,\ldots,n\}$ and $w|_B=A_{b_1}\cdots A_{b_r}$ for $B=\{b_1<\cdots<b_r\}$.
To see which partitions to include, write the letters of $w$ in order around a circle. We must be able to join the letters in each block by chords which do not cross those of any other block.
The partition consisting of a single block contributes $\kappa(w)$, and all other terms involve only cumulants of shorter words.

Consider two distinct matrices $X$ and $Y$.
Suppose for simplicity that $m(X)=m(Y)=m(XY)=0$ and $m(X^2)=m(Y^2)=s$. Then~\eqref{eqn:moment-cumulant} gives
\be
    \kappa(X^2Y^2) = m(X^2Y^2)-s^2,\qquad
    \kappa(XYXY) = m(XYXY).
    \label{eqn:fourth-free-cumulants}
\ee
There is no $s^2$ to subtract in the second case since the line joining the two $X$'s crosses that joining the two $Y$'s.
Note that $s$ is the \emph{interacting} two-point function evaluated at the coupling of interest. In perturbation theory the idea is to resum the cumulants separately and then put them back together to compute the moments.

In this paper we go one step further and break the cumulants down into irreducible vertices~\cite{Brezin:1978Planar,Cvitanovic:1982Planar,EbrahimiFard:2024Effective}.
Free cumulants contain redundant structure just like moments -- a single cubic interaction suffices to generate nonzero cumulants of arbitrary length in perturbation theory.

Consider again the circle we used in defining the free cumulants, this time with four copies of the same matrix $X$, numbered in the order in which they occur in the trace. Write $\kappa_n=\kappa(X^n)$ and recall that $m(X)=0$ and $\kappa_2=s$. In passing from $m(X^4)$ to $\kappa_4$ we have already subtracted $2s^2$, one $s^2$ for each of the two non-crossing pairings. We are left with the planar diagrams of the matrix integral in which all four points are connected.

Some of these diagrams fall apart if we cut a single internal line. If we were to separate off just one of the four points we would have a two-point function on that side of the cut, counting the cut end as an external leg. We have already absorbed all such insertions into the propagators. This leaves us with two points on either side of the cut, i.e.\ two three-point functions joined by a single line.

We denote by $I_n$ the sum of connected diagrams which cannot be disconnected in this way, keeping the propagators on the external legs. We draw $I_n$ as a black dot with $n$ legs. The numbers around the dashed circle give the order of the matrices in the trace.
\begingroup
\newcommand{\treesketch}[1]{\tikz[baseline=-.6ex,x=4.5mm,y=4.5mm,thick]{#1}}
\newcommand{\treedisk}[2]{\treesketch{
    \draw[thin,gray,dashed] (0,0) circle[radius=1.414];
    \foreach \i/\a in {#1}
        \node[font=\scriptsize,inner sep=0pt] at (\a:1.83) {\i};
    #2}}
\newcommand{\planartree}[1]{\treedisk{1/135,2/45,3/-45,4/-135}{#1}}
\newcommand{\fourvertex}{\planartree{
    \foreach \a in {135,45,-45,-135} \draw (0,0)--(\a:1.414);
    \fill (0,0) circle (2pt);}}
\newcommand{\treejoin}{\draw[fill=white] (0,0) circle (1.8pt);}
\be
    \treedisk{1/180,2/0}{\draw (-1.414,0)--(1.414,0);}=\kappa_2=s,\qquad
    \treedisk{1/150,2/30,3/-90}{
        \foreach \a in {150,30,-90} \draw (0,0)--(\a:1.414);
        \fill (0,0) circle (2pt);}=I_3=\kappa_3,\qquad
    \fourvertex=I_4,\qquad
    \treesketch{\draw (-.85,0)--(.85,0); \treejoin}=\frac{1}{s}.
    \label{eqn:vertex-rules}
\ee
The open circle tells us to divide by $s$ when we join two legs. Each leg already carries a full propagator, and we want just one propagator between the two vertices. Joining two copies of $I_3$ we can put points $1,2$ on one vertex and $3,4$ on the other, or $1,4$ on one and $2,3$ on the other. These are the only two possibilities consistent with planarity. Thus
\be
    \kappa_4 = \fourvertex
    +\planartree{\foreach \a in {-1,1}{
        \draw (-1,\a)--(0,.45*\a)--(1,\a) (0,.45*\a)--(0,0);
        \fill (0,.45*\a) circle (2pt);} \treejoin}
    +\planartree{\foreach \a in {-1,1}{
        \draw (\a,-1)--(.45*\a,0)--(\a,1) (.45*\a,0)--(0,0);
        \fill (.45*\a,0) circle (2pt);} \treejoin}
    = I_4 + 2\frac{\kappa_3^2}{s}.
    \label{eqn:fourth-irreducible}
\ee
\endgroup

For a longer word let us cut \emph{all} the internal lines whose removal disconnects the diagram. The pieces must have been joined in a tree, since none of the lines we cut could have belonged to a loop~\cite{Cvitanovic:1982Planar}. We are thus led to the following recursive definition of $I(w)$.
From $\kappa(w)$ we subtract all planar trees with two or more vertices and external legs ordered as in $w$.
Each vertex has at least three legs and contributes $I$ for the word read off cyclically around it.
On each internal line we contract the two matrix labels with $(G^{-1})_{ij}$, where $G_{ij}=\kappa(X^iX^j)$.

Upon amputating the external legs we recover the one-particle irreducible vertices of the matrix integral, i.e.\ its effective couplings.
In the cubic model the subtraction in~\eqref{eqn:fourth-irreducible} removes the entire second-order contribution to $\kappa_4$, leaving the box diagram at fourth order as the leading contribution to $I_4$.
We resum $I_4$ and add back the two trees using the resummed values of $s$ and $\kappa_3$.

We have therefore boiled down the structure of the single-trace ansatz into the irreducible vertices $I_n$. It is these objects that we will compute perturbatively and resum.

\subsubsection{Fermions in the Single-Trace Ansatz}\label{sssec:fermions}

In BMN it is convenient to split the sixteen fermion matrices into eight annihilation operators $f_A$ and their adjoints $f_A^{\dag}$ according to the sign of $i\gamma^1\gamma^2\gamma^3$~\cite{Kim:2002Spectrum}.
We normalize them so that $\{(f_A)^i{}_j,(f_B^\dagger)^k{}_l\}=\delta_{AB}\delta^i_l\delta^k_j/N$.
At each point in bosonic configuration space the wavefunction is now a vector in the fermion Fock space. Our generalization of~\eqref{eqn:single-trace-ansatz} is simply
\be
    \ket{\Psi(X)}=\mathcal N\exp\left(-N\sum_w g_w\Tr w(X,f^\dagger)\right)\ket{0}_F,
    \qquad f_A\ket{0}_F=0.
    \label{eqn:fermion-ansatz}
\ee
We sum over words containing an even number of creation operators, including zero. In identifying cyclically equivalent words we now pick up a minus sign each time we move a creation operator from one end of the trace to the other.

For example, a term $g\Tr(f_A^\dagger X f_B^\dagger)$ in~\eqref{eqn:fermion-ansatz}, with $A\neq B$, contributes $-gXf_B^\dagger\ket{\Psi(X)}$ to $f_A\ket{\Psi(X)}$ and $+gf_A^\dagger X\ket{\Psi(X)}$ to $f_B\ket{\Psi(X)}$.
Acting with an annihilation operator cuts open the trace at each occurrence of the corresponding creation operator.
If we stopped at two creation operators in the exponent we would have a Gaussian fermion state at each fixed $X$, with components in arbitrarily high even fermion number sectors at large $N$. We will allow terms with four or more creation operators in the exponent as well.

To do the sum over fermion states in the norm, let us first collect the components of $\ket{\Psi(X)}$ into a single polynomial. Introduce a Grassmann variable $(\bar\theta_A)^i{}_j$ for each creation operator $(f_A^\dagger)^i{}_j$. We represent $\ket{0}_F$ by $1$ and a product of creation operators acting on $\ket{0}_F$ by the product of the corresponding Grassmann variables in the same order. Thus~\eqref{eqn:fermion-ansatz} becomes
\be
    \Psi(X,\bar\theta)=\mathcal N\exp\left(-N\sum_w g_w\Tr w(X,\bar\theta)\right).
    \label{eqn:fermion-grassmann}
\ee
The term of degree $p$ in $\bar\theta$ is the $p$-fermion component of the wavefunction. For example, suppose the only coupling involving fermions is the $g$ above. Writing $\Psi_0(X)$ for the coefficient of the fermion vacuum and $\mathcal P=\Tr(\bar\theta_A X\bar\theta_B)$, we have
\be
    \Psi(X,\bar\theta)=\Psi_0(X)\left(1-Ng\mathcal P+\frac{N^2g^2}{2}\mathcal P^2+\cdots\right).
    \label{eqn:fermion-grassmann-expansion}
\ee
The four-fermion component thus contains a product of two traces even though we only put a single trace in the exponent. At finite $N$ the expansion terminates since each Grassmann variable can occur at most once in a monomial.

Acting with $(f_A)^i{}_j$ on the ket amounts to taking the left derivative $N^{-1}\partial/\partial(\bar\theta_A)^j{}_i$ of the polynomial. For example, in differentiating $\mathcal P$ with respect to $\bar\theta_B$ we have to pass through $\bar\theta_A$. This accounts for the relative minus sign between the two cuts above.

To see how to take the inner product, consider a single oscillator with $\{f,f^\dagger\}=1/N$. The states $\ket{0}_F$ and $f^\dagger\ket{0}_F$ are orthogonal and have norm squared $1$ and $1/N$ respectively. Let $\theta$ be the Grassmann variable corresponding to $f$ in the bra. With the normalized measure $d\bar\theta\,d\theta\,e^{-N\bar\theta\theta}$ the polynomials $1$ and $\bar\theta$ have precisely these inner products since $\langle\theta\rangle=\langle\bar\theta\rangle=0$ and $\langle\theta\bar\theta\rangle=1/N$. For the bra we thus introduce a second set of matrices $\theta_A$, reversing the order of the fermions upon conjugation. Doing the integral for each matrix element gives, up to an overall constant~\cite{Berezin:1966SecondQuantization},
\be
    \braket{\Psi}{\Psi}=\int dX\,d\bar\theta\,d\theta\,
    e^{-N\sum_A\Tr\bar\theta_A\theta_A}
    \Psi^*(X,\theta)\Psi(X,\bar\theta).
    \label{eqn:fermion-norm}
\ee
Thus the exponent in the integral is again a sum of single traces. To compute a moment we first anticommute all annihilation operators to the left of all creation operators, keeping the contact terms. We can then let $f_A$ act on the bra by multiplication by $\theta_A$ and $f_A^\dagger$ on the ket by multiplication by $\bar\theta_A$.

For example, let $T$ be one of the three matrices of mass $\mu/3$, and suppress the index on $f_A$. Moving $f^\dagger$ around the trace gives~\cite{Lin:2025MatrixTheory}
\be
    m(f^\dagger f T^2)+m(f T^2 f^\dagger)=m(T^2).
    \label{eqn:fermion-contact}
\ee
Write $m(f^\dagger f)=n$ and $m(ff^\dagger)=1-n$. In passing to cumulants we subtract $n\,m(T^2)$ from the first term and $(1-n)m(T^2)$ from the second, so that $\kappa(f^\dagger f T^2)=-\kappa(f T^2 f^\dagger)$.
This is quite general. The contact terms are accounted for by the two-point functions in~\eqref{eqn:moment-cumulant}, leaving the higher cumulants graded cyclic.
We use the same non-crossing partitions as before, with the letters in each block kept in their original order. There is no extra sign in the sum since every nonvanishing block contains an even number of fermions.

In gluing together two vertices we must use the propagator of the matrix integral~\eqref{eqn:fermion-norm}. By $SO(3)\times SO(6)$ invariance the occupation number $n$ is the same for all eight species. In the basis $(\theta_A,\bar\theta_A)$ the propagator for each is
\be
    G_F=\begin{pmatrix}0&1-n\\-(1-n)&0\end{pmatrix}.
    \label{eqn:fermion-propagator}
\ee
Indeed, $\bar\theta_A\theta_A$ in the integral computes the expectation value of $f_A^\dagger f_A$ with the unit contact term subtracted.
Since $T$ is an $SO(6)$ singlet it can couple to a creator and an annihilator, but two creators or two annihilators cannot form a singlet. Contracting with $G_F^{-1}$ on the internal line gives
\be
    I(f_A T^2 f_A^\dagger)=\kappa(f_A T^2 f_A^\dagger)
    -\sum_{B=1}^8\frac{\kappa(f_A T f_B^\dagger)\kappa(f_B T f_A^\dagger)}{1-n}.
    \label{eqn:fermion-tree}
\ee
The other planar tree would require a cubic vertex involving two identical triplet matrices, which vanishes by rotational invariance.
Notice that we divide by $1-n$, which goes to one in the free theory, whereas the occupation number $n$ goes to zero.

\subsection{Brief Review of Frequency Optimized Perturbation Theory}\label{ssec:optimized-frequency}

Consider solving the anharmonic oscillator, with potential $V(q)=\omega^2q^2/2+\lambda q^4/4$, in ordinary perturbation theory. The ground state energy will have the expansion $E_0=\omega/2+3\lambda/(16\omega^2)+O(\lambda^2/\omega^5)$.
As we take $\omega$ to zero the first term vanishes and all subsequent orders diverge, whereas we know on dimensional grounds that the answer must be some finite multiple of $\lambda^{1/3}$.

The idea of frequency optimized perturbation theory is to give ourselves the freedom to choose the width of the Gaussian we expand about~\cite{Caswell:1979Oscillator,Guida:1995Delta,Janke:1995Variational} to take into account this purely dimensional behavior.
We add and subtract a quadratic term, treating the subtraction as part of the interaction,
\be
    H_\delta = \frac{p^2}{2}+\frac{\Omega^2q^2}{2}
    +\delta\left(\frac{\omega^2-\Omega^2}{2}q^2+\frac{\lambda}{4}q^4\right).
    \label{eqn:trial-frequency}
\ee
We expand through order $\delta^n$ and set $\delta=1$. The exact answer is of course independent of $\Omega$. The principle of minimal sensitivity~\cite{Stevenson:1981Optimized} is to choose $\Omega$ at each order so that the truncated answer is stationary under variations of $\Omega$.
At first order we find
\be
    E_0^{(1)}=\frac{\Omega}{4}+\frac{\omega^2}{4\Omega}+\frac{3\lambda}{16\Omega^2},
    \qquad \frac{\partial E_0^{(1)}}{\partial\Omega}=0
    \quad\Longrightarrow\quad \Omega^3-\omega^2\Omega=\frac{3\lambda}{2}.
    \label{eqn:stationary-frequency}
\ee
This is precisely the variational calculation with a Gaussian trial wavefunction. Already at this order we can set $\omega=0$ and get the correct scaling with $\lambda$.

Let us go one order further. Acting on the vacuum, the perturbation in~\eqref{eqn:trial-frequency} can excite either two or four quanta of the oscillator. The two intermediate states contribute, respectively,
\be
    E_0^{(2)}-E_0^{(1)}
    =-\frac{(\Omega^3-\omega^2\Omega-3\lambda/2)^2}{16\Omega^5}
    -\frac{3\lambda^2}{128\Omega^5}.
    \label{eqn:second-order-frequency}
\ee
Let $\ket{n}$ be the $n$th excited state of the harmonic oscillator with shifted frequency. Notice that by choosing the frequency as in~\eqref{eqn:stationary-frequency} we have killed the entire contribution of $\ket{2}$. This is easy to understand -- an infinitesimal change in the width of a normalized Gaussian adds precisely a multiple of $\ket{2}$ to $\ket{0}$.
There is a small complication if we now try to optimize the second order answer. For $\lambda>0$ one finds $\partial E_0^{(2)}/\partial\Omega>0$ for all $\Omega>0$. A common prescription~\cite{Hamprecht:2003Tunnelling,Morita:2020Critical} is to minimize the slope. In BMN we will use the location of a branch point to choose the frequency.

To compute the expectation value of an operator $\mathcal{O}$ we add $J\mathcal{O}$ to $H_\delta$ and differentiate the ground state energy with respect to $J$ at $J=0$, keeping $\Omega$ fixed.
For $\mathcal{O}=q^2$ we have already done the calculation. Since $2\partial H_\delta/\partial \omega^2=\delta q^2$, differentiating the second order energy gives us the \emph{first} order answer for $\langle q^2\rangle$,
\be
    \langle q^2\rangle^{(1)}=2\frac{\partial E_0^{(2)}}{\partial \omega^2}
    =\frac{1}{2\Omega}+\frac{\Omega^3-\omega^2\Omega-3\lambda/2}{4\Omega^4}.
    \label{eqn:oscillator-width}
\ee
The frequency in~\eqref{eqn:stationary-frequency} makes the first correction to $\langle q^2\rangle$ vanish. Had we applied the principle of minimal sensitivity to $\langle q^2\rangle$ itself we would have found a different frequency, satisfying $\Omega^3-\omega^2\Omega=2\lambda$.

At any finite order in ordinary perturbation theory we have a polynomial in $\lambda$, which of course has no branch points. The optimized frequency, on the other hand, has one already at first order.
To see this let us follow the solution of~\eqref{eqn:stationary-frequency} which starts at $\Omega=\omega$ as we decrease $\lambda$ through zero. Two roots of the cubic coincide at $\Omega_* = \omega/\sqrt{3}$. In fact,
\be
    \lambda-\lambda_*=\frac{2}{3}(\Omega-\Omega_*)^2(\Omega+2\Omega_*),
    \qquad \lambda_*=-\frac{4\omega^3}{9\sqrt{3}}.
    \label{eqn:oscillator-branch}
\ee
Thus $\langle q^2\rangle^{(1)}=1/(2\Omega)$ has a square root branch point at $\lambda_*$. In the energy the singularity is a little harder to see. Stationarity implies $dE_0^{(1)}/d\lambda=3/(16\Omega^2)$, so the first nonanalytic term in the energy goes as $(\lambda-\lambda_*)^{3/2}$.
Much of the power of frequency optimized perturbation theory comes from building this sort of non-analyticity into the answer at low orders. Of course there is no reason a priori for the cut to start in the right place. For the anharmonic oscillator the cut in the exact energy extends all the way to $\lambda=0$~\cite{Guida:1995Delta,Janke:1995Variational}.
In planar BMN we will turn the argument around and use the location of a singularity at negative coupling to help deduce the optimal frequency.

What is particularly convenient is that we need not redo any perturbation theory. In the original series we simply replace $\omega^2$ by $\Omega^2+\delta(\omega^2-\Omega^2)$ and $\lambda$ by $\delta\lambda$, and re-expand.
Seznec and Zinn-Justin~\cite{Seznec:1979Mappings,Guida:1995Delta} accomplish the same optimization by an order-dependent change of variables,
\be
    u=1-\frac{\omega^2}{\Omega^2},\qquad
    \alpha=\frac{\lambda}{\Omega^3-\omega^2\Omega},\qquad
    x=\frac{\lambda}{\omega^3}=\alpha\frac{u}{(1-u)^{3/2}}.
    \label{eqn:frequency-map}
\ee
The replacements above take $u\to\delta u$ at fixed $\Omega$ and $\alpha$. Thus we are simply expanding in $u$. Choosing a frequency at each order amounts to choosing $\alpha$ ($2/3$ in~\eqref{eqn:stationary-frequency}). For any fixed $\alpha>0$, $u$ runs from zero to one as $x$ runs from zero to infinity.

In MQM, Kabat and Lifschytz~\cite{Kabat:2000Approximations} used gap equations to fix a Gaussian action, and Hynek~\cite{Hynek:2016Optimized} computed perturbative corrections to the bosonic membrane spectrum in an optimized oscillator basis.
Minimal sensitivity has been applied to the thermodynamics of bosonic matrix models~\cite{Morita:2020Critical,Azuma:2023Rotating}. In the bosonic two-matrix model of~\cite{Frenkel:2026Shape} we optimized the frequency separately for each covariance of single traces and applied a Shanks transformation~\cite{Shanks:1955Transformations} to the last three stationary estimates.
In BMN we use~\eqref{eqn:frequency-map} with $\omega=\mu/6$ and $\lambda$ the 't~Hooft coupling, so that $x=216\lambda/\mu^3$.

Consider the mean square extent of the matrices in the trivial BMN vacuum. Denote the variance of each of the six matrices of mass $\mu/6$ by $s$ and that of each of the three matrices of mass $\mu/3$ by $r$.
Averaging over the nine directions we find $W=(2s+r)/3$ with $\mu W/6=f(x)=5/12-29x/96+\cdots$.
At $\mu=2$ in units where $\lambda=1$ we have $x=27$, and the first order prediction for the expectation value of a sum of squares is negative.
Writing $\mu/6=\Omega\sqrt{1-u}$ we have
\be
    \Omega W=\frac{1}{\sqrt{1-u}}f\left(\frac{\alpha u}{(1-u)^{3/2}}\right)
    =\frac{5}{12}+\left(\frac{5}{24}-\frac{29\alpha}{96}\right)u+O(u^2).
    \label{eqn:bmn-frequency-width}
\ee
To choose $\alpha$ we use one piece of information from supersymmetric localization. As we will see in \S\ref{ssec:localization}, the combination $\mu(s-r)/6$ has a branch point at $x=-\rho\simeq-0.17096$.
We conjecture that this same singularity limits the radius of convergence of the series for $\mu W/6$.
Notice that $x'(u)$ in~\eqref{eqn:frequency-map} vanishes at $u=-2$. We choose $\alpha=3\sqrt{3}\rho/2$ so that $x(-2)=-\rho$. Up to powers and logarithms of $n$, the contribution of this branch point to the coefficient of $u^n$ is then suppressed by $2^{-n}$.
We take near-diagonal Pad\'e approximants~\cite{Baker:1996Pade} to $\Omega W$ in $u$ and divide by $\Omega$ to recover $W$. Together with $s-r$ this determines both bosonic propagators.

This argument tells us little about the rate of convergence at $u=1$. In the bosonic two-matrix model we find evidence for a singularity at $u\simeq1.33$, comfortably beyond infinite coupling (\S\ref{ssec:analytic-bosonic}). In BMN, already $4\Omega(s-r)$ goes as $(1-u)^{1/4}$ for \emph{any} $\alpha>0$ (see~\eqref{eqn:bmn-frequency-endpoint}). We do not know whether $\Omega W$ is analytic at $u=1$.

\subsection{Localization and the Protected Coordinate}\label{ssec:localization}

Let $X$ and $T$ be any two of the matrices of mass $\mu/6$ (the sextets) and $\mu/3$ (the triplets) respectively. In the trivial vacuum of BMN, supersymmetric localization\footnote{For background see~\cite{Witten:1992Gauge,Pestun:2012Localization} and the review by Pestun and Zabzine~\cite{Pestun:2017Introduction}.} reduces the computation of equal time expectation values of products of traces of powers of $X+iT$ to a single Hermitian matrix integral~\cite{Asano:2013Localization,Asano:2018Spherical}.
In particular, we can compute the moments $D_{2p}=m\big((X+iT)^{2p}\big)$ at arbitrary coupling. The first two are
\be
    D_2=s-r,\qquad D_4=m(X^4)+m(T^4)-4m(X^2T^2)-2m(XTXT).
    \label{eqn:protected-moments}
\ee
Note that even if we knew $m(X^4)$ and $m(T^4)$, the linear combination of orderings that enters $D_4$ would still leave us free to vary $m([X,T]^2)$.

Upon continuing $x$ to negative values, the eigenvalues of the localization matrix spread out along the imaginary axis. At $x=-\rho\simeq-0.17096$ the separation between the endpoints of the distribution reaches the first pole in the force between two eigenvalues.
As we will see in \S\ref{ssec:analytic-bmn}, the leading non-analytic term in $2\mu D_2/3$ goes as $z/\log(1/z)$, where $z=1+x/\rho$. With our choice of frequency, $z=(u+2)^2/24+\cdots$ near $u=-2$, so that the change of variables softens this singularity without removing it.

In the bosonic two-matrix model we estimated the location of the cut from the poles of Pad\'e approximants to the ground state energy. We then mapped the cut plane to the unit disk and reexpanded the connected correlators in the new variable (eq.~(3.28) of~\cite{Frenkel:2026Shape}).
In BMN we can go a step further. So far we have used just one number $\rho$ extracted from $D_2$ to choose the frequency. But we know $D_2$ at all couplings, so we might as well use the whole function to define our expansion parameter.
More precisely, normalizing $D_2$ by its free value $3/(2\mu)$, we define the \emph{protected coordinate}
\be
    t(x)=1-\frac{2\mu}{3}D_2(x)=\frac{7}{8}x-\frac{253}{128}x^2+O(x^3).
    \label{eqn:protected-coordinate}
\ee
At strong coupling $1-t\sim 4\sqrt{2}/(3\sqrt{x})$~\cite{Asano:2018Spherical}, so that like $u$, $t$ goes from zero to one.
If an observable were linear in $t$, first order perturbation theory would reproduce it at arbitrary coupling, including the logarithmic branch point at $x=-\rho$. For $(2\mu/3)^2D_4$ the term linear in $t-t(-\rho)$ accounts for most of the coefficient of $z/\log(1/z)$. A logarithmic branch point remains in $D_4/D_2^2$ at $t(-\rho)\simeq-0.321$. Thus even in $t$ the Taylor series of this ratio fails to converge already at $\mu=2$ (table~\ref{tab:resummation-coordinates}).

\begin{table}[htbp]
    \centering
    \begin{tabular}{rrrr}
        \toprule
        $\mu$ & $x$ & $u$ & $t$ \\
        \midrule
        $2$   & $27$       & $0.93802$ & $0.76246$ \\
        $0.5$ & $1{,}728$  & $0.99597$ & $0.96073$ \\
        $0.1$ & $216{,}000$ & $0.99984$ & $0.99611$ \\
        \bottomrule
    \end{tabular}
    \caption{The three expansion parameters at $\lambda=1$. We use $\alpha=3\sqrt{3}\rho/2$ in~\eqref{eqn:frequency-map} and compute $t$ from localization.}
    \label{tab:resummation-coordinates}
\end{table}

In practice we divide the higher irreducible vertices by the appropriate powers of the widths and substitute $x=8t/7+\cdots$ from~\eqref{eqn:protected-coordinate} into their perturbation series. We then evaluate Pad\'e approximants at the value of $t$ computed by localization.
Van Raamsdonk and Vilar L\'opez~\cite{VanRaamsdonk:2026Miracle} independently identified an analogous protected coordinate in the polarized IKKT model and found it remarkably effective for resumming perturbation theory.

There is a second difficulty at $t=1$. From the strong coupling expansion of the density in Appendix~A of~\cite{Asano:2026NS5} we find that $D_4/D_2^2$ approaches $9/4$ with a correction proportional to $\sqrt{1-t}$. Any fixed Pad\'e approximant regular there misses the infinite slope. Already at $\mu=0.1$ the $[3/4]$ and $[4/3]$ Pad\'e approximants to this ratio in $t$ (\S\ref{ssec:analytic-resummation}) differ by $0.00026$, but both underestimate it by about $0.053$.

In \S\ref{ssec:analytic-infinite} we show that if $r$ tends to a finite nonzero constant, at least one of the four-point vertices entering $D_4$ must be non-analytic at $t=1$ even after dividing out the widths. We leave the determination of the singular behavior of the individual vertices to future work.

\subsection{Positivity Bounds}\label{ssec:positivity}

Consider again the two moments in~\eqref{eqn:fourth-free-cumulants}. There is nothing in our prescription for resumming them which guarantees that $|m(XYXY)|\leq m(X^2Y^2)$.
Yet for Hermitian matrices $X$ and $Y$ this is simply the statement that $XY+YX$ and $XY-YX$ both have nonnegative norm squared.
More generally, given a collection of words $w_i$ with their color indices left open, we can take an arbitrary linear combination $A=\sum_i c_i w_i$ and demand that~\cite{Lin:2020Positivity,Han:2020Bootstrap}
\be
    m(A^\dagger A)=\sum_{i,j}c_i^* M_{ij}c_j\geq 0,\qquad M_{ij}=m(w_i^\dagger w_j).
    \label{eqn:moment-positivity}
\ee
Thus the matrix $M$ of single-trace moments must be positive semidefinite.

In the matrix bootstrap one typically uses positivity, together with relations amongst the moments, to bound the expectation value of some operator of interest~\cite{Han:2020Bootstrap,Lin:2023D0Bootstrap,Lin:2026Precision}.
Here we already have predictions for the moments, so positivity gives us an independent check. If our answer for $m(XYXY)$ exceeds our answer for $m(X^2Y^2)$ by $\epsilon$, at least one of the two must be off by $\epsilon/2$ or more.
Decreasing the first by $\epsilon/2$ and increasing the second by the same amount would take care of this inequality. But both moments occur elsewhere in $M$. We therefore look for the smallest change in the resummed cumulants which brings us within all the bounds simultaneously.

We use the level $8+$ truncation of Lin and Zheng~\cite{Lin:2025MatrixTheory}, adapted from BFSS to BMN.
Assign weights $1$, $3/2$ and $2$ to a bosonic coordinate, a fermion and a conjugate momentum respectively, and define the level of a word to be the sum of the weights of its letters.
Taking all words $w_i$ of level at most four in~\eqref{eqn:moment-positivity} constrains the moments through level eight.
The $+$ means that we also include all words consisting of three fermions. This way we constrain the six-fermion moments without going to level nine in full.
Altogether there are $25{,}564$ words. Fortunately, in an $SO(3)\times SO(6)$ invariant vacuum only words transforming in the same irreducible representation can have nonzero inner product.
After decomposing $M$ into representations and removing null states we are left with 52 matrices, the largest of which is $70\times70$.

To relate the entries of these matrices we use Gauss' law~\eqref{eqn:bmn-gauss} and cyclicity of the trace, keeping track of the signs and contact terms from commuting momenta past coordinates and anticommuting fermions past one another.
The contact terms split the trace in two, at which point we use large-$N$ factorization.
Following~\cite{Lin:2025MatrixTheory} we impose the supersymmetry Ward identities
\be
    \langle\{Q_\alpha,\Tr w\}\rangle=0
    \label{eqn:bootstrap-ward}
\ee
for all fermionic words $w$ of level at most $15/2$, with the supercharges of~\eqref{eqn:ward-supercharge}.
Of the four localizable moments only $D_2$ enters the resummation itself. We compare our predictions for $D_4,D_6$ and $D_8$ with localization before imposing their exact values.

It is useful to separate the effect of imposing these identities from that of imposing positivity.
We hold fixed five quantities specified in \S\ref{ssec:recipe} and first minimize
\be
    \sum_w a_w\left|\kappa(w)-\kappa_{\rm resum}(w)\right|^2
    \label{eqn:positivity-fit}
\ee
subject only to the equalities. We normalize the weights $a_w$ separately for words of each length and fermion number, so that the sheer number of long words does not overwhelm the fit.
If any of the 52 matrices has a negative eigenvalue we repeat the minimization requiring all 52 to be positive semidefinite.
At $\mu=2$ with $\lambda=1$ the first fit already passes all 52 tests. At $\mu=1$ and $0.5$ one matrix in each case has a negative eigenvalue.
The change in a moment between the two fits measures how far we had to move it to satisfy positivity. At $\mu=2$ this change vanishes, which of course does not mean the resummation is exact.

We can also dispense with the resummation altogether to obtain an independent bound. Let $X$ and $Y$ be two distinct matrices of mass $\mu/6$.
The inequality we started with tells us that $m(X^2Y^2)-m(XYXY)$ is nonnegative.
Already at level seven, using $D_2,D_4$ and $D_6$ from localization and leaving $s$ free, we find numerically at $\mu=2$ and $\lambda=1$ that
\be
    \frac{m(X^2Y^2)-m(XYXY)}{s^2}=-\frac{m([X,Y]^2)}{2s^2}\lesssim 0.893.
    \label{eqn:sextet-bootstrap-bound}
\ee
For two independent Gaussian matrices of the same width this ratio would be one. The suppression of the commutator is thus visible before we have resummed a single moment.

\subsection{Putting It All Together}\label{ssec:recipe}

Let us put these ingredients together and compute $m(w)$ at a given $\mu$, in units in which $\lambda=1$. We will follow the example of $w=f_A T^2 f_A^\dagger$ at $\mu=2$. We give the details of the calculation in Appendix~\ref{app:resummation}.

\begin{enumerate}
\item \emph{Compute the irreducible vertices in perturbation theory.}\label{step:perturbative-vertices}
Starting with the free vacuum about $X^i=0$, we compute the normalized single-trace moments in powers of $\sqrt{x}=(6/\mu)^{3/2}$ as described in Appendix~\ref{app:perturbative-recursion}.
In order of increasing word length we invert~\eqref{eqn:moment-cumulant} and subtract the planar trees from each cumulant, doing all the arithmetic on power series.

\item \emph{Determine the propagators.}\label{step:propagators}
We compute $t$ from localization and choose the frequency using the location of the branch point at negative coupling as in \S\ref{ssec:optimized-frequency}. At $\mu=2$ we have $x=27$, $u=0.93802$ and $t=0.76246$.
We resum the average $W$ of the nine variances by taking Pad\'e approximants to $\Omega W$ in $u$. Localization gives us the difference $s-r=D_2$ and a supersymmetry Ward identity gives us $n$, so that
\be
    s=W+\frac{D_2}{3},\qquad r=W-\frac{2D_2}{3},\qquad n=\frac12-\frac{\mu}{6}s.
    \label{eqn:resummed-propagators}
\ee
At $\mu=2$ we find $W=0.39297(18)$, so that $s=0.45236(18)$, $r=0.27420(18)$ and $n=0.34921(6)$. Unless otherwise indicated, the errors in parentheses are the pessimistic estimates of \S\ref{ssec:accuracy}.

\item \emph{Determine the cubic vertices.}\label{step:cubic-vertices}
We already know the Myers moment from $r$ and $s$ by~\eqref{eqn:ward-occupation-myers}. For the vertices with two fermions we need two more numbers, which by~\eqref{eqn:ward-cubic-solution} we can take to be $C_{66}$ and $C_{63}$. Here $C_{ab}=-m([U,V]^2)/2$, with $U,V$ distinct matrices in the $a$- and $b$-dimensional multiplets respectively.
As with the widths, we separate out an average and a difference. We resum in $u$ the two combinations
\be
    \bar C=\frac{5C_{66}+6C_{63}+C_{33}}{12},\qquad
    \frac{C_{66}-C_{33}}{D_2}.
    \label{eqn:ordering-inputs}
\ee
The first is the average over all pairs of directions. To see why we divided by $D_2$ in the second, consider the contribution of the pairings to $C_{66}-C_{33}$. It is $s^2-r^2=(s+r)D_2$, and we know $D_2$ exactly. Of course the four-point cumulants need not have this same factor, so we will want to check this choice.
The Ward identity $C_{66}-2C_{63}+C_{33}=(\mu/6)^2(2r-s)$ now fixes the third combination.

\item \emph{Resum the higher vertices in the protected coordinate.}\label{step:higher-vertices}
We have ten coefficients for the radii but only four for the eight-point vertices. Expanding in $t$ lets us incorporate the logarithm at negative coupling even with so few terms. We compare the two choices of expansion parameter in table~\ref{tab:bmn-vertex-coordinates} of \S\ref{ssec:analytic-resummation}.
For a word $w$ with $b_3$ triplet and $b_6$ sextet matrices we divide $I(w)$ by $r^{b_3/2}s^{b_6/2}$ and reexpand in $t$. Thus for $w=f_A T^2 f_A^\dagger$ we resum $I(w)/r$. We use a common denominator in the rational approximants to related vertices, so that what we know about one ordering of the matrices helps us resum another.
We evaluate the rational functions at the value of $t$ obtained from localization and put back the widths from step~\ref{step:propagators}.

\item \emph{Put the trees back together.}\label{step:reconstruction}
We now reverse the first step, this time working with numbers. Adding back the trees gives us the free cumulants and hence, by~\eqref{eqn:moment-cumulant}, the moments. We keep all words through length six, words with at most two fermions at length seven and purely bosonic words at length eight.

So far the only moment we have used from localization is $D_2$. We can thus compare our predictions for $D_4,D_6$ and $D_8$ to their known values. For example, substituting our four predictions into~\eqref{eqn:protected-moments} gives $D_4\simeq 0.067256(199)$ at $\mu=2$, to be compared with $0.067322$ from localization.

We also have a second determination of $C_{66}-C_{33}$, simply by subtracting the appropriate orderings of four matrices. The only cubic vertex entering these moments is the Myers vertex, so we did not need either of the estimates in~\eqref{eqn:ordering-inputs} to make this prediction. At $\mu=2$ the two determinations agree quite well. At $\mu=0.1$ the second gives only about a third of the first. We include the effect of this discrepancy in our estimate of the error in step~\ref{step:errors}.

\item \emph{Impose the identities and positivity.}\label{step:localization}\label{step:positivity}
We now use the exact values of $D_4,D_6$ and $D_8$ in the fit of \S\ref{ssec:positivity}. We hold $s,C_{66}$ and $C_{63}$ at the values we used to compute the propagators and cubic vertices, and $m(X^4)$ and $m(T^4)$ at the values we just obtained from the vertices.

There is a simple reason to stop at these five quantities. Together with the identities they fix all moments through length three and all moments of four bosonic coordinates~\eqref{eqn:ward-four-bosons}. Thus no product in~\eqref{eqn:moment-cumulant} contains two factors which we are varying. This would require at least eight letters, and at length eight we have kept only bosons. The cumulants are therefore linear in the remaining moments up to an additive constant.

We first minimize~\eqref{eqn:positivity-fit} subject to the equalities alone. If necessary we repeat the fit imposing positivity of all 52 matrices. We keep track separately of how much the moments move each time.

\item \emph{Read off the moments and irreducible vertices.}\label{step:predictions}
We use~\eqref{eqn:moment-cumulant} with the fitted cumulants to get our final answer for $m(w)$. To get $I(w)$ we subtract the trees again. In our example, taking the spin quantization axis along $T$, the cubic vertex $\kappa(f_A T f_B^\dagger)$ is diagonal with entries $\pm(C_{66}/2-C_{63})$. Combining~\eqref{eqn:fermion-tree} and~\eqref{eqn:moment-cumulant} we find
\be
    \begin{aligned}
    \frac{m(f_A T^2 f_A^\dagger)}{r}
    &=1-n+\frac{(C_{66}/2-C_{63})^2}{r(1-n)}+\frac{I(f_A T^2 f_A^\dagger)}{r}\\
    &\simeq 0.650786(59)+0.005711(49)-0.008003(99)\\
    &\simeq 0.64849(17).
    \end{aligned}
    \label{eqn:mixed-moment-example}
\ee
Before the fit we had $0.64865(50)$. Only the last term in the sum could move.

\item \emph{Estimate the error.}\label{step:errors}
We drop the last known term of each unprotected series and repeat the calculation. At full order we vary the expansion parameters. We also repeat the calculation using $C_{66}-C_{33}$ from step~\ref{step:reconstruction} in place of the difference obtained in step~\ref{step:cubic-vertices}, keeping $\bar C$ fixed and recomputing the cubic vertices and all the trees that contain them.
In each calculation we repeat the fit with the new values of the five quantities we hold fixed. The spread of the resulting predictions for $m(w)$ gives us an empirical estimate of the error (\S\ref{ssec:accuracy}). An error common to all the resummations would of course go undetected.
\end{enumerate}

\section{The Analytic Structure and its Effect on Resummation}\label{sec:analytic-structure}

In this section we explain our choice of expansion parameters in \S\ref{ssec:recipe} through the lens of the analytic structure of simple BMN observables. In \S\ref{ssec:analytic-bosonic} we return to the bosonic two-matrix model of~\cite{Frenkel:2026Shape}, where we can follow the optimization of the frequency through order $23$ in perturbation theory. We find that simply locating the branch point of the ground state energy at negative coupling gives us a nearly optimal frequency. With this choice the expansion in $u$ appears to converge even at zero mass.

In BMN we can locate the branch point directly by following the eigenvalues of the localization matrix to negative coupling (\S\ref{ssec:analytic-bmn}). Several unprotected observables give independent estimates of its location. We use the ratio $D_4/D_2^2$ to see how much of the singularity we account for by expanding in $t$. At infinite coupling, as $t$ approaches one, the same ratio has a square root singularity (\S\ref{ssec:analytic-infinite}). In \S\ref{ssec:analytic-resummation} we show how this limits the accuracy of our resummation. Two Pad\'e approximants agree closely with one another and yet miss most of the change in the ratio between $\mu=0.1$ and $\mu=0$.

\subsection{The Bosonic Two-Matrix Model}\label{ssec:analytic-bosonic}

It is easy to understand why frequency optimized perturbation theory gives us the right power of $\lambda$ for the ground state energy of bosonic MQM at strong coupling. We have arranged for $\Omega$ to go as $\lambda^{1/3}$ in~\eqref{eqn:frequency-map}, and this works for \emph{any} fixed $\alpha>0$.
What is much more surprising is how accurately we can compute the coefficient of $\lambda^{1/3}$ with so few orders in perturbation theory. With the frequency fixed by the energy we do comparably well even for the expectation value of a trace of four matrices.

Consider the quantum mechanics of two traceless Hermitian matrices $X,Y$ studied in~\cite{Lin:2026Precision,Frenkel:2026Shape}, with Hamiltonian
\be
    H=\frac{1}{2N}\Tr(P_X^2+P_Y^2)+\frac{N}{2}\Tr\left(\omega^2(X^2+Y^2)-\lambda[X,Y]^2\right).
    \label{eqn:bosonic-hamiltonian}
\ee
We will compute the same three quantities as in table~1 of~\cite{Frenkel:2026Shape},
\be
    e=\lim_{N\to\infty}\frac{E_0}{N^2},\qquad r_2=m(X^2+Y^2),\qquad
    r_4=\frac14 m(X^4+Y^4+2XYXY).
    \label{eqn:bosonic-observables}
\ee
Knowing $e$ as a function of $\omega$ and $\lambda$ already determines $r_2=2\partial_{\omega^2}e$ and $m([X,Y]^2)=-2\partial_\lambda e$. This is why we picked a different quartic operator to test the resummation on.

\begin{figure}[!ht]
    \centering
    \includegraphics[width=.88\linewidth,trim=11 11 11 13,clip]{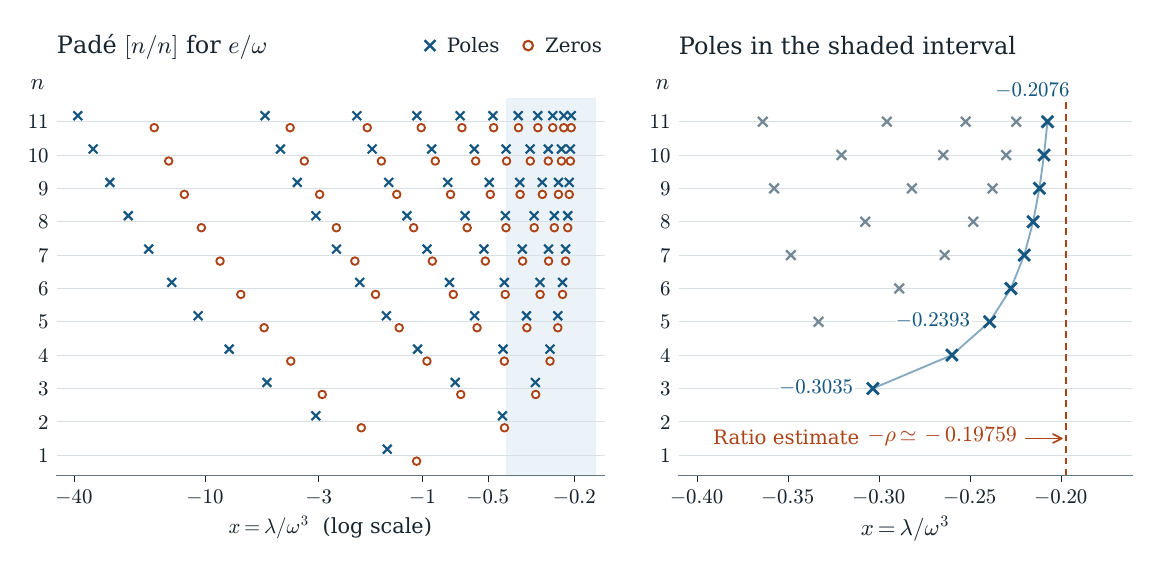}
    \caption{The poles and zeroes of the $[n/n]$ Pad\'e approximants to $e/\omega$ interlace on the negative real axis. We have offset them vertically for clarity. The dashed line is the estimate of the branch point from the ratios of successive coefficients in~\eqref{eqn:bosonic-energy-series}.}
    \label{fig:bosonic-pade}
\end{figure}

There were two seemingly different prescriptions used in~\cite{Frenkel:2026Shape} to resum the perturbative series for the connected correlators of pairs of single traces.
One was to look at the poles of Pad\'e approximants to the ground state energy, guess that there was a branch cut starting somewhere around $x=\lambda/\omega^3=-0.2$ (see Fig.~\ref{fig:bosonic-pade}), and use the change of variables~\eqref{eqn:alternative-coordinate} before taking Pad\'e approximants to the correlators.
The other was to optimize the frequency for each correlator separately at each order, and apply a Shanks transformation~\cite{Shanks:1955Transformations} to the last three stationary values.
It is instructive to see how much of the success of the second prescription can be understood in terms of the singularity that went into the first.
\FloatBarrier

It is important here that we take $N$ to infinity before going to high orders in perturbation theory.
For \emph{any} negative $\lambda$ the potential in~\eqref{eqn:bosonic-hamiltonian} is unbounded below. Nevertheless the planar perturbation series for the energy has a nonzero radius of convergence.
Indeed, after accounting for the $1/n!$ from expanding the exponential, the number of planar diagrams at order $n$ grows only exponentially~\cite{Brezin:1978Planar}.
It is easy to see that the integrals over the times of the vertices cannot spoil this.
In units where $\omega=1$, fix the Euclidean time of one vertex in a connected vacuum diagram. To bound the time integral from above, drop all the factors of $e^{-|t_i-t_j|}$ except those along a spanning tree.
Integrating in from the leaves gives a factor of two for each of the remaining $n-1$ vertices.

Let us first locate the singularity a little more precisely. We have computed the planar perturbation series for $e$ and $r_2$ through order 23, and for $r_4$ through order 22.\footnote{It suffices to solve the stationarity equations for the planar energy through order 11. The error in the energy is quadratic in the errors in the variational parameters and hence starts at order 24. A source for $r_4$ counts as one power of the coupling, leaving us with $r_4$ through order 22.}
Write
\be
    \frac{e}{\omega}=\sum_{n=0}^\infty e_n x^n
    =1+\frac{x}{4}-\frac{11x^2}{64}+\frac{137x^3}{512}+\cdots .
    \label{eqn:bosonic-energy-series}
\ee
If $e_n\sim C(-\rho)^{-n}n^{-p}$, then $-e_n/e_{n-1}$ approaches $1/\rho$ with a correction of order $1/n$.
We fit the last three ratios to $(an+b)/(n+c)$ and take $\rho=1/a$.
Stopping at order ten gives $\rho\simeq 0.19776$, and going all the way to order 23 gives $\rho\simeq 0.19759$.
Fitting the coefficients of $\omega^2 r_4$ independently through orders ten and 22 gives $0.19784$ and $0.19760$ respectively.

Now suppose we had only computed ten orders, as in~\cite{Frenkel:2026Shape}. Making the change of variables~\eqref{eqn:frequency-map} we have
\be
    \frac{e}{\Omega}=\sqrt{1-u}\sum_{n=0}^\infty e_n
    \left(\frac{\alpha u}{(1-u)^{3/2}}\right)^n
    =1+\left(\frac{\alpha}{4}-\frac12\right)u+\cdots .
    \label{eqn:bosonic-frequency-series}
\ee
Minimizing the first order energy gives $\Omega^3-\omega^2\Omega=\lambda$, i.e.\ $\alpha=1$.
At this frequency the singularity at $x\simeq-0.198$ is at $u\simeq-0.29$. We are in trouble well before we get to $u=1$.
Instead, using just the energy estimate $\rho\simeq 0.19776$, we take $\alpha=3\sqrt{3}\rho/2\simeq 0.51379$ so that $x(-2)=-\rho$.
The coefficient of $u^{10}$ in~\eqref{eqn:bosonic-frequency-series} goes from $-5.72$ to $-0.000093$. That of $u^{10}$ in $\Omega^2 r_4$ goes from $76.5$ to $0.0020$.

In table~\ref{tab:bosonic-resummation} we go all the way to $\omega=0$, i.e.\ $u=1$, so that none of the terms in the series are suppressed by powers of $u$.
We first simply add up the terms through order ten in $e/\Omega$, $\Omega r_2$ and $\Omega^2 r_4$, and restore the powers of $\Omega=(\lambda/\alpha)^{1/3}$.
The relative error in $r_4$ is already below $0.01$.
Taking the median of the $[4/6]$, $[5/5]$ and $[6/4]$ Pad\'e approximants to each of the three series brings all three answers within the bootstrap bounds.
\begin{table}[htbp]
    \centering
    \small
    \begin{tabular}{@{}lccc@{}}
        \toprule
        & $e$ & $r_2$ & $r_4$ \\
        \midrule
        Through $u^{10}$ & $0.7080275$ & $1.1518048$ & $0.3678025$ \\
        With Pad\'e & $0.7078422$ & $1.1543655$ & $0.3706755$ \\
        Single-trace ansatz~\cite{Frenkel:2026Shape} & $0.7078415$ & $1.1543676$ & $0.3706686$ \\
        Bootstrap~\cite{Lin:2026Precision} & $[0.707832,0.707868]$ & $[1.15420,1.15460]$ & $[0.37055,0.37085]$ \\
        \bottomrule
    \end{tabular}
    \caption{The massless two-matrix model at $\lambda=1$. The first two rows use the same ten orders of perturbation theory and the same frequency. The third uses the variational wavefunction with words through length eight and cumulants through length twelve.}
    \label{tab:bosonic-resummation}
\end{table}

We now compare with the frequency chosen by the principle of minimal sensitivity.
As in \S\ref{ssec:optimized-frequency}, replace $\omega^2$ by $\Omega^2+\delta(\omega^2-\Omega^2)$ and $\lambda$ by $\delta\lambda$ in~\eqref{eqn:bosonic-hamiltonian}, and denote the resulting energy and radius by $e_\delta$ and $r_{2,\delta}$.
Define $b_n(\alpha)$ to be the coefficient of $(\delta u)^n$ in the expansion of the rescaled radius $\Omega r_{2,\delta}$. At fixed $\omega$ and $\lambda$ the Feynman--Hellmann theorem gives
\be
    \frac{\partial e_\delta}{\partial\Omega}=\Omega(1-\delta)r_{2,\delta}
    =(1-\delta)\sum_{j=0}^\infty b_j(\alpha)(\delta u)^j .
    \label{eqn:bosonic-feynman-hellmann}
\ee
When we truncate at order $\delta^n$ and set $\delta=1$, all but the last term cancel, giving
\be
    \frac{\partial e^{(n)}}{\partial\Omega}=b_n(\alpha)u^n .
    \label{eqn:bosonic-stationarity}
\ee
Optimizing the energy at order $n$ amounts to setting the $n$-th order correction to the \emph{radius} to zero, just as we saw at first order in~\eqref{eqn:oscillator-width}.

To understand the zeroes of $b_n$ it is important that there seems to be a \emph{second} singularity.
Using our estimate of $\rho$ from all 23 orders of the energy now gives $\alpha=3\sqrt{3}\rho/2\simeq 0.51336$. At this value of $\alpha$ the last several $b_n$ are all positive.
Extrapolating their ratios as above suggests a singularity at $u=r_+\simeq 1.33$. We find essentially the same value from $e/\Omega$ and $\Omega^2r_4$.
To make sense of a singularity at $u>1$, keep $\lambda$ fixed and write
\be
    \frac{\omega^2}{\lambda^{2/3}}=\frac{1-u}{(\alpha u)^{2/3}}.
    \label{eqn:bosonic-mass-variable}
\ee
We have simply continued through zero mass to negative mass squared. Varying $\alpha$ moves $r_+$ around, but the inferred value of $\omega^2/\lambda^{2/3}$ stays close to $-0.426$.
Of course this is a statement about the analytic continuation of the planar answer. For negative mass squared the potential is unbounded below along the commuting directions.

\begin{figure}[htbp]
    \centering
    \includegraphics[width=\linewidth]{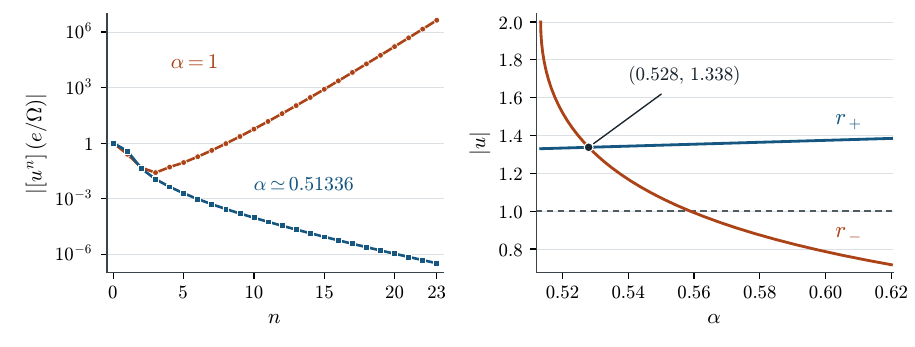}
    \caption{Left, the absolute values of the coefficients of $u^n$ in~\eqref{eqn:bosonic-frequency-series} at the Gaussian variational frequency and at the frequency obtained from the negative coupling singularity. Right, the smaller of $r_-$ and $r_+$ is largest where the curves cross. The dashed line is the massless limit $u=1$.}
    \label{fig:bosonic-frequency}
\end{figure}

Denote by $-r_-$ the first value of $u$ we encounter as we go down the negative real axis for which $x(u)=-\rho$.
As we increase $\alpha$ from $0.51336$, $r_-$ decreases from two, whereas $r_+$ increases (Fig.~\ref{fig:bosonic-frequency}).
Suppose these two singularities give the dominant contributions to $b_n$, so that up to powers of $n$ we have
\be
    b_n\sim \frac{A_+}{r_+^n}+(-1)^n\frac{A_-}{r_-^n}.
    \label{eqn:bosonic-two-singularities}
\ee
For positive $A_\pm$ the two terms can cancel at odd orders. At large $n$ they can only be comparable if $r_+$ and $r_-$ are very nearly equal.
But this is precisely how we would have chosen $\alpha$ to maximize the radius of convergence, assuming there are no closer singularities!

Equating $r_-$ and $r_+$ gives $r_-=r_+\simeq 1.338$ at $\alpha\simeq 0.528$.
For comparison, the stationary point of the ninth order energy is at $\alpha_9\simeq 0.589$, and by order 23 we are at $\alpha_{23}\simeq 0.552$.
The powers of $n$ we dropped in~\eqref{eqn:bosonic-two-singularities} can easily account for this slow approach. For example, a relative factor of $n^p$ between the two terms would require $n\log(r_+/r_-)$ to grow as $\log n$ at the zero.
Fitting $\log\alpha_n$ to a constant plus $(a\log n+b)/n$ at odd orders from 11 through 23 gives $\alpha_\infty\simeq 0.528$.
It is interesting that the relative difference between this and the frequency parameter $0.51336$ we obtained by considering just the negative coupling singularity is only about $0.03$.

This picture also suggests why the Shanks transformation works so well.
If the two singularities dominate, we expect the error to decrease roughly geometrically as we go from one odd order to the next, even at $u=1$. In fact the exponential factor alone would give a ratio of $1/1.338^2\simeq 0.56$.
Given three consecutive estimates $a,b,c$ we can estimate the ratio by $(c-b)/(b-a)$ and sum the geometric series of corrections. This gives the Shanks transformation~\cite{Shanks:1955Transformations},
\be
    c\ \longrightarrow\ c-\frac{(c-b)^2}{c-2b+a}.
    \label{eqn:bosonic-shanks}
\ee
In the massless theory at $\lambda=1$ the stationary energies at orders five, seven and nine are $0.7096364$, $0.7084224$ and $0.7080510$.
Applying~\eqref{eqn:bosonic-shanks} gives $0.7078873$, already quite close to, though slightly above, the bootstrap interval in table~\ref{tab:bosonic-resummation}.

Finally, let us return to the ten connected correlators in eq.~(3.26) of~\cite{Frenkel:2026Shape}. At $x=100$ the median absolute relative difference between the last stationary estimates and the large-$N$ extrapolations of the Monte Carlo data is $0.0239$. Applying the Shanks transformation reduces this to $0.00126$.
We can now dispense with the search for stationary points altogether and use $\alpha=0.51379$ from the tenth order energy for all ten correlators.\footnote{For traces of lengths $k$ and $l$ we multiply the covariance by $\Omega^{(k+l)/2}$ before expanding in $u$. We factor out any leading power of $u$, take the median over near-diagonal Pad\'e approximants through the remaining order, discarding those with poles between zero and the evaluation point, and put back the factors we stripped off.}
The median absolute relative difference is then $0.00047$. Both $0.00126$ and $0.00047$ are smaller than the median relative uncertainty of $0.0017$ in the Monte Carlo data. The comparison gives little evidence for preferring one resummation over the other.
Thus to get very close to the optimal frequency it sufficed to locate the cut at negative coupling. To understand where the stationary points themselves were going we had to look on the other side of the origin as well. Here we had room to spare. Even at zero mass we were evaluating the series at $u=1$, well inside the apparent radius of convergence $r_+\simeq1.33$. We will lose this advantage in BMN.

\subsection{BMN at Negative Coupling}\label{ssec:analytic-bmn}

\begin{figure}[!htbp]
    \centering
    \includegraphics[width=\linewidth]{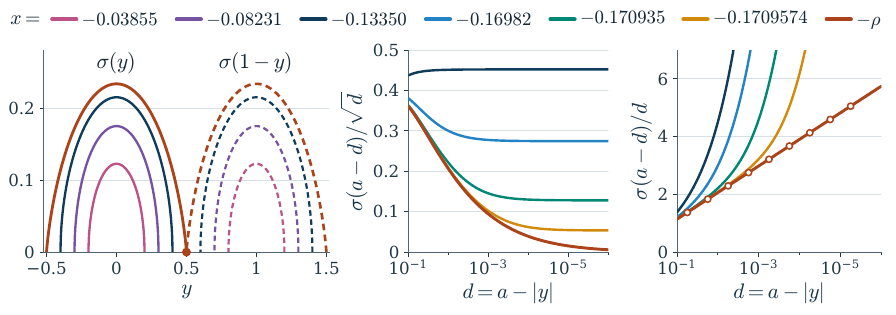}
    \caption{Colors indicate the coupling $x=216\lambda/\mu^3$. Left, the localization density (solid) first touches the image (dashed) due to the pole at $y-y'=1$ when $x=-\rho\simeq-0.17095783$. The other two panels show the last five couplings in the legend. Middle, the coefficient of $\sqrt d$ goes to zero as $x\to-\rho$. Right, the circles show the numerical solution at $x=-\rho$ and the straight line gives the prediction~\eqref{eqn:bmn-critical-density} including the term linear in $d$.}
    \label{fig:bmn-negative-edge}
\end{figure}

In this section we use localization to see what limits the perturbative expansion of the protected BMN moments. At negative coupling the eigenvalues of the localization matrix spread out along the imaginary axis. The force between two eigenvalues has a pole at unit separation; we can write this part of the force as an attraction to two fictitious copies of the distribution shifted one unit to either side. In Fig.~\ref{fig:bmn-negative-edge} we show the copy on the right with dashed lines. Notice that the image of the \emph{leftmost} eigenvalue pulls the \emph{rightmost} eigenvalue outwards.

When the distribution first touches its image, the two outermost eigenvalues are precisely one unit apart. We find that this happens at $x\simeq-0.171$. At a distance $d$ from either edge the density now vanishes as $d\log(1/d)$ instead of $\sqrt d$. The resulting logarithmic branch point sets the radius of convergence of $t(x)$. We will see that expanding in $t$ accounts for most of the leading non-analytic term in the fourth moment.

Let $q$ be an eigenvalue of the localization matrix in the conventions of eq.~(4.7) of~\cite{Asano:2018Spherical}, with $N_5=1$. At small positive $x$ the eigenvalues fill out a semicircle of radius $\sqrt{x}$ to leading order. At $x=-\tau<0$ write $q=iy$ and denote the support of $y$ by $[-a,a]$. Normalizing the density $\sigma$ to $\tau$ removes the coupling from the saddle point equation,
\be
    2y=\operatorname{P.V.}\!\int_{-a}^a dy'\,\sigma(y') K(y-y'),\qquad
    K(v)=\frac1v+\frac{2v}{1-v^2}-\frac{v}{4-v^2}.
    \label{eqn:bmn-continued-saddle}
\ee
The first term gives the usual eigenvalue repulsion. Writing the second as $-1/(v-1)-1/(v+1)$ we recognize the attraction to the images at $y'\pm1$. The last term is regular for all separations of interest.

Since $\sigma$ is even, the image on the right has density $\sigma(y-1)=\sigma(1-y)$. The gap between the two distributions is $(1-a)-a=1-2a$, so they first touch at $a=1/2$. To find the corresponding coupling we fix $a$, solve the linear equation~\eqref{eqn:bmn-continued-saddle} and integrate the density,
\be
    \tau=\int_{-a}^a dy\,\sigma(y),\qquad
    M_{2p}=\int_{-a}^a dy\,y^{2p}\sigma(y),\qquad
    1-t(-\tau)=\frac{4M_2}{\tau^2}.
    \label{eqn:bmn-endpoint-moments}
\ee
At contact we find
\be
    \rho\equiv\tau(1/2)\simeq 0.17095783,\qquad t_\star\equiv t(-\rho)\simeq -0.320603.
    \label{eqn:bmn-cut-location}
\ee
In Appendix~\ref{app:negative-coupling} we show that $x=-\rho$ is a branch point and that there is no singularity of $t(x)$ closer to the origin.

The density remains peaked at the origin. To see what changes at the edge, let $d=a-|y|$ and divide $\sigma(y)$ by $\sqrt d$. For every $a<1/2$ we obtain a nonzero limit. As we approach contact this limit goes to zero. For instance, at $a=0.49$ it is $0.274$, while at $a=0.4999$ it is only $0.0535$. We can read off the coefficient of the square root directly from the rate at which the endpoints move (Appendix~\ref{app:negative-coupling}),
\be
    \lim_{d\to0^+}\frac{\sigma(a-d)}{\sqrt d}
    =\frac{2}{\pi}\sqrt{\frac{d\tau}{da}}
    \ \longrightarrow\ 0\qquad (a\to 1/2).
    \label{eqn:bmn-edge-amplitude}
\ee
At contact we find instead $\sigma(1/2-d)\sim 0.3998\,d\log(1/d)$. Dividing by $d$ makes the logarithm particularly easy to see in the right panel.

There are close precedents for this behavior. Kazakov, Kostov and Nekrasov~\cite{Kazakov:1998KP} described a collision of shifted cuts at negative coupling in the dimensional reduction of four-dimensional super Yang--Mills theory. The saddle point equation they wrote down for the six-dimensional reduction actually coincides with ours for equal deformation parameters (Appendix~\ref{app:negative-coupling}). The logarithm at the edge is familiar from the $O(2)$ model on a random lattice~\cite{Kostov:1992Multicritical,Eynard:1995More}. Indeed, by evenness we can replace $1/(1-y+y')$ by $1/(1-y-y')$ under the integral. Together with $1/(y-y')$ this gives precisely the singular part of the $O(2)$ kernel near the right endpoint.

\begin{figure}[!htbp]
    \centering
    \includegraphics[width=.90\linewidth]{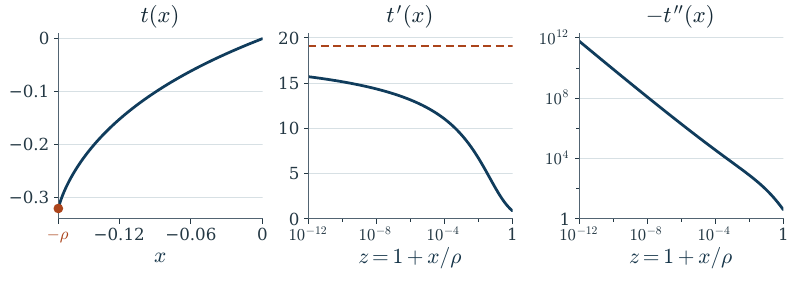}
    \caption{The protected coordinate and its first two derivatives with respect to $x$. The dot marks $x=-\rho$. In the last two panels we approach the branch point from the right. Even at $z=10^{-12}$ the slope is only $15.71$, compared with its limiting value $19.12$ (dashed), while $-t''(x)\simeq 6.09\times10^{11}$.}
    \label{fig:bmn-branch}
\end{figure}

The singularity is barely visible in the second moment (Fig.~\ref{fig:bmn-branch}).

Writing $z=1+x/\rho$ we find
\be
    1-t(x)=1.32060\ldots-3.269319\ldots\,z
    +20.2844\ldots\,\frac{z}{\log(1/z)}\big(1+o(1)\big).
    \label{eqn:bmn-protected-branch}
\ee
Both $t$ and its first derivative stay finite. It is the second derivative that diverges.

The same logarithm appears in the fourth moment. We can use it to see why expanding in $t$ works so well. If $(2\mu/3)^2 D_4$ were analytic in $t$ at $t_\star$, the term linear in $t-t_\star$ would have to account for \emph{both} the $z$ and the $z/\log(1/z)$ terms in its expansion. Matching the former predicts a coefficient of $148.08$ for the latter. The actual coefficient is $160.73$ (Appendix~\ref{app:negative-coupling}).

We have thus accounted for about $92\%$ of this coefficient just by changing variables. The remainder still limits the radius of convergence. For example, writing $h=t-t_\star$ we find
\be
    \frac{D_4}{D_2^2}=A+B h+C\,\frac{h}{\log(1/h)}\big(1+o(1)\big),\qquad
    C\simeq 2.22 .
    \label{eqn:bmn-negative-fourth-ratio}
\ee
Even in $t$ the Taylor series of this ratio cannot converge at $\mu=2$, where $t(27)\simeq0.762$.

So far we have used only protected moments. To choose the frequency in \S\ref{ssec:optimized-frequency} we assumed that the same branch point limits the perturbation series for the \emph{unprotected} mean square extent $W=(2s+r)/3$. This is far from automatic. A singularity contributing equally to $s$ and $r$ would drop out of $D_2=s-r$ altogether.

We can estimate the location of the cut from perturbation theory alone. As a check, the coefficient ratios of $1-t$ give $\rho\simeq0.17102$ at order eight and $0.17094$ at order $96$. We repeat the test for $W$, $m(X^4)$, the average commutator $\bar C$ of~\eqref{eqn:ordering-inputs} and $C_{33}$.
For each observable $O$ we define the coefficients $b_j(\alpha)$ by reexpanding in $u$,
\be
    \left(\frac{\mu}{6}\right)^d O=\sum_{j=0}^\infty c_j x^j,\qquad
    \Omega^d O=\sum_{j=0}^\infty b_j(\alpha)u^j
    =\sum_{j=0}^\infty c_j\frac{(\alpha u)^j}{(1-u)^{(3j+d)/2}},
    \label{eqn:bmn-frequency-observables}
\ee
with $d=1$ for $W$ and $d=2$ for the quartics.
We fit the last three ratios of the $c_j$ as in \S\ref{ssec:analytic-bosonic}. For a second estimate we fix $\alpha=1$ and fit the ratios of the $b_j$ to locate a singularity at $u=-r_-$. From the latter fit we infer $\rho=\alpha r_-/(1+r_-)^{3/2}$.
\begin{table}[htbp]
    \centering
    \small
    \begin{tabular}{@{}lccccccc@{}}
        \toprule
        $O$ & Last order & $\rho$ from $x$ & $\rho$ from $u$ & $\alpha_3$ & $\alpha_5$ & $\alpha_7$ & $\alpha_9$ \\
        \midrule
        $W$      & 9 & 0.17094 & 0.17139 & 0.5103 & 0.5005 & 0.4946 & 0.4909 \\
        $\bar C$ & 8 & 0.17122 & 0.17075 & 0.4742 & 0.4750 & 0.4743 & -- \\
        $m(X^4)$ & 8 & 0.17148 & 0.17103 & 0.5102 & 0.4949 & 0.4837 & -- \\
        $C_{33}$ & 8 & 0.17799 & --      & 0.6476 & 0.6079 & 0.5871 & -- \\
        \bottomrule
    \end{tabular}
    \caption{Estimates of $\rho$ from the last three coefficient ratios in $x$ and in $u$ at $\alpha=1$, and the stationary values of $\alpha$ at odd orders for each observable separately. For $C_{33}$ the fit in $u$ does not give a singularity on the negative real axis. We have used no input from localization. We return to the last four columns in \S\ref{ssec:analytic-resummation}.}
    \label{tab:bmn-frequency-tests}
\end{table}

The first three rows of table~\ref{tab:bmn-frequency-tests} would have led us to put the singularity at $x\simeq-0.171$. The two fits in each row of course use the same perturbative data. What is interesting is the agreement with~\eqref{eqn:bmn-cut-location}, particularly for $\bar C$ which distinguishes orderings of the matrices that localization is insensitive to. For $C_{33}$ it is much harder to tell where the cut starts. Even for the first three observables, eight or nine orders give us little information about the nature of the singularity.
\FloatBarrier

\subsection{BMN at Infinite Coupling}\label{ssec:analytic-infinite}

We now follow the same ratio $D_4/D_2^2$ to the other end of the physical range of $t$. At infinite coupling the factor $(1-t)^2$ in the denominator vanishes. Writing $\delta=1-t$ and setting $\lambda=1$, we find from the strong coupling expansion of the localization saddle~\cite{Asano:2018Spherical,Asano:2026NS5} (Appendix~\ref{app:resummation})
\be
    \begin{aligned}
    D_2&=\left(\frac{\delta}{18}\right)^{1/3}
        \left(1-\frac{4\sqrt{3}}{5\pi}\sqrt{\delta}+o(\sqrt{\delta})\right),\\
    \frac{D_4}{D_2^2}&=\frac94-\frac{3\sqrt{3}}{7\pi}\sqrt{\delta}+o(\sqrt{\delta}).
    \end{aligned}
    \label{eqn:bmn-protected-endpoint}
\ee
The first non-analytic term in $(2\mu/3)^2D_4$ is thus of order $(1-t)^{5/2}$. Dividing by $(1-t)^2$ exposes a square root branch point in the ratio of~\eqref{eqn:bmn-negative-fourth-ratio}.

Since $s-r=D_2$ is itself non-analytic, we might hope to have taken care of this singularity by dividing out the widths in \S\ref{ssec:recipe}. In fact, if $r$ tends to a finite nonzero constant, \emph{at least one of the four vertices entering $D_4$ must still be non-analytic at $t=1$}. Let us see why.

The pairings in~\eqref{eqn:protected-moments} give $2s^2+2r^2-4sr=2D_2^2$. There are no trees made out of cubic vertices for any of the four orderings, so that
\be
    D_4-2D_2^2=I(X^4)+I(T^4)-4I(X^2T^2)-2I(XTXT).
    \label{eqn:bmn-angular-protected}
\ee
Writing
\be
    g_X=\frac{I(X^4)}{s^2},\qquad g_T=\frac{I(T^4)}{r^2},\qquad
    g_{XT}=\frac{2I(X^2T^2)+I(XTXT)}{sr},
    \label{eqn:bmn-endpoint-vertices}
\ee
and $d=D_2/r$, so that $s/r=1+d$, we have
\be
    \frac{D_4}{D_2^2}-2=g_X+\frac{2(g_X-g_{XT})}{d}
                         +\frac{g_X+g_T-2g_{XT}}{d^2}.
    \label{eqn:bmn-endpoint-cancellation}
\ee
Suppose all three $g$'s were analytic at $t=1$. Since $d$ goes as $\delta^{1/3}$ and the left hand side stays finite, both numerators over $d$ and $d^2$ must vanish at $t=1$. A term linear in $\delta$ in the last numerator would give a term of order $\delta^{1/3}$, absent in~\eqref{eqn:bmn-protected-endpoint}. Thus $g_X+g_T-2g_{XT}=O(\delta^2)$, leaving us with $g_X(1)+O(\delta^{2/3})$ on the right hand side. We have missed the square root.

This argument tells us neither which vertex is singular nor the power of $1-t$ we should expect in it. A term of order $\delta^{7/6}$ in the last numerator of~\eqref{eqn:bmn-endpoint-cancellation} would already give us a square root upon dividing by $d^2$.

The distinction from the bosonic model is particularly simple in the frequency optimized expansion. Substituting $x=\alpha u/(1-u)^{3/2}$ into the strong coupling expansion of $1-t$ in \S\ref{ssec:localization} gives
\be
    4\Omega D_2=\frac{1-t(x)}{\sqrt{1-u}}\sim\frac{4\sqrt{2}}{3\sqrt{\alpha}}(1-u)^{1/4},\qquad u\to 1.
    \label{eqn:bmn-frequency-endpoint}
\ee
In the bosonic model we could move both singularities outside the unit disk. Here even the series for the difference of the two variances, in units of $1/\Omega$, encounters a branch point right at $u=1$ for \emph{any} choice of $\alpha>0$.

\subsection{How the Two Singularities Enter the Resummation}\label{ssec:analytic-resummation}

Let us return to the last four columns of table~\ref{tab:bmn-frequency-tests}. Here we let the principle of minimal sensitivity pick the frequency. Since the ground state energy vanishes identically we have to do this for the individual observables.
Truncating~\eqref{eqn:bmn-frequency-observables} at order $n$, dividing by $\Omega^d$ and differentiating at fixed $\mu$ and $\lambda$, we again find that all but the last order cancel,
\be
    \Omega^{d+1}\frac{\partial O^{(n)}}{\partial\Omega}
    =-u^n\big[(2n+d)b_n(\alpha)+\alpha b_n'(\alpha)\big].
    \label{eqn:bmn-stationary-frequency}
\ee
In particular, just as in the bosonic model, the equation for $\alpha_n$ is independent of the coupling. For the four observables in the table we give the positive root at odd orders.
Optimizing $W$ at ninth order gives us almost the same frequency as optimizing $\bar C$ at third order.

To understand where these numbers are coming from, let us first apply frequency optimization to $D_2$ itself. In the bosonic model we followed the stationary points of the energy by comparing the contributions of the singularities at $-r_-$ and $r_+$. For $4\Omega D_2$ we know from~\eqref{eqn:bmn-frequency-endpoint} that we should take $r_+=1$ in~\eqref{eqn:bosonic-two-singularities}. The contribution of this endpoint to the stationarity equation falls off as a power of $n$, whereas that of the cut at $-r_-$ has in addition a factor of $(-r_-)^{-n}$.
If the two are to cancel at large $n$ we should have $r_-\to 1$, i.e.\ $x(-1)=-\alpha/(2\sqrt{2})\to-\rho$.
On this assumption we would predict $\alpha_\infty=2\sqrt{2}\rho\simeq 0.48354$. Following the stationary point of $D_2$ closest to this value at \emph{even} orders we find $\alpha_8\simeq 0.51663$, $\alpha_{32}\simeq 0.49869$ and $\alpha_{96}\simeq 0.49002$.

Turning this around, suppose we had tried to infer the location of the cut from the stationary frequencies alone. Dividing the last entry in each row of table~\ref{tab:bmn-frequency-tests} by $2\sqrt{2}$ we would have obtained $\rho\simeq 0.174$, $0.168$, $0.171$ and $0.208$ respectively.
Again it is $C_{33}$ which would have led us astray.
Of course in doing this we have assumed that the unprotected observables also have a singularity at $u=1$. For example, if $W$ goes to a nonzero constant as $\mu\to0$ along the planar trivial vacuum branch, $\Omega W$ does too. It is then the manner in which $W$ approaches its limiting value that matters for this argument.

In the actual resummation we use just the location of the \emph{negative} coupling singularity to fix the frequency. Our choice $\alpha=3\sqrt{3}\rho/2\simeq0.44416$ in \S\ref{ssec:optimized-frequency} takes $-r_-$ all the way to the turning point $u=-2$ of~\eqref{eqn:frequency-map}.
For $4\Omega D_2$ moving the cut out this far cannot increase the radius of convergence past one. It does suppress the alternating contribution to $b_n$ by a factor of $2^{-n}$, up to powers and logarithms of $n$. By comparison, expanding $(1-u)^{1/4}$ in~\eqref{eqn:bmn-frequency-endpoint} gives coefficients falling off as $n^{-5/4}$. Even at $u=1$ the contribution of this term is summable, though the error in truncating it falls off only as $n^{-1/4}$.

To test this choice of frequency we hide the last known coefficient $c_n$ of each observable. Since it enters $b_n$ as $\alpha^n c_n$, we can predict it by setting $b_n=0$. For $W$, $\bar C$ and $m(X^4)$ the absolute relative errors are $0.00016$, $0.00008$ and $0.00016$ respectively, compared to $0.034$, $0.044$ and $0.043$ at $\alpha=1$.

This tests how much of the rapid growth of the coefficients we have accounted for. It tells us very little about the error at strong coupling. Take $\mu=2$ and $\lambda=1$. Summing the series for $\Omega W$ through ninth order at $u=0.93802$ and dividing by $\Omega$ gives $W\simeq 0.391748$. The $[4/5]$ and $[5/4]$ Pad\'e approximants give $0.392968$ and $0.392978$ respectively.
Their average gives our estimate $W=0.39297(18)$ in~\eqref{eqn:resummed-propagators}. Applying the scalar Pad\'e prescription of Appendix~\ref{app:resummation} to the two combinations in~\eqref{eqn:ordering-inputs} lets us determine all the cubic vertices without having to resum $C_{33}$ separately.

For the higher vertices we use $t$. To test this choice we repeat step~\ref{step:higher-vertices} of \S\ref{ssec:recipe} in $u$, keeping the propagators and cubic vertices fixed. We then put the trees and products back together and compare our predictions for $D_4,D_6$ and $D_8$ with localization before imposing any of the three values. At $\mu=1$ all three errors are smaller in $t$ (table~\ref{tab:bmn-vertex-coordinates}).

\begin{table}[htbp]
    \centering
    \begin{tabular}{lrr}
        \toprule
        Moment & Higher vertices in $t$ & Higher vertices in $u$ \\
        \midrule
        $D_4$ & $0.00475$ & $0.00787$ \\
        $D_6$ & $0.00394$ & $0.03410$ \\
        $D_8$ & $0.02657$ & $0.06855$ \\
        \bottomrule
    \end{tabular}
    \caption{Absolute relative errors in the protected moments at $\mu=\lambda=1$. In both columns we use $u$ for the propagators and cubic vertices and the same perturbative orders and Pad\'e prescription for the higher vertices.}
    \label{tab:bmn-vertex-coordinates}
\end{table}

Comparing the three moments at the $17$ masses we sampled in $0.5\leq\mu\leq16$, we find that $t$ gives the smaller error in $49$ of the $51$ cases. At all nine masses we sampled below $\mu=0.5$, $u$ does better for $D_4$ and $D_8$, while $t$ still does better for $D_6$.

The improvement at $\mu=1$ may seem surprising. Here $t(216)\simeq0.900$, almost three times the distance from the origin to the branch point at $t\simeq-0.321$. The advantage is that even a polynomial in $t$ can reproduce much of the logarithm in $x$. Let us try resumming $D_4/D_2^2$ itself, using its expansion through $t^7$.
\begin{table}[htbp]
    \centering
    \begin{tabular}{lrrr}
        \toprule
        $D_4/D_2^2$ & $\mu=2$ & $\mu=0.5$ & $\mu=0.1$ \\
        \midrule
        Taylor series through $t^7$ & $1.80657$ & $0.47387$ & $-0.03063$ \\
        $[3/4]$ Pad\'e & $2.11657$ & $2.17127$ & $2.18177$ \\
        $[4/3]$ Pad\'e & $2.11662$ & $2.17147$ & $2.18203$ \\
        Localization & $2.12100$ & $2.20088$ & $2.23504$ \\
        \bottomrule
    \end{tabular}
    \caption{Resumming the ratio $D_4/D_2^2$ directly. We use the same series through $t^7$ in the first three rows, evaluated at the three values of $t$ in table~\ref{tab:resummation-coordinates}. Neither Pad\'e approximant has a pole on $0\leq t\leq1$.}
    \label{tab:bmn-ratio-pade}
\end{table}

At $\mu=2$ taking Pad\'e approximants brings the relative error down from $0.15$ to about $0.002$ (table~\ref{tab:bmn-ratio-pade}). At $\mu=0.1$ the two approximants still agree to within $0.00026$, yet both underestimate the answer by about $0.053$.
At this last mass we are close enough to $t=1$ that keeping just the square root correction to $9/4$ in~\eqref{eqn:bmn-protected-endpoint} gives $2.23527$, already quite close to the answer $2.23504$. Between $t=0.99611$ and $t=1$ the ratio still has to increase by $0.015$. Over this same interval each of the two rational functions increases by only $0.0012$. Both have a finite slope where the exact answer has an infinite one.

For comparison, we can resum the individual vertices in~\eqref{eqn:bmn-angular-protected} and add back the pairings, as we will do in \S\ref{ssec:accuracy}. Dividing the result by $D_2^2$ gives $2.119(6)$ at $\mu=2$ and $2.01(75)$ at $\mu=0.1$. Here we have the additional difficulty of dividing a sum of nearly cancelling terms by a small number.

Let us follow two of these orderings through the resummation. For $XTXT$ the only nonvanishing pairing crosses, and there is no cubic vertex with both an $X$ and a $T$ leg. Thus $m(XTXT)=\kappa(XTXT)=I(XTXT)$. We find
\be
    \frac{I(XTXT)}{sr}=\frac{x}{12}-\frac{31x^2}{192}+\cdots
    =\frac{8t}{7}\left(\frac1{12}+\frac{3t}{98}+\cdots\right).
    \label{eqn:bmn-protected-ordering}
\ee
Keeping just the two terms displayed on the right and expanding back in $x$ using $t(x)$ from localization, we would predict a coefficient of $-447.40$ for $x^8$. The answer from eighth order perturbation theory is $-452.79$. Doing precisely the same thing for $I(X^2T^2)/(sr)$ gives $591.99$ instead of $1017.20$.

We can do considerably better for both orderings by using all the terms through seventh order and fitting the two functions $B_w(t)$ in~\eqref{eqn:protected-vertex} with a common denominator. Expanding back in $x$ we now predict $-452.800$ and $1017.185$, to be compared with $-452.795$ and $1017.199$ respectively.
Putting back the eighth order terms, evaluating at $t(27)$ and restoring the factor of $8t/7$ gives $I(XTXT)/(sr)\simeq0.09214(108)$ and $I(X^2T^2)/(sr)\simeq-0.02589(89)$. To get the moments we multiply by $sr$ and add back $sr$ for the second ordering only.
Once we impose $D_4$, the three numbers $m(X^4)$, $m(T^4)$ and $C_{63}$ fix both mixed orderings. At $\mu=2$ we then find $m(XTXT)/(sr)=0.09270(37)$, very close to the answer we started with.

In this last step we have put back the exact singular behavior at both negative and infinite coupling in \emph{one combination} of the vertices, namely~\eqref{eqn:bmn-angular-protected}. The two fourth moments $m(X^4)$ and $m(T^4)$ enter this combination only through their sum. Thus while we know exactly how fast the two variances approach one another, we cannot tell from localization whether the two fourth moments even agree at infinite coupling.

We have kept the predictions for both fourth moments obtained by resumming the vertices and stopped at $\mu=0.1$. To go much further it would be useful to understand how the singularity at $t=1$ arises in the individual vertices. We leave this to future work.

\FloatBarrier

\section{Results and Observations}\label{sec:results}

We now test the prescription of \S\ref{ssec:recipe} and use it to study the ground state at strong coupling. In \S\ref{ssec:accuracy} we use localization to help estimate our errors. We also check how far the resummed moments lie from the region allowed by positivity. In a separate calculation at $N=2$ we find that the resummed radius lies within the bootstrap bounds at all $23$ couplings we tested.

In \S\ref{sec:analytic-structure} we examined which variable to expand in. We now turn to the choice of what to resum. In \S\ref{ssec:single-trace-test} we find little advantage in going beyond free cumulants for the bosonic words in our sample. For six-fermion words, however, resumming the irreducible vertices considerably reduces the spread in our predictions.

In \S\ref{ssec:ground-state-shape} we present results for bosonic, fermionic and mixed words. For example, moving one $T$ past $f_A^\dagger$ in $m(f_A T^2 f_A^\dagger)$ eliminates the only non-crossing pairing and reduces the moment by more than two orders of magnitude at $\mu=0.5$. Finally, in \S\ref{ssec:strong-coupling-fermions} we use the mixed moments to look for fermionic annihilation operators which depend on the bosonic matrices. We trace the small improvement in going from cubic to quartic polynomials to a near cancellation between six-point vertices and trees of shorter vertices. We then test whether a similar cancellation at eight points is consistent with positivity.

\subsection{Error Measures of the Resummation}\label{ssec:accuracy}

Before imposing the values of $D_4,D_6$ and $D_8$ in step~\ref{step:localization} of \S\ref{ssec:recipe} we already have predictions for all three. For example, to compute $D_8$ we expand $(X+iT)^8$ and add up the moments we obtained in step~\ref{step:reconstruction} with the appropriate signs. The only input from localization so far is $D_2$.
At $\mu=2$ we find $D_8\simeq0.018049(102)$, while localization gives $0.017992$. The relative errors in $D_4$, $D_6$ and $D_8$ are $-0.00097$, $+0.00003$ and $+0.00321$ respectively.

\begin{figure}[htbp]
    \centering
    \includegraphics[width=\linewidth]{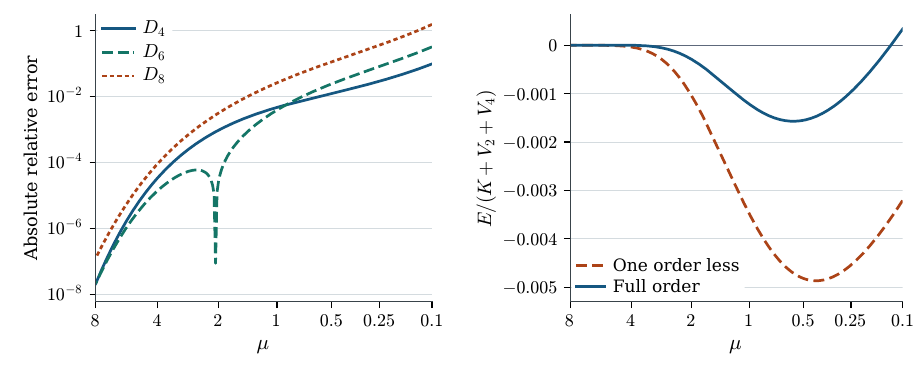}
    \caption{Left, the absolute relative errors in the three localizable moments before imposing their values. The dip near $\mu=2$ is the cancellation in~\eqref{eqn:accuracy-six}. Right, the signed sum of the six terms in~\eqref{eqn:accuracy-energy} divided by the sum of the positive terms. For the dashed curve we drop the last known coefficient of each unprotected series. In both panels the scale is linear in $\sinh^{-1}(2\sqrt\mu)$ and the coupling increases to the right.}
    \label{fig:bmn-accuracy}
\end{figure}

The very good agreement for $D_6$ is somewhat accidental. Denoting by $\kappa_j$ the free cumulants of $X+iT$, we have
\be
    D_6=5D_2^3+6D_2\kappa_4+\kappa_6.
    \label{eqn:accuracy-six}
\ee
At $\mu=2$ we underestimate the second term by $6.96\times10^{-5}$ and overestimate the third by $7.05\times10^{-5}$. In fact the relative error in $\kappa_6$ is $0.26$.
More generally, we expect to do considerably better for the moments than for the cumulants, since much of a long moment is made up of products of shorter moments which we know quite accurately.
At $\mu=0.5$ the absolute relative errors in $D_4$, $D_6$ and $D_8$ have grown to $0.013$, $0.024$ and $0.114$, and at $\mu=0.1$ to $0.099$, $0.326$ and $1.57$ (Fig.~\ref{fig:bmn-accuracy}). We will return to the large relative error in $D_8$ below.

A somewhat different check is to compute the expectation value of the Hamiltonian. Of course the perturbative expansion of the ground state energy vanishes term by term, so there is nothing to resum.
Instead let us write, in units of $N^2$ and with $\lambda=1$,
\be
    E=K+V_2+V_3+V_4+V_f+V_Y ,
    \label{eqn:accuracy-energy}
\ee
where the terms are respectively the kinetic energy, the boson mass term, the Myers term, the commutator squared term, the fermion mass term and the Yukawa coupling~\cite{Kim:2002Spectrum}.
To compute $K$ in perturbation theory we need never insert a momentum into a trace. Rescaling the coordinates and inversely rescaling their conjugate momenta gives the virial relation
\be
    2K=2V_2+3V_3+4V_4+V_Y .
    \label{eqn:accuracy-virial}
\ee
We use~\eqref{eqn:accuracy-virial} in perturbation theory and resum $K/\Omega$ in $u$ just as we did for $\Omega W$.

For the other five terms we use the moments we had at step~\ref{step:reconstruction}. In particular we compute $V_4$ by subtracting the two orderings of each pair of matrices, while the cubic vertices entering $V_Y$ were obtained by resumming~\eqref{eqn:ordering-inputs} separately.
At $\mu=2$ we find
\be
    \begin{aligned}
    E&\simeq 4.7791(78)+0.33359(18)-0.06403(12)\\
     &\qquad{}+4.510(16)-0.60315(24)-8.9583(93)\\
     &\simeq -0.0028(144).
    \end{aligned}
    \label{eqn:accuracy-energy-numbers}
\ee
Here we add up the six terms in each resummation before estimating the error. Dividing $E$ by $K+V_2+V_4$ we get $-0.0003(15)$ at $\mu=2$, $-0.0016(65)$ at $\mu=0.5$ and $0.0003(71)$ at $\mu=0.1$. The apparent improvement in the last number is due to a zero of the sum near $\mu=0.126$.
A negative answer is of course possible since the moments at this step need not be the moments of any state. Had we imposed the Ward identities and then used~\eqref{eqn:accuracy-virial} to compute $K$, the cancellation would have been automatic.

\subsubsection{A Comparison at \texorpdfstring{$N=2$}{N=2}}\label{sssec:accuracy-two}
It would be nice to have a comparably stringent test for an observable which we cannot compute by localization. For $SU(2)$ the recent bootstrap results of Matos, Vilas Boas and Zhao~\cite{Matos:2026Localisation} allow us to do this for the size of the ground state over an enormous range of couplings.
For the duration of this comparison we use their conventions for the matrices and their coupling $g$, so that $x=432g^2$. Write $A_3=\Tr\sum_{i=1}^3(X^i)^2$, $A_6=\Tr\sum_{i=4}^9(X^i)^2$ and
\be
    Q=\frac{A_3+A_6}{2},\qquad S=\frac{A_3}{3}-\frac{A_6}{6},\qquad
    R=\frac{4}{135}\langle Q\rangle,\qquad U=-\frac{2}{9}\langle S\rangle .
    \label{eqn:two-color-operators}
\ee
The radius plotted in Fig.~1 of~\cite{Matos:2026Localisation} is $\sqrt{\langle Q\rangle}$. We have normalized $R$ and $U$ to be one in the free theory about the trivial vacuum. Only $U$ is protected.
At this rank we use the oscillator expansion through order $x^8$, including the nonplanar contractions. We find $R=1-29x/40+\ldots$ and $U=1-7x/8+\ldots$. This tests the resummation independently of the planar single-trace ansatz.

There is a subtlety in making this comparison. There are two ground states, and perturbation theory about the trivial vacuum cannot distinguish between states which differ by instanton corrections.
We compare to the normalized projection $\ket{\Omega_T}/\sqrt{Z}$ of the trivial boundary state onto the ground state subspace. Here we write $Z=\braket{\Omega_T}{\Omega_T}$ for the Gram matrix element $G_{TT}$ of~\cite{Matos:2026Localisation}.
The bounds in their Fig.~1 are given for the two eigenstates $\ket{\Omega_\pm}$ of $S$ restricted to this subspace. Fortunately the same localization calculation also determines the probability
\be
    p_+=\frac{\langle S\rangle_T-\lambda_-}{\lambda_+-\lambda_-}
    \label{eqn:two-color-overlap}
\ee
of finding $\ket{\Omega_+}$ in our state, where $\lambda_\pm$ are the two eigenvalues.
We vary the two diagonal entries of $Q$ within their respective bounds and allow an arbitrary off-diagonal entry subject to the bounds on $\langle Q\rangle$ in \emph{any} ground state.\footnote{More explicitly, if the bounds without localization input are $\ell\leq\langle Q\rangle\leq h$, we impose $\ell\,\mathbf{1}\leq Q|_{\rm ground}\leq h\,\mathbf{1}$ on the two by two matrix and extremize its expectation value in $(\sqrt{1-p_+},\sqrt{p_+})$. We read the intervals off the vector graphics in Fig.~1 of~\cite{Matos:2026Localisation}, omitting the three weakest couplings for which we could not reliably resolve the interval.}

At finite $N$ we have to contend with factorial growth of the perturbative coefficients. For $Z$ it is particularly easy to see where this comes from. Define the Borel--Leroy transform $\mathcal B_b$ by dividing the $j$th coefficient by $(b)_j=\Gamma(b+j)/\Gamma(b)$. From eqs.~(6) and (7) of~\cite{Matos:2026Localisation}, with the normalization $Z(0)=1$, we have
\be
    \mathcal B_{3/2} Z(\xi)=\frac{1+\xi/8}{(1+\xi/2)^2}.
    \label{eqn:two-color-borel}
\ee
In particular the singularity we want to match to the stationary point of~\eqref{eqn:frequency-map} is now at $\xi=-2$ in the Borel plane.

There is a further complication with using $1-U$ as a coordinate -- $t$ actually turns around at $g\simeq0.979$. We thus apply frequency optimized perturbation theory directly in the Borel plane. A quadratic insertion puts one more power of the radial integration variable in the localization integral, so that $\mathcal B_{5/2}(ZU)$ gives precisely the right hand side of~\eqref{eqn:two-color-borel} again.
Motivated by this, for $F=R$ and separately for $F=\Delta\equiv R-U$ we expand
\be
    (1+\xi/2)\,\mathcal B_{5/2}(ZF)(\xi)
    \simeq P_n(u),\qquad
    \xi=\frac{\alpha u}{(1-u)^{3/2}},
    \label{eqn:two-color-map}
\ee
through order $u^n$. We have taken out one power of the double pole in~\eqref{eqn:two-color-borel}. For the unprotected observables this is a choice of resummation prescription.
We choose the stationary point of $P_n(u(\xi))$ at fixed $\xi$ for which $1/\alpha$ is closest to $1/(3\sqrt{3})$, corresponding to $\xi(-2)=-2$. For $R$ we find $1/\alpha\simeq0.2091,0.2046,0.2022$ at orders six, seven and eight.
We then undo the Borel transform,
\be
    F_n(x)=\frac{1}{Z(x)\Gamma(5/2)}
    \int_0^\infty da\,e^{-a}a^{3/2}\frac{P_n(u(ax))}{1+ax/2},
    \label{eqn:two-color-inverse}
\ee
and apply the Shanks transformation~\eqref{eqn:bosonic-shanks} to $a=F_6(x)$, $b=F_7(x)$ and $c=F_8(x)$.

\begin{figure}[htbp]
    \centering
    \includegraphics[width=\linewidth]{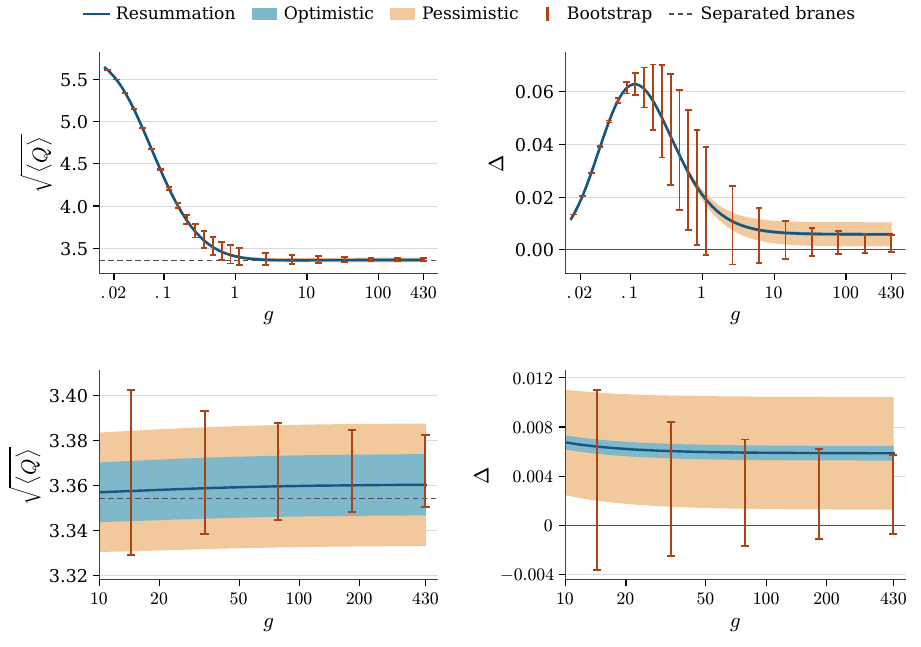}
    \caption{The $SU(2)$ radius and $\Delta=R-U$ of~\eqref{eqn:two-color-operators}. Below we magnify the region $g\geq10$. The vertical bars are the intervals inferred for the projected trivial vacuum from~\cite{Matos:2026Localisation}. On the right we subtract the exact $U$ from the bounds on $R$. At $g\simeq428$ our central value exceeds the upper bound of $0.00572$ by less than a quarter of the optimistic error.}
    \label{fig:bmn-two-colors}
\end{figure}

The result for the radius is within the bounds at all 23 couplings we could compare to (Fig.~\ref{fig:bmn-two-colors}).
At the largest of these, $g\simeq428$, we find $3.360(27)$ compared to the allowed interval $[3.350,3.383]$.
Taking $g$ all the way to infinity gives $3.3604(272)$, a relative difference of less than $0.002$ from the answer $\sqrt{45/4}\simeq3.3541$ for two separated D0-branes in the harmonic trap~\cite{Matos:2026Localisation}. We did not use this limiting value anywhere in the resummation.
It is instructive to subtract off the protected contribution. The difference $\Delta$ starts at $3x/20$, rises to $0.062916(27)$ near $g=0.115$ and decreases again. The resummed difference falls within the bounds at 22 of the 23 couplings and misses slightly at the last point.\footnote{The agreement is less impressive for higher moments of the radius. For $\langle Q^2\rangle$ we use the series through sixth order and increase the Borel--Leroy index to $7/2$, obtaining $167(14)$ at $g\simeq428$. Here we take the larger of twice the change on dropping one order and the change on fixing $\alpha=3\sqrt{3}$. Applying the triangle inequality to $Q\ket{\Omega_T}/\sqrt Z$ in the $\ket{\Omega_\pm}$ basis with the bounds in Fig.~3 of~\cite{Matos:2026Localisation} gives an upper bound of about $158$.}

It matters a great deal when we subtract $U$. At $g\simeq428$ we get $\Delta=0.00586(459)$ by resumming the difference, and $0.00127(540)$ by resumming $R$ and then subtracting the exact $U$.
We use this discrepancy to help estimate the error in Fig.~\ref{fig:bmn-two-colors}. For the optimistic error we simply take the change upon using orders five through seven in~\eqref{eqn:bosonic-shanks}.
We also repeat the calculation in two ways. First we fix $\alpha=3\sqrt{3}$ at all orders. Second we use the exact $U$ to obtain $\Delta$ from the resummed $R$ or $R$ from the resummed $\Delta$.
For the pessimistic error we take the largest of the two shifts and twice the optimistic error.
For both observables even the optimistic band overlaps the bootstrap interval at all $23$ couplings.

\subsubsection{The Effect of Imposing Positivity}\label{sssec:accuracy-positivity}

Positivity can be quite sensitive to small errors in the moments. As Lin illustrated in a one-matrix integral~\cite[Fig.~3]{Lin:2020Positivity}, the moment matrix can develop nearly null eigenvectors as we include higher powers of the matrix. A small error in the moments can then make a squared norm negative. For BFSS, Lin and Zheng~\cite[Fig.~2 and table~2]{Lin:2025MatrixTheory} found that the Monte Carlo estimate of the mean squared radius lies close to the bootstrap lower bound, attained at the tip of the allowed region. In bosonic BFSS the small island allowed at level $11$ lies near one tip of the much larger island allowed at level $10$~\cite[Fig.~2]{Lin:2026Precision}. In BMN we use positivity as an independent check on our resummation without assuming that the ground state saturates any bound. The distance to the allowed region vanishes everywhere inside it and so cannot bound our error from above.

At $\mu=2$ we find $C_{66}/s^2\simeq0.7560(9)$, comfortably within the bound~\eqref{eqn:sextet-bootstrap-bound} of $0.893$.
The difference between these two numbers tells us very little about the accuracy of our answer. More useful is to see how much we have to move all the moments to satisfy positivity simultaneously.
Let $m_{\rm resum}$ denote the moments we obtain upon putting the trees back together. In the first fit of \S\ref{ssec:positivity} we impose the equalities, holding fixed $s,C_{66},C_{63},m(X^4)$ and $m(T^4)$. Call the result $m_{\rm eq}$. In the second we impose positivity as well, obtaining $m_{\rm pos}$.

To give an idea of the size of this effect over all $15{,}276$ inequivalent words we have kept of lengths four through eight, let us group them according to their length and number of fermions.
For either $A=m$ or $A=\kappa$ we measure a change $\delta A$ by
\be
    \epsilon_A(\delta A)^2=\frac{1}{13}\sum_G
    \frac{\displaystyle\sum_{w\in G} N_w\,|\delta A(w)|^2/(r^{b_3}s^{b_6})}
         {\displaystyle\sum_{w\in G} N_w\,|A_{\rm resum}(w)|^2/(r^{b_3}s^{b_6})},
    \label{eqn:accuracy-displacement}
\ee
where $N_w$ counts the words related to $w$ by symmetry. We sum over all thirteen groups, using in both comparisons the denominator computed at step~\ref{step:reconstruction}.
For the cumulants this is precisely the norm used in~\eqref{eqn:positivity-fit}, up to an overall normalization.
Since the equalities are affine in the remaining cumulants, the first fit is an orthogonal projection. Thus in the second fit we are minimizing the distance to $\kappa_{\rm eq}$ just as well as to $\kappa_{\rm resum}$.\footnote{In the numerical minimization we leave a margin of $2\times10^{-7}$ on the eigenvalues of the reduced matrices whenever we have to impose positivity.}
For the moments we simply report how much they moved in the process.
\begin{table}[htbp]
    \centering
    \begin{tabular}{crrrr}
    \toprule
    &\multicolumn{2}{c}{Moments}&\multicolumn{2}{c}{Cumulants}\\
    \cmidrule(lr){2-3}\cmidrule(lr){4-5}
    $\mu$ & Equalities & Positivity & Equalities & Positivity\\
    \midrule
    $2$   & $0.0025$ & $0$       & $0.0544$ & $0$\\
    $1$   & $0.0103$ & $0.00050$ & $0.2080$ & $0.0030$\\
    $0.5$ & $0.0258$ & $0.00088$ & $0.4088$ & $0.0044$\\
    $0.1$ & $0.1222$ & $0.00204$ & $0.5540$ & $0.0187$\\
    \bottomrule
    \end{tabular}
    \caption{The relative changes~\eqref{eqn:accuracy-displacement} upon imposing the equalities, $A_{\rm eq}-A_{\rm resum}$, and the additional changes $A_{\rm pos}-A_{\rm eq}$ required by positivity.}
    \label{tab:accuracy-displacement}
\end{table}

At $\mu=0.1$ three of the 52 matrices still have negative eigenvalues after the first fit. A relative change of only $0.0020$ in the moments suffices to make all three positive (table~\ref{tab:accuracy-displacement}). By this point we have already moved the moments by $0.12$ in imposing the equalities. For the cumulants the corresponding change is as large as $0.55$.

There is considerable variation from word to word. For example, at $\mu=0.5$ we find, in the order $m_{\rm resum},m_{\rm eq},m_{\rm pos}$,
\be
    \begin{aligned}
    m(f_A T^2 f_A^\dagger)/r
    &\colon\quad 0.53845(186)\ \longrightarrow\ 0.536509(304)\ \longrightarrow\ 0.536510(227),\\
    m(f_{\uparrow 1}^2 f_{\downarrow 1} f_{\downarrow 1}^\dagger (f_{\uparrow 1}^\dagger)^2)
    &\colon\quad 0.15526(356)\ \longrightarrow\ 0.15736(164)\ \longrightarrow\ 0.15684(39).
    \end{aligned}
    \label{eqn:accuracy-positivity-examples}
\ee
In the first example the last step hardly changes the answer. In the second it undoes about a quarter of the change made in the first fit.
The shift $m_{\rm pos}-m_{\rm eq}$ gives us some idea of the error going \emph{into} the positivity fit. It tells us very little about the error remaining afterwards. At $\mu=2$ the shift vanishes for every word.

\subsubsection{Optimistic and Pessimistic Error Estimates}\label{sssec:accuracy-errors}

Here we introduce `optimistic' and `pessimistic' error estimates for our resummation. The optimistic estimate $\delta_{\text{opt}}$ assumes that we have found the correct resummation scheme that sufficiently quickly converges to the right answer. $\delta_{\text{opt}}$ therefore measures error by how quickly the resummation appears to be converging. The `pessimistic error' $\delta_{\text{pess}}$ instead assumes that something our preferred resummation is not optimal, and varies the resummation across various approximants, coordinates, and other elements of the scheme (see Appendix~\ref{app:resummation} for details) and estimates the error through the spread in predictions made. As a note of caution, $\delta_{\text{pess}}$ is only a good measure on resummation to the extent that there is no systematic overall error to our approach -- for example, one should be suspicious of these estimates near $\mu \sim 0.1$ due to our approach to the singularity at strong coupling (see the discussion in \S\ref{ssec:analytic-resummation}).

For $\delta_{\text{opt}}$ there is a simple problem with estimating the error by comparing two successive orders in perturbation theory. Consider again our prediction for $D_6$ before imposing its value. Near $\mu=0.51324$ the two curves obtained with and without the last term cross. At the crossing both give the same central value, $0.010959$, whereas the answer is $0.010711$. We would have assigned zero error to a number whose relative error is over $0.02$.
Changing the expansion parameter as in step~\ref{step:errors} of \S\ref{ssec:recipe} gives a relative shift of as much as $0.027$ at this point, so that we would quote $D_6=0.01096(29)$.

Let $\mathcal O_{u,t}$ be our prediction for an observable $\mathcal O$. The first subscript gives the expansion parameter for the propagators and cubic vertices and the second for the higher irreducible vertices. We replace $t$ by the variable $v$ of~\eqref{eqn:alternative-coordinate}, which maps the cut plane to the unit disk, and then replace $u$ by $v$ as well. This gives us $\mathcal O_{u,v}$ and $\mathcal O_{v,v}$.
There is one more comparison we can make without changing either expansion parameter. Recall that we computed $C_{66}-C_{33}$ twice in \S\ref{ssec:recipe}. In $\mathcal O_{\rm alt}$ we use the difference of the orderings of four matrices in place of the estimate from~\eqref{eqn:ordering-inputs}, keeping $\bar C$ fixed.

Denoting by $\mathcal O_{\rm prev}$ the result of dropping the last known term of each unprotected series, we take
\be
    \begin{aligned}
    \delta_{\rm opt}&=|\mathcal O_{u,t}-\mathcal O_{\rm prev}|,\\
    \delta_{\rm pess}&=\max\big\{2\delta_{\rm opt},\,
        |\mathcal O_{u,t}-\mathcal O_{u,v}|,\,
        |\mathcal O_{u,t}-\mathcal O_{v,v}|,\,
        |\mathcal O_{u,t}-\mathcal O_{\rm alt}|\big\}.
    \end{aligned}
    \label{eqn:accuracy-errors}
\ee
In each case we repeat the calculation up to the step at which we read off $\mathcal O$. Thus for a fitted moment we recompute the five quantities held fixed and redo both fits. For a ratio we take the ratio in each calculation, preserving the correlations between numerator and denominator. These are empirical estimates of the error, to which we assign no confidence level.

\subsubsection{A Check from Localization}\label{sssec:accuracy-localization}
Although the protected coordinate $t$ already inputs some localization data into the resummation, it does not bake in the values of the higher protected moments. We can therefore independently test our resummation by applying our procedure to the higher protected moments $D_4,D_6$ and $D_8$ and comparing with the exact answer we can extract from localization.

To do this we stop at step~\ref{step:reconstruction} of \S\ref{ssec:recipe}, just before imposing the three known values. At this stage changing our estimate of $C_{66}-C_{33}$ affects only the cubic vertices with two fermions, since $r$ and $s$ already fix the Myers vertex. Every vertex has an even number of fermionic legs, so in the absence of external fermions any fermion lines would have to form closed loops. There are no such loops in a tree. Thus $\mathcal O_{\rm alt}=\mathcal O_{u,t}$ for all three moments. The last term in~\eqref{eqn:accuracy-errors} vanishes. We cannot tell from this comparison how well varying $C_{66}-C_{33}$ estimates the error in moments containing fermions.

It is important to qualify that the known values of $D_4,D_6$ and $D_8$ did, however, enter our choice of error bars. For instance, how often would we have covered the discrepancy simply by doubling $\delta_{\rm opt}$? How much do we gain by also varying the expansion parameter? In choosing~\eqref{eqn:accuracy-errors} we were guided in part by how often the resulting intervals contained the answer from localization for $0.5\leq\mu\leq16$.
At 201 values of $\mu$ equally spaced in $\log\mu$ between $0.5$ and $16$, $384$ of the $603$ predictions are within $\delta_{\rm opt}$ of the answer, $516$ within $2\delta_{\rm opt}$ and all $603$ within $\delta_{\rm pess}$. Of course these are just three smooth curves sampled at many points.

\begin{figure}[htbp]
    \centering
    \includegraphics[width=\linewidth]{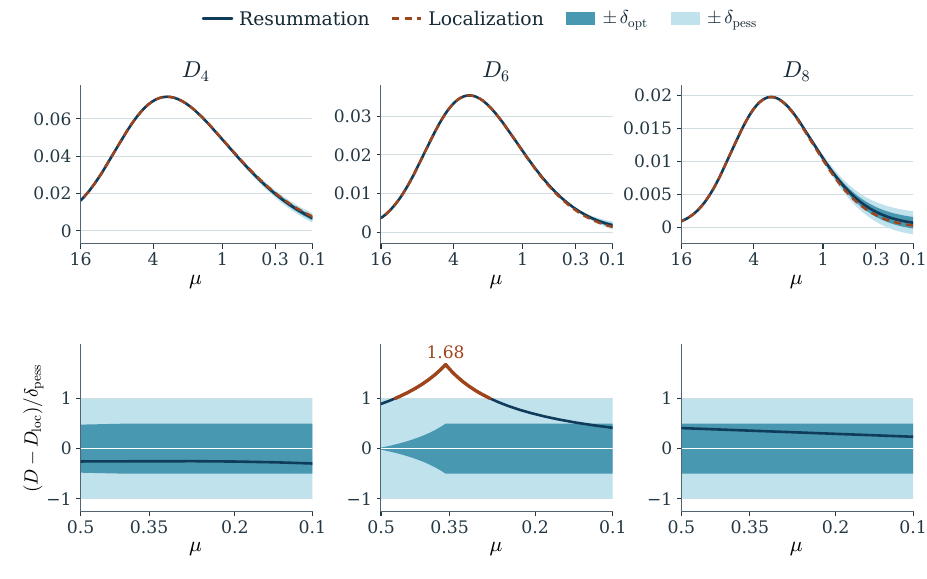}
    \caption{Above, our predictions for the three localizable moments before imposing their values, with the optimistic and pessimistic errors of~\eqref{eqn:accuracy-errors}. Below, we magnify the region $0.1\leq\mu\leq0.5$ on a scale linear in $\sqrt\mu$ and divide the signed discrepancy and both errors by $\delta_{\rm pess}$. The part of the $D_6$ curve outside the outer band is shown in red. The cusp in the lower $D_6$ panel arises because the term that sets $\delta_{\rm pess}$ changes at $\mu\simeq0.358$.}
    \label{fig:bmn-localization}
\end{figure}

Below $\mu=0.5$ we kept the prescription unchanged. The first exception is $D_6$ (Fig.~\ref{fig:bmn-localization}). We overestimate it by more than $\delta_{\rm pess}$ for $0.273\lesssim\mu\lesssim0.468$. Near $\mu=0.358$ we miss by $0.000324$ and estimate an error of $0.000193$. The discrepancy itself varies quite smoothly here. It is our estimate which dips, where twice the change on dropping one order crosses the largest change on varying the expansion parameter.

For $D_4$ and $D_8$ the pessimistic error covers the discrepancy all the way down to $\mu=0.1$. At this mass the discrepancies in $D_4,D_6$ and $D_8$ are $0.30$, $0.42$ and $0.24$ times our respective estimates.
To see how this squares with the relative error of $1.57$ in $D_8$, let us group the terms in $(X+iT)^8$ according to the number of $T$'s. We find
\be
    D_8\simeq 0.59652-2.00211+2.51623-1.40145+0.29149
    \simeq 0.00068(174),
    \label{eqn:accuracy-eight-cancellation}
\ee
to be compared with $0.000265$ from localization. We have lost the ability to distinguish $D_8$ from zero. A relative error of only $0.0014$ in $m(T^8)$ alone would suffice to account for the entire discrepancy.

\FloatBarrier

\subsection{How Important is the Single Trace Ansatz?}\label{ssec:single-trace-test}

For the two mixed orderings $X^2T^2$ and $XTXT$ of \S\ref{ssec:analytic-resummation}, passing to irreducible vertices amounts to subtracting one from $m(X^2T^2)/(sr)$ and leaving $m(XTXT)/(sr)$ alone.
Consider instead six copies of a single sextet matrix $X$. Writing $I_j=I(X^j)$, we have
\be
    m(X^6)=5s^3+6sI_4+3\frac{I_4^2}{s}+I_6.
    \label{eqn:single-trace-sixth-moment}
\ee
Dividing by $s^3$ before resumming takes care of the first term. We are still using the series for $m(X^6)/s^3$ to estimate, amongst other things, $6I_4/s^2$, when we have a longer series for $I_4/s^2$ itself.
If we resum the free cumulant $\kappa(X^6)$ we have only the last two terms to estimate. Even here we are estimating the square of a quantity we have already computed. Subtracting the three trees made out of two four-point vertices leaves us with $I_6$.

Let us see how much we gain at each of these steps. We use the same propagators and cubic vertices throughout, and for the longer words we resum in turn $m(w)$, $m(w)/Z_w$, $\kappa(w)/Z_w$ and $I(w)/Z_w$, where $Z_w=r^{b_3/2}s^{b_6/2}$.
In each case we use all the terms we know and the same prescription for fitting a common denominator. We stop at step~\ref{step:reconstruction} of \S\ref{ssec:recipe}, before imposing $D_4,D_6,D_8$, the Ward identities for the longer words or positivity. We apply~\eqref{eqn:accuracy-errors} to the observable of interest \emph{after} putting the moments back together.

\begin{figure}[!htbp]
    \centering
    \includegraphics[width=\linewidth]{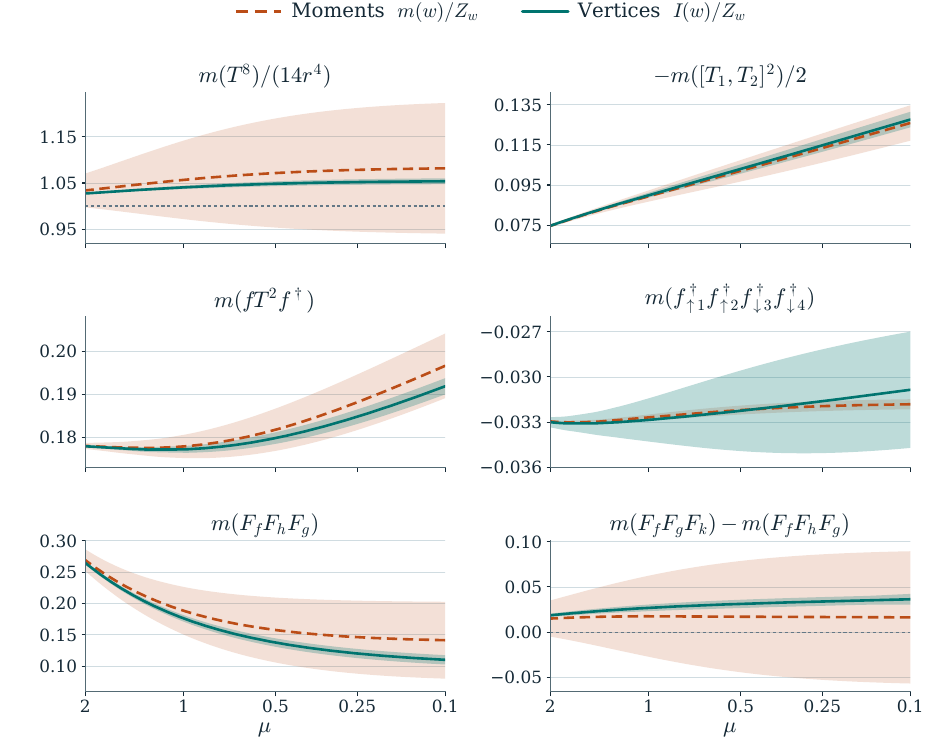}
    \caption{Resumming $m(w)/Z_w$ directly (dashed) and reconstructing the moments from the resummed vertices (solid). The bands give $\pm\delta_{\rm pess}$ of \S\ref{ssec:accuracy}. We take $T$ along the spin quantization axis and write $F_j=jj^\dagger$, with $(f,g,h,k)=(f_{\uparrow 1},f_{\uparrow 2},f_{\downarrow 1},f_{\uparrow 3})$. In the upper right panel we subtract the two orderings of four matrices. In the last panel we take the difference before estimating the error. Here and in the next two figures the continuous mass axes are linear in $\sinh^{-1}(2\sqrt\mu)$.}
    \label{fig:single-trace-bands}
\end{figure}

Take the eighth moment in the first panel of Fig.~\ref{fig:single-trace-bands}. We have divided by the eighth moment of a semicircle of the same width. At $\mu=0.1$ resumming $m(T^8)/r^4$ gives $1.082(141)$ for this ratio, while resumming the vertices gives $1.0538(63)$. Most of the improvement in the error estimate came from putting back the non-crossing partitions. Had we stopped at free cumulants we would have found $1.0463(89)$.

In the last panel there are no widths to divide out. The two six-fermion moments are both one in the free theory. Even using the exact two-point functions in all the pairings would give $(1-n)^3$ for \emph{both} moments.
Resumming the moments directly, the error we assign to their difference is larger than the difference itself already at $\mu=2$. At $\mu=0.1$ we find $0.0164(730)$. Resumming the free cumulants instead gives $0.0301(88)$, and subtracting the trees as well gives $0.0364(59)$.

For the four creation operators in the middle row the opposite happens. No two can contract with one another, so this moment $B$ is already a free cumulant. There is, however, the tree of~\eqref{eqn:recursion-four-vertex}. At $\mu=0.1$ we find $-0.02359(187)$ for the tree and $-0.00726(379)$ for the irreducible vertex. Dropping the last order changes the tree by only $0.00004$ and the vertex by $0.00189$. Adding the two terms gives $-0.03085(387)$, whereas resumming $B$ directly gives $-0.03182(34)$. We have kept the same prescription for $B$ as for all the other moments. The two bands overlap at all $18$ values of $\mu$ we sampled, as they do for the other five observables in Fig.~\ref{fig:single-trace-bands}.
\FloatBarrier

\begin{figure}[!htbp]
    \centering
    \includegraphics[width=\linewidth]{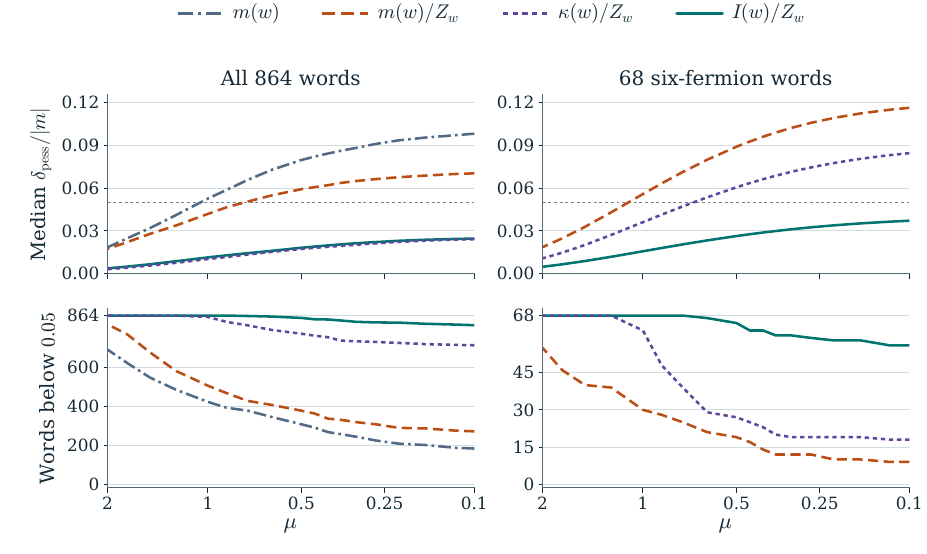}
    \caption{Above, the median of $\delta_{\rm pess}/|m_{\rm resum}(w)|$ for all $864$ selected words (left) and for the $68$ containing six fermions (right). Below, the number of words for which this ratio is less than $0.05$ at each $\mu$. The legend gives the quantity we resum. In the right column $Z_w=1$ and the two prescriptions for resumming moments coincide.}
    \label{fig:single-trace-errors}
\end{figure}

To compare the four prescriptions in Fig.~\ref{fig:single-trace-errors} we select words of length at least four with nonzero free expectation value. At $\mu=2$ we require $|m_{\rm pos}(w)|\geq 0.1\,Z_w\,2^{-n_f/2}$, where $n_f$ counts the fermions. We use the fit only to select these $864$ words and compare $m_{\rm resum}$ for the same words at all $18$ masses.

The two six-fermion moments in the last panel of Fig.~\ref{fig:single-trace-bands} enter separately, while $B$ drops out since it vanishes in the free theory.
At $\mu=0.1$, dividing out $Z_w$ brings the median estimated relative error down from $0.098$ to $0.070$. Passing to free cumulants brings it down to $0.0241$. Judging by the median we might as well have stopped there. Subtracting the trees gives $0.0246$.

Consider instead the number of words for which the estimated relative error stays below $0.05$ at \emph{all} $18$ values of $\mu$ from $2$ down to $0.1$. We go from $183$ to $271$ to $712$ to $815$ in the order of the legend. Of the $505$ purely bosonic words $502$ are already below $0.05$ using cumulants, and $504$ using vertices. For the $359$ words containing fermions the corresponding numbers are $210$ and $311$.

The effect is particularly striking for the $68$ six-fermion words. We go from $9$ to $18$ to $56$ on passing from moments to cumulants to vertices. Here the choice of $0.05$ has little to do with the improvement. At $\mu=0.1$ subtracting the trees reduces the estimated relative error for $67$ of the $68$ words, and by more than a factor of two for $47$ of them.

\FloatBarrier
We can also compare to an exact answer. At $\mu=0.1$ localization gives $D_8\simeq 0.000265$. Adding up the moments in $(X+iT)^8$ we find $-0.0021(180)$ resumming the normalized moments, $-0.00022(240)$ resumming the cumulants and $0.00068(174)$ resumming the vertices. Even the smallest of these errors is several times the quantity we are trying to compute. For both $D_4$ and $D_6$ at the same $\mu$ the central value from resumming the normalized moments directly is closer to the answer than either of the values obtained from the cumulants or the vertices.

\begin{figure}[!htbp]
    \centering
    \includegraphics[width=\linewidth]{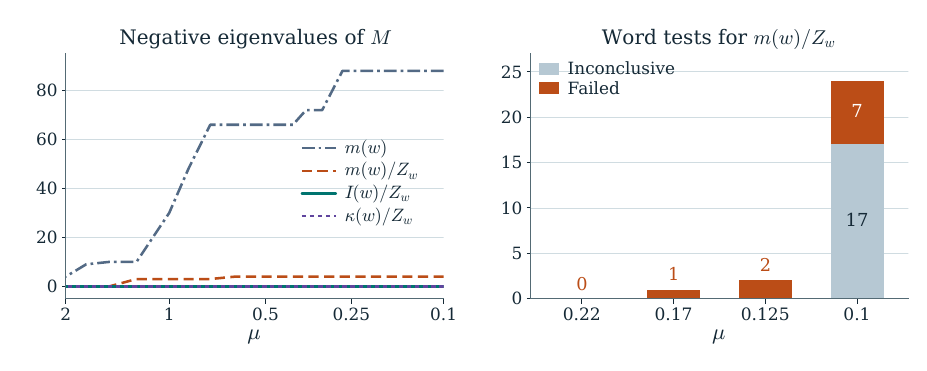}
    \caption{Positivity before moving any of the moments. On the left we count eigenvalues below $-10^{-10}$ after dividing each triplet matrix by $\sqrt r$ and each sextet matrix by $\sqrt s$. The curves for cumulants and vertices coincide at zero. On the right we test the $864$ words individually after resumming $m(w)/Z_w$. The orange bars count words failing at least one inequality. The blue bars count words for which no inequality failed but some could not be tested due to failures elsewhere. All remaining words pass.}
    \label{fig:single-trace-positivity}
\end{figure}

Finally let us check positivity. On the left of Fig.~\ref{fig:single-trace-positivity} we form $M$ in~\eqref{eqn:moment-positivity} using all $7{,}381$ words of length zero through four in the nine bosonic coordinates. Resumming $m(w)$ directly gives four negative eigenvalues already at $\mu=2$ and $88$ at $\mu=0.1$. Dividing out $Z_w$ leaves us with only four at $\mu=0.1$. With either cumulants or vertices we find none at any of the $18$ values of $\mu$.

\FloatBarrier
A negative eigenvalue tells us that some linear combination of words has negative norm squared. It need not be easy to find even two words violating Cauchy--Schwarz.
For example, take $\mu=1$ and resum $m(w)/Z_w$. There are three negative eigenvalues, yet all $864$ words pass the following test.
For each way of cutting the trace into two halves $A^\dagger$ and $C$ we subtract from $A$ and $C$ their projections onto shorter words of the same charge. For bosonic words we project onto shorter bosonic words, and for words containing fermions we include fermions as well.
We then check that every real linear combination of the two remainders has nonnegative norm squared.\footnote{This tests only the symmetric part of the real matrix of overlaps. When we resum the moments directly and restore the fermion contact terms, the two ways of computing an off-diagonal entry by taking adjoints need no longer agree.}

The first failure as we decrease $\mu$ occurs in our sample at $\mu=0.17$ (right panel). If the shorter words themselves fail to have a positive definite Gram matrix, or a norm squared needed for the Cauchy--Schwarz bound is negative, we cannot use that bound. At $\mu=0.1$ this leaves $17$ words undecided, with seven failing and $840$ passing. With either cumulants or vertices all $864$ pass throughout.

The positivity tests alone would have given us little reason to go beyond free cumulants. It is for the six-fermion moments in Fig.~\ref{fig:single-trace-errors} that we see most clearly the advantage of organizing the resummation in terms of irreducible vertices. The subtractions of \S\ref{ssec:irreducible-vertices} require only the moments and invertible propagators. How well a single-trace wavefunction approximates the ground state is a separate question.
\FloatBarrier

\subsection{Ground State Expectation Values at Finite Mass}\label{ssec:ground-state-shape}

In this section we present our results for a selection of bosonic, fermionic and mixed words. For the longer words we compare the fitted moments with the sum of the non-crossing pairings in~\eqref{eqn:moment-cumulant}. The only inputs to this sum are the widths of the nine matrices and the occupation number of the fermions in the interacting theory. In some cases the pairings account for nearly the entire answer. In others they vanish altogether.

We follow the trivial vacuum in the planar limit, setting $\lambda=1$ and decreasing $\mu$ from $16$ to $0.1$. At each of the $26$ masses we carry out both fits of \S\ref{ssec:recipe}. We quote the pessimistic errors of~\eqref{eqn:accuracy-errors} in parentheses and give both error estimates in the plots. Further examples and the relative errors for the full set of moments are in Appendix~\ref{app:numerical-results}.

\subsubsection{Purely Bosonic Words}\label{sssec:observable-bosons}

\begin{figure}[!htbp]
    \centering
    \includegraphics[page=1,width=\linewidth]{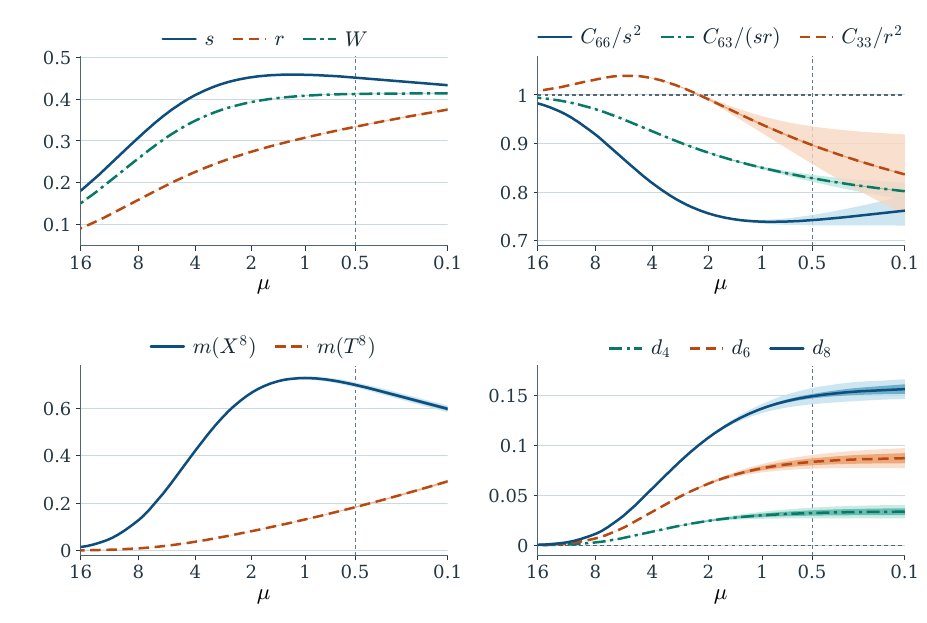}
    \caption{Above, the second moments and the normalized commutators. The horizontal line at one gives the contribution of the pairings. Below, the eighth moments and the differences $d_{2p}$ defined in~\eqref{eqn:observable-normalized-powers}. In Figs.~\ref{fig:scan-widths}--\ref{fig:scan-positions} we decrease $\mu$ from left to right on a scale linear in $\sinh^{-1}(2\sqrt\mu)$. The vertical lines mark $\mu=0.5$. The inner and outer bands give the optimistic and pessimistic errors.}
    \label{fig:scan-widths}
\end{figure}

Let $T$ be one of the three triplet matrices and $X$ one of the six sextet matrices. In the free theory $s=m(X^2)$ is twice $r=m(T^2)$. As we turn up the coupling both grow, but eventually $s$ turns around while $r$ continues to grow (Fig.~\ref{fig:scan-widths}). Between $\mu=0.5$ and $\mu=0.1$ the difference $s-r$ falls from $0.1178$ to $0.0583$. Over the same interval the average $W=(2s+r)/3$ changes only from $0.4124(15)$ to $0.4138(23)$. We know the difference exactly from localization. Part of the flatness of the average is built into our choice of expansion parameter for $W$ (\S\ref{ssec:optimized-frequency}).

We now compare the squared commutators before and after dividing out the widths of the matrices. For two distinct matrices $U,V$ in multiplets of dimensions $a,b$ we write $C_{ab}=-m([U,V]^2)/2$. Of the two orderings, $m(U^2V^2)$ has one pairing and $m(UVUV)$ has none, since contracting the two $U$'s and the two $V$'s would give a crossing. At $\mu=2$ we find $C_{66}>C_{63}>C_{33}$. Dividing by $m(U^2)m(V^2)$~\cite{Berenstein:2008Geometry} reverses the ordering,
\be
    \frac{C_{66}}{s^2}=0.7560(9),\qquad
    \frac{C_{63}}{sr}=0.8810(8),\qquad
    \frac{C_{33}}{r^2}=0.9911(37).
    \label{eqn:observable-commutators}
\ee
For two triplet matrices the Gaussian estimate at the same widths has a relative error of only $0.009$. For two sextet matrices the suppression is nearly a quarter.

We next compare the shapes of the two eigenvalue distributions. From $\mu=2$ to $\mu=0.1$ the ratio $m(X^8)/m(T^8)$ falls from $8.185(16)$ to $2.048(21)$. Let us divide each moment by that of a semicircle of the same width,
\be
    R_{2p}(X)=\frac{m(X^{2p})}{\mathrm{Cat}_p\,s^p},\qquad
    R_{2p}(T)=\frac{m(T^{2p})}{\mathrm{Cat}_p\,r^p},\qquad
    d_{2p}=R_{2p}(X)-R_{2p}(T),
    \label{eqn:observable-normalized-powers}
\ee
where the Catalan number $\mathrm{Cat}_p$ counts the non-crossing pairings. Once we do this the two eighth moments move \emph{further apart}. Over the same interval $d_8$ grows from $0.1079(11)$ to $0.1566(98)$.

We now estimate $d_6$ and $d_8$ from $d_4$. The pairings cancel in $d_4$, leaving
\be
    2d_4=\frac{\kappa(X^4)}{s^2}-\frac{\kappa(T^4)}{r^2}.
    \label{eqn:observable-shape-cumulant}
\ee
There are six ways to insert one fourth cumulant and pair the remaining matrices at length six (see~\eqref{eqn:single-trace-sixth-moment}) and $28$ at length eight. Dividing by the Catalan numbers gives $d_6\simeq 12d_4/5$ and $d_8\simeq 4d_4$. At $\mu=0.1$ we find
\be
    d_6-\frac{12}{5}d_4=0.0064(61),\qquad d_8-4d_4=0.022(17).
    \label{eqn:observable-shape-remainders}
\ee

Thus both splittings largely reflect $d_4$ and its uncertainty. At $\mu=0.1$ using $u$ in place of $t$ for the higher vertices gives $d_8=0.1326$, a shift of more than twice the quoted error.

In \S\ref{ssec:analytic-resummation} both Pad\'e approximants missed most of the change in $D_4/D_2^2$ between $\mu=0.1$ and $\mu=0$. Our resummation could likewise miss a decrease of $d_4$ to zero. Localization leaves this possibility open, since $m(X^4)$ and $m(T^4)$ enter $D_4$ only through their sum. We therefore cannot yet say whether the shapes remain different at infinite coupling.
\FloatBarrier

\subsubsection{Purely Fermionic Words}\label{sssec:observable-fermions}

Consider the occupation number of any one of the eight fermionic oscillators. By~\eqref{eqn:resummed-propagators} it is determined entirely by the width of a sextet matrix,
\be
    n=m(f^\dagger f)=\frac12-\frac{\mu s}{6}.
    \label{eqn:observable-occupation}
\ee
It vanishes in the free theory and reaches $0.492779(38)$ at $\mu=0.1$.

We first consider the four creation operators in Fig.~\ref{fig:single-trace-bands}. No two can contract with one another, so the pairings vanish for any $n$. At $\mu=0.1$ the fit gives
\be
    B=m(f^\dagger_{\uparrow 1}f^\dagger_{\uparrow 2}f^\dagger_{\downarrow 3}f^\dagger_{\downarrow 4})
    =-0.0289(43).
    \label{eqn:observable-words}
\ee

We can also compare words with identical pairings. As in \S\ref{ssec:single-trace-test}, write
\be
    f=f_{\uparrow 1},\qquad g=f_{\uparrow 2},\qquad
    h=f_{\downarrow 1},\qquad k=f_{\uparrow 3},\qquad F_j=jj^\dagger.
    \label{eqn:observable-species}
\ee

\begin{figure}[!htbp]
    \centering
    \includegraphics[page=2,width=.97\linewidth]{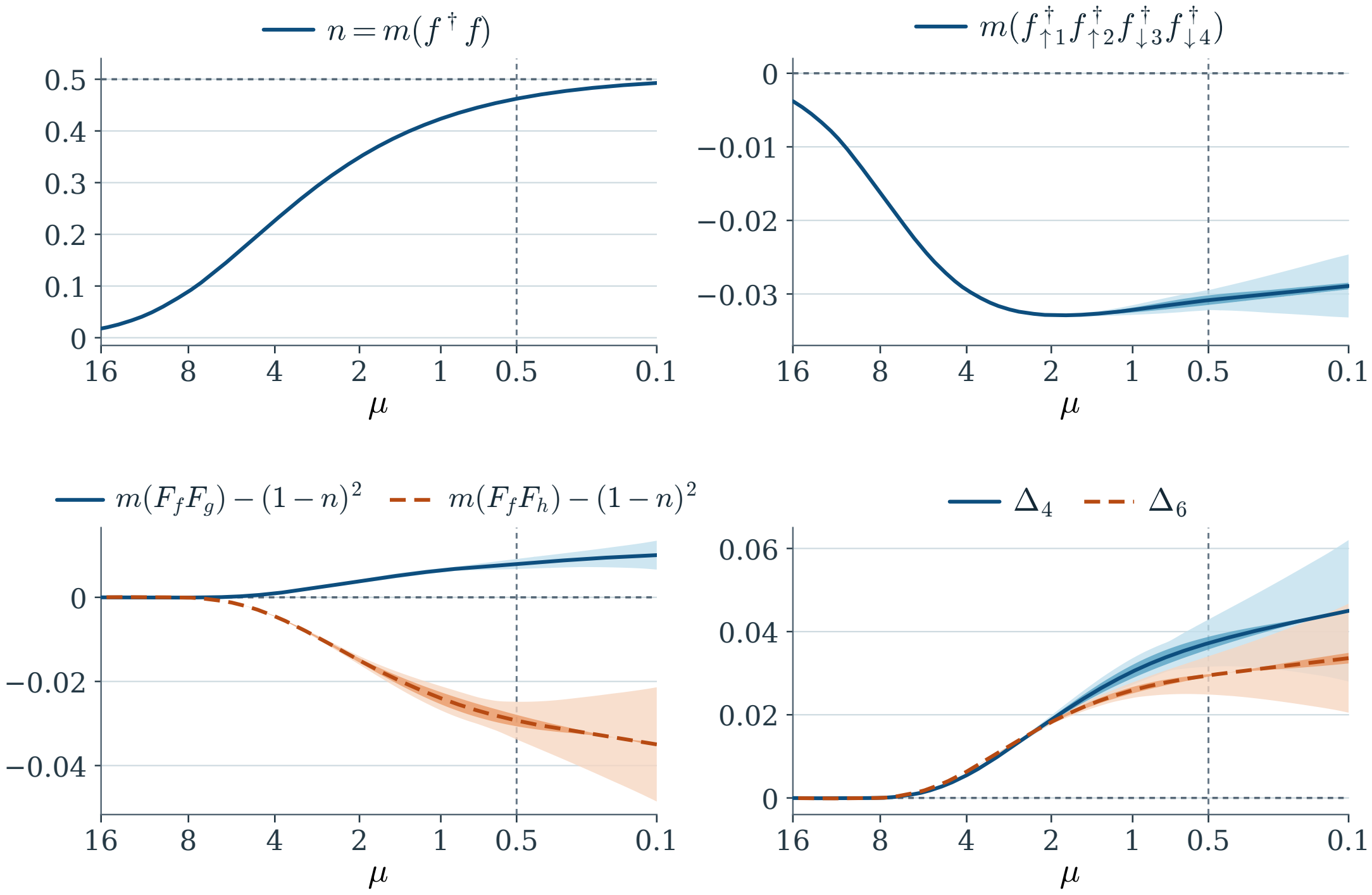}
    \caption{Above, the occupation number and the four creation operators of~\eqref{eqn:observable-words}. Below, the four-fermion moments with the pairings subtracted (left) and the splittings at lengths four and six defined in~\eqref{eqn:observable-fermion-splittings} (right).}
    \label{fig:scan-fermions}
\end{figure}

\begin{samepage}
Notice that $m(F_j)=1-n$ for every species. In $m(F_fF_g)$ we change only the $SU(4)$ index of the second oscillator and in $m(F_fF_h)$ we change only its spin. The pairings give $(1-n)^2$ in both cases. At $\mu=2$ the two answers lie on opposite sides of this prediction,
\be
    m(F_fF_g)=0.42734(45),\quad (1-n)^2=0.423523(77),\quad
    m(F_fF_h)=0.40853(98).
    \label{eqn:observable-four-fermions}
\ee
\par\end{samepage}

Both moments decrease as we lower $\mu$ to $0.5$, but their difference nearly doubles. Much the same thing happens if we add a third oscillator, in which case the pairings give $(1-n)^3$ for both words. In the last panel of Fig.~\ref{fig:scan-fermions} we plot
\be
    \Delta_4=m(F_fF_g)-m(F_fF_h),\qquad
    \Delta_6=m(F_fF_gF_k)-m(F_fF_hF_g).
    \label{eqn:observable-fermion-splittings}
\ee
At $\mu=0.5$ we find $\Delta_4=0.0372(57)$ and $\Delta_6=0.0295(46)$. Thus even as the occupation numbers approach $1/2$, the longer words retain a clear distinction between the spin and the $SU(4)$ index.
\FloatBarrier

\subsubsection{Mixed Words}\label{sssec:observable-mixed}

\begin{figure}[!htbp]
    \centering
    \includegraphics[page=3,width=\linewidth]{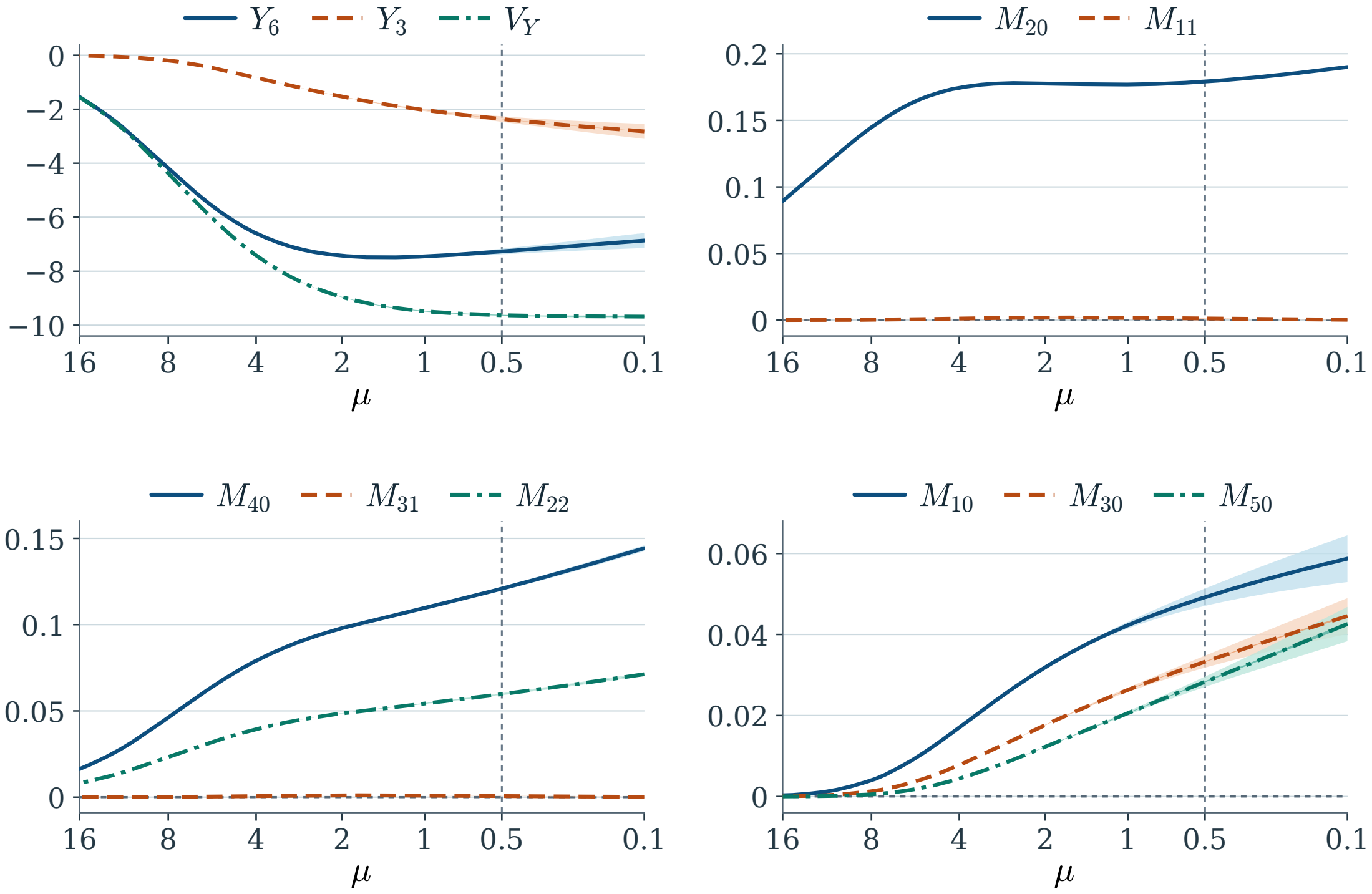}
    \caption{The Yukawa energy and the moments $M_{pq}$ of~\eqref{eqn:observable-mixed-words}. With two or four $T$'s (upper right and lower left) the moments with an odd number on each side of $f^\dagger$ are barely visible on the scale of the other orderings. With an odd number of $T$'s in total (lower right) there are no pairings for any ordering.}
    \label{fig:scan-positions}
\end{figure}

Let us first take one bosonic matrix and two fermions. Summing the cubic moments of step~\ref{step:cubic-vertices} over the spinor indices gives the sextet and triplet contributions to the Yukawa energy in~\eqref{eqn:accuracy-energy},
\be
    V_Y=Y_6+Y_3,\qquad Y_6=-48C_{66},\qquad
    Y_3=-48\left(C_{63}-\frac12 C_{66}\right).
    \label{eqn:observable-yukawa}
\ee
The sextet gives the larger contribution, yet the triplet accounts for the entire increase in $|V_Y|$ from $\mu=2$ to $\mu=0.5$ (Fig.~\ref{fig:scan-positions}). Over this interval $Y_3$ goes from $-1.5323(66)$ to $-2.36(10)$ while $Y_6$ becomes slightly less negative.

To follow one of these moments to longer words, take the spin axis along $T$ and write
\be
    M_{pq}=m(f T^p f^\dagger T^q),\qquad M_{10}=-Y_3/48,
    \label{eqn:observable-mixed-words}
\ee
where the second equality fixes the orientation of $T$.

We now compare different orderings of the same letters by moving one $T$ at a time past $f^\dagger$. With two $T$'s the first move eliminates the only pairing, since the two propagators would now cross. Thus
\be
    M_{20}=r(1-n)+\kappa(fT^2f^\dagger),\qquad
    M_{11}=\kappa(fTf^\dagger T).
    \label{eqn:observable-ordering}
\ee
At $\mu=0.5$ this one interchange takes us from $M_{20}=0.17912(85)$ to $M_{11}=0.00116(12)$.

\begin{samepage}
With four $T$'s there are two pairings in $M_{40}$, none in $M_{31}$ and one in $M_{22}$. Each contributes $r^2(1-n)=0.05992(56)$ at $\mu=0.5$. Compare this with what we get from the fit,
\be
    M_{40}=0.1209(11),\qquad M_{31}=0.000786(66),\qquad M_{22}=0.05970(62).
    \label{eqn:observable-six-mixed}
\ee
Moving a second $T$ past $f^\dagger$ has restored almost exactly half the original answer.
\par\end{samepage}

Finally, we compare $M_{10}$, $M_{30}$ and $M_{50}$ in the last panel of Fig.~\ref{fig:scan-positions}. Each contains an odd number of $T$'s, so all the pairings vanish. Yet all three moments are appreciable at strong coupling. Between $\mu=2$ and $\mu=0.5$ the moment $M_{30}$ nearly doubles and $M_{50}$ more than doubles. At the latter mass we find $M_{10}=0.0492(21)$, $M_{30}=0.0333(15)$ and $M_{50}=0.0283(13)$. These correlations between the fermions and the positions of the matrices suggest a way to look for annihilation operators at strong coupling.

\FloatBarrier

\subsection{What Are the Fermions Doing at Strong Coupling?}\label{ssec:strong-coupling-fermions}

In the free theory we can specify the fermionic part of the ground state simply by giving the eight annihilation operators $f_A$. Take any one of them, $f$. By $\mu=0.5$ we find
\be
    \|f\ket{\Omega}\|^2=m(f^\dagger f)=0.46236(13),\qquad
    \|f^\dagger\ket{\Omega}\|^2=m(ff^\dagger)=0.53764(13).
    \label{eqn:fermion-bare-norms}
\ee
Here we sum over the two open color indices and divide by $N$. We can barely tell which operator used to annihilate the ground state. Yet the Yukawa energy in \S\ref{ssec:ground-state-shape} tells us that the fermions are strongly correlated with the bosons. Can we recover the distinction between creation and annihilation by letting the operators depend on the positions $X^i$?

Suppose, for example, that $a$ and $b$ annihilate the vacuum of two fermionic oscillators and that we are given $f=(a+b^\dagger)/\sqrt{2}$. Both numbers in~\eqref{eqn:fermion-bare-norms} would be $1/2$. If we could find $O=(a^\dagger-b)/\sqrt{2}$ we could recover both annihilation operators,
\be
    a=\frac{f+O^\dagger}{\sqrt{2}},\qquad
    b=\frac{f^\dagger-O}{\sqrt{2}} .
    \label{eqn:fermion-two-oscillators}
\ee
In BMN we look for an $O$ linear in the fermions which makes \emph{both} $a\ket{\Omega}$ and $b\ket{\Omega}$ small. For the first alone we could just take $O=-f^\dagger$. We do not impose canonical anticommutation relations on these operators.

If the two oscillators have the same frequency $E$ then $[H,f^\dagger]=E O$. In BMN this commutator gives $(\mu/4)f^\dagger$ plus a term linear in $X$ from the Yukawa coupling. Let us try just the latter, normalized like $f^\dagger$. With $[\psi]_+=f^\dagger$ denoting one positive chirality component of the sixteen-component fermion in~\eqref{eqn:bmn-spinors}, we take
\be
    d=\frac{\big[\sum_{i=1}^9\gamma^i[X^i,\psi]\big]_+}{\sqrt{6r+12s}},
    \qquad m(d^\dagger d)+m(dd^\dagger)=1 .
    \label{eqn:fermion-dressing}
\ee
Here the projection is taken after acting with the gamma matrices. Putting $O=d$ in~\eqref{eqn:fermion-two-oscillators} at $\mu=0.5$ gives
\be
    \|a\ket{\Omega}\|^2=0.04891(84),\qquad
    \|b\ket{\Omega}\|^2=0.06744(98).
    \label{eqn:fermion-dressed-norms}
\ee
Thus one power of $X$ has reduced both squared norms by almost an order of magnitude. Expanding the squares gives $1-\operatorname{Re}\big(m(fd)-m(df)\big)$ for their sum. The large cross term is just the Yukawa energy of~\eqref{eqn:observable-yukawa} up to normalization,
\be
    m(fd)-m(df)=-\frac{V_Y}{4\sqrt{6r+12s}}=0.8837(18).
    \label{eqn:fermion-cross-term}
\ee

\begin{samepage}
To see how much better we can do with more general dependence on the bosons, let $\mathcal V_D$ be the span of the operators $A F B$ where $F$ runs over the eight free annihilation operators and their adjoints, and $A,B$ are words in the $X^i$ with $\deg A+\deg B\leq D$. We vary all the coefficients of $O$ in this space, including its overall normalization. To measure the improvement over $O=0$ we define
\be
    1-\mathcal B_D=\min_{O\in\mathcal V_D}
    \left(\|(f+O^\dagger)\ket{\Omega}\|^2+\|(f^\dagger-O)\ket{\Omega}\|^2\right).
    \label{eqn:fermion-minimum}
\ee
We have left out the factors of $1/\sqrt{2}$ in~\eqref{eqn:fermion-two-oscillators} so the sum is one at $O=0$. If $\mathcal B_D=1$ both operators annihilate the ground state.
\par\end{samepage}

The quadratic term in~\eqref{eqn:fermion-minimum} is $G(O,O)$ in the following inner product. The fermion anticommutator splits the trace in two, so that at infinite $N$
\be
    G(U,V)=m(U^\dagger V)+m(VU^\dagger),\qquad
    G(A F B,A' F' B')=\delta_{FF'}\,m(A^\dagger A')m(B'B^\dagger).
    \label{eqn:fermion-legs}
\ee
Thus we need only orthonormalize the bosonic words in order of increasing length. For $G(O,O)=1$ call $\mathcal B(O)=m(fO)-m(Of)$ the cross polarization. Expanding $O$ in the resulting basis $O_j=A F B$ and completing the square in each coefficient gives
\be
    O_{\rm opt}=\sum_j\mathcal B(O_j)^*O_j,\qquad
    \mathcal B_D=\sum_j|\mathcal B(O_j)|^2 .
    \label{eqn:fermion-projection}
\ee
We need bosonic moments through length $2D$ to construct the basis and moments with two fermions and up to $D$ bosons to compute the coefficients. This lets us go up to $D=4$.

\begin{figure}[htbp]
    \centering
    \includegraphics[width=.96\linewidth]{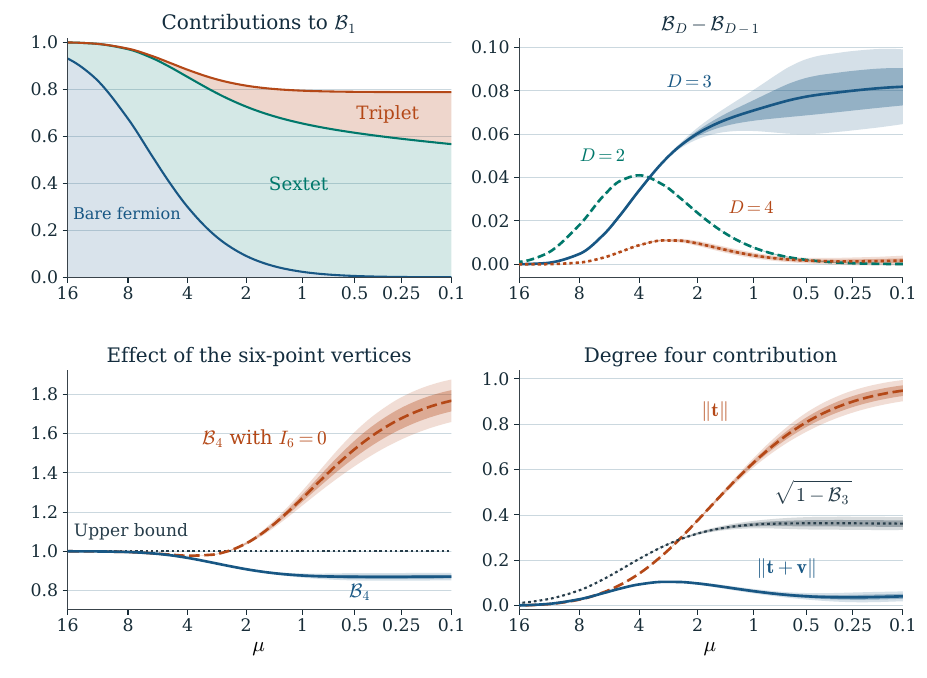}\par
    \includegraphics[width=.96\linewidth,viewport=0 3 445 145,clip]{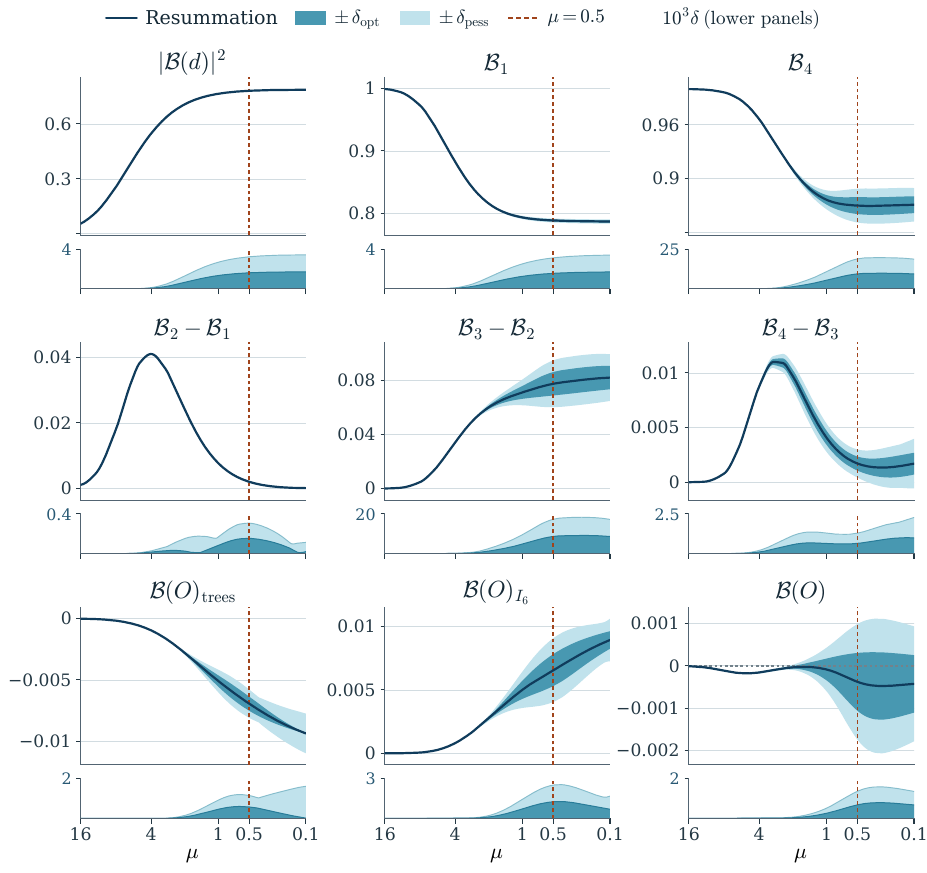}
    \caption{Upper left, the contributions to $\mathcal B_1$ from $f^\dagger$, the sextet and the triplet. From~\eqref{eqn:observable-yukawa} and~\eqref{eqn:fermion-projection} these are $(1-2n)^2$, $Y_6^2/(192s)$ and $Y_3^2/(96r)$ respectively. Upper right, the gain at each higher degree. Middle row, $\mathcal B_4$ and the length of the vector of quartic coefficients with and without $I_6$. Dotted lines give the bounds from~\eqref{eqn:fermion-minimum}. Bottom row, the contributions to $\mathcal B(O)$ in~\eqref{eqn:fermion-quartic-cumulant} from the trees of shorter vertices and the six-point vertex, followed by their sum. Notice the smaller vertical scale for the sum. As in Fig.~\ref{fig:scan-polarization}, the vertical line marks $\mu=0.5$ and the narrow panels give the absolute errors multiplied by $10^3$. Dark and light bands give the optimistic and pessimistic errors of \S\ref{ssec:accuracy}.}
    \label{fig:fermion-polarization}
\end{figure}

At $\mu=0.5$ we find
\be
    \mathcal B_4\simeq
    \underbrace{0.005667(38)}_{D=0}+\underbrace{0.7832(31)}_{D=1}
    +\underbrace{0.00204(31)}_{D=2}+\underbrace{0.077(17)}_{D=3}
    +\underbrace{0.0017(13)}_{D=4}.
    \label{eqn:fermion-degrees}
\ee
Each term is the gain on adding polynomials of the indicated degree. Already $d$ accounts for almost the entire linear contribution, $|\mathcal B(d)|^2=0.7808(32)$. The cubic terms account for almost all the remaining improvement. The pattern persists down to $\mu=0.1$, where $\mathcal B_4=0.871(19)$ (Fig.~\ref{fig:fermion-polarization}).

The tiny improvement from the quartic contribution actually hints at some new underlying structure in the fermionic wavefunction beyond the single-trace hypothesis. To see why, let us ask the following: could we have neglected to good approximation the irreducible vertices in $I_6$ with two fermions and four bosons, as we might have expected from a short exponent in the single-trace? There is an immediate contradiction -- setting them to zero gives $\mathcal B_4>1$ at all $18$ masses from $\mu=2$ down to $0.1$ in all five resummations. This would make the sum of two squared norms negative.

\begin{samepage}
Let us look at a single term in $\mathcal B_4-\mathcal B_3$. Take a triplet matrix $T$ and a sextet matrix $X$ and let
\be
    O=A_T f^\dagger A_X,\qquad
    A_U=\frac{U^2-m(U^2)}{\sigma_U},\qquad
    \sigma_U^2=m(U^4)-m(U^2)^2 .
    \label{eqn:fermion-quartic-operator}
\ee
Each $A_U$ has unit norm and is orthogonal to the constant and to all nine matrices. Thus $O$ has unit norm in~\eqref{eqn:fermion-legs} and is orthogonal to $\mathcal V_3$, so we can take $|\mathcal B(O)|^2$ as one term in $\mathcal B_4-\mathcal B_3$. Since $m(fO)+m(Of)=m(A_T)m(A_X)=0$, we have $\mathcal B(O)=2m(fO)$. Substituting for $A_T$ and $A_X$ gives
\be
    \begin{aligned}
    \frac{\sigma_T\sigma_X}{2}\mathcal B(O)
      &=m(fT^2 f^\dagger X^2)-r\,m(ff^\dagger X^2)-s\,m(fT^2 f^\dagger)+rs(1-n)\\
      &=\kappa(fT^2 f^\dagger X^2).
    \end{aligned}
    \label{eqn:fermion-quartic-cumulant}
\ee
Why do we get just one cumulant? In any contributing non-crossing partition the two fermions belong to the same block. This block separates the $T$'s from the $X$'s. Any letters left out of it must therefore form a $TT$ pair, an $XX$ pair or both. Centering the two squares subtracts precisely these contributions.
\par\end{samepage}

The cumulant itself is the sum of the planar trees of shorter vertices and the irreducible six-point vertex. The bottom row of Fig.~\ref{fig:fermion-polarization} shows the two contributions to $\mathcal B(O)$ and their sum. At $\mu=0.5$ the trees give $-0.0069(12)$ and the six-point vertex gives $+0.0066(25)$. Their sum, $-0.0004(14)$, is consistent with zero.

\begin{samepage}
The cancellation is much better resolved if we collect the degree four coefficients in~\eqref{eqn:fermion-projection} into a vector. Let $\mathbf t$ be the vector we get from the shorter vertices alone and $\mathbf v$ the change on putting $I_6$ back, keeping all bosonic moments fixed. At $\mu=0.5$ we find
\be
    \|\mathbf t\|=0.808(42),\qquad
    \|\mathbf v\|=0.811(42),\qquad
    \|\mathbf t+\mathbf v\|=0.041(14).
    \label{eqn:fermion-cancellation}
\ee
The six-point vertices almost exactly cancel the trees of shorter vertices \emph{before} we square the coefficients and add them up. This brings $\mathcal B_4-\mathcal B_3$ from $\|\mathbf t\|^2=0.653(67)$ down to $\|\mathbf t+\mathbf v\|^2=0.0017(13)$. Positivity alone would have allowed $\|\mathbf t+\mathbf v\|$ to be as large as $\sqrt{1-\mathcal B_3}=0.363(27)$.
\par\end{samepage}

We could have predicted $\mathbf v\simeq-\mathbf t$ simply by guessing that a cubic polynomial in $X$ would do nearly as well as a quartic one in~\eqref{eqn:fermion-minimum}. For instance, had we set $\mathcal B(O)=0$ in~\eqref{eqn:fermion-quartic-cumulant}, we would have predicted $I(fT^2f^\dagger X^2)$ to be minus the sum of the trees. Can we use the same idea to predict a moment we left out of the fit? Let $\mathcal T$ and $\mathcal S$ denote the triplet and sextet parts of $\sum_i\gamma^i[X^i,\cdot\,]$ in~\eqref{eqn:fermion-dressing}. Of several cubic operators we examined, take
\be
    Q=[\mathcal S^2(\mathcal T+\mathcal S)\psi]_+,\qquad
    \chi(Q)=\frac{m(Q^\dagger Q)-m(QQ^\dagger)}{g},\qquad
    g=G(Q,Q).
    \label{eqn:fermion-eight-spinor}
\ee
Each squared norm in the numerator involves two fermions and six bosons. We know their sum $g$ from moments of at most six bosons by~\eqref{eqn:fermion-legs}. Projecting $Q$ onto seven shorter operators gives a lower bound on each squared norm, hence both an upper and a lower bound on their difference. With our preferred shorter moments at $\mu=0.5$ we find $-0.075(54)\leq\chi(Q)\leq-0.006(60)$ (Appendix~\ref{app:ward-identities}).

Setting $I_8=0$ leaves just the trees of shorter vertices and gives $\chi(Q)=+0.084(17)$, above the upper bound by $0.090(43)$. Now suppose that adding polynomials of degree five and six would hardly improve our annihilation operators. Keeping only the cross polarizations through degree four then gives $\chi(Q)=-0.0370(26)$. We get almost the same answer, $-0.0390(21)$, by choosing the eight-point vertices to cancel the trees exactly in each of the relevant cumulants ($\kappa_8=0$).

Both guesses bring $\chi(Q)$ back inside the interval. The errors measure only the sensitivity to the shorter moments, so we cannot say how accurately we have predicted $\chi(Q)$. What the bounds do suggest is that the eight-point vertices have to undo much of the contribution of the shorter ones. If this pattern persists, the longer two-fermion vertices could be quite large and yet carry very little independent information.

Could the fermionic wavefunction itself have a simple description? A complete set of exact annihilation conditions linear in the fermions would give us a Gaussian state at each $X$ (\S\ref{sssec:fermions}). For any given Euclidean history of the bosonic matrices the fermion Hamiltonian is quadratic, so evolving the free vacuum gives just such a paired state~\cite{Vitali:2024Pairing}. But $X$ specifies only the \emph{endpoint} of the history. To get $\ket{\Psi(X)}$ we have to add the amplitudes for all the histories ending there. Since different pairs see the same fluctuating matrices, this can generate terms with four or more creation operators in the exponent of~\eqref{eqn:fermion-ansatz}. Perhaps even at strong coupling a few time averages of the bosonic matrices suffice to describe this superposition of paired states. We leave an exploration of this possibility to further study.

\FloatBarrier

\section{Discussion and Future Directions}\label{sec:discussion}

In this paper we have developed a serious technical handle on the infinite-$N$ trivial BMN vacuum three to four orders of magnitude outside of the naive radius of convergence, computing many single-trace observables. As evidenced in \S\ref{ssec:single-trace-test}, structuring the resummation around the hypothesized single-trace structure was central to the precise results at strong coupling for large swaths of observables. Interestingly, despite how well the free cumulant resummation works for the fermionic degrees of freedom, the single-trace hypothesis of \S\ref{sssec:fermions} is may not be exactly the right way to think about the fermionic components of the wavefunction at strong coupling. Irreducible vertices remain long, and the observed cancellations between long vertices and preceding tree diagrams suggest an underlying principle that encodes the structure more efficiently. We leave a more serious exploration of this structure for future work.

Furthermore, in \S\ref{ssec:analytic-bmn} we have identified a logarithmic branch point in the protected BMN moments at negative coupling that seems to explain the power of the protected coordinate $t$ in~\eqref{eqn:protected-coordinate}. However, it may not be the full story -- even in $t$ we are left with a logarithmic branch point in $D_4/D_2^2$ at $t\simeq-0.321$ and a square root at $t=1$. It would be interesting to understand how these singularities arise in the individual irreducible vertices entering~\eqref{eqn:bmn-angular-protected}, and how much better we could do at strong coupling with this additional information.

In this vein most essential immediate future work is to understand the non-analyticity at strong coupling and how to better incorporate it into the resummation. As evidenced in \S\ref{ssec:analytic-resummation} systematic errors creep into our resummation past $\mu \sim 0.1$; this is likely to do with the fact that we incorporate the negative coupling singularity into our resummation scheme far better than the infinite coupling singularity.

We have also done nothing in this paper to explore connected $n$-point functions, time-dependent correlators, or thermal physics, or other vacua. It would be interesting to see if they have the same non-analytic structure, or if further insights are necessary to have the same control in the resummed perturbative expansion. In particular, it would be nice to understand how to use our techniques to approach BFSS itself at infinite coupling.

Lastly, natural future work would be to push the resummation into the supergravity regime and match to string theory, using recently developed string field theory techniques for handling RR backgrounds~\cite{Cho:2020RR,Cho:2026AdS,Cho:2026Regge}.

\section*{Statement on AI Use}
\addcontentsline{toc}{section}{Statement on AI Use}
\begingroup
\makeatletter
\let\@currentlabel\@currentlabelname
\label{sec:ai-use}
\endgroup

I heavily used ChatGPT Astra 6.2 and 6.3 (and to a lesser extent Claude Opus 5.5) for coding, calculation, and drafting of the manuscript. I conceived and directed the research program, with AI contributing to the development of computational methods and massively accelerating hypothesis testing and discovery through calculation. I take full responsibility for the accuracy of the results.

\section*{Acknowledgments}
\addcontentsline{toc}{section}{Acknowledgments}
\begingroup
\makeatletter
\let\@currentlabel\@currentlabelname
\label{sec:acknowledgments}
\endgroup

I am funded by the Simons Center for Geometry and Physics. I am grateful to OpenAI for providing access to ChatGPT through their ChatGPT for Academic Researchers program.
\appendix

\section{Perturbative recursion}\label{app:perturbative-recursion}

We compute the weak coupling expansion of a single-trace moment $m(w)$ about the trivial BMN vacuum. The word $w$ can contain bosons and fermion creation and annihilation operators in any order. Even for the radii $r,s$ through $x^9$ we need the leading free cumulants of length eleven.

\paragraph{Oscillator perturbation theory.}\label{par:recursion-oscillators}
We measure energies in units of $\omega=\mu/6$ and write $Z^i=\sqrt{\omega}X^i$ and $q=\sqrt{x}$. With $\psi$ the sixteen-component fermion of~\eqref{eqn:bmn-spinors}, the Hamiltonian~\eqref{eqn:strategy-hamiltonian} takes the form~\cite{Berenstein:2002BMN,Kim:2002Spectrum}
\be
    \begin{aligned}
    H/\omega&=H_0+qH_1+q^2 H_2,\\
    H_1&=N\Tr\left(-2i\epsilon_{abc}Z^a Z^b Z^c+Z^i\psi_\alpha\gamma^i_{\alpha\beta}\psi_\beta\right),\qquad
    H_2=-\frac N4\Tr[Z^i,Z^j]^2 .
    \end{aligned}
    \label{eqn:recursion-hamiltonian}
\ee
Here $a,b,c=1,2,3$ and $i,j=1,\ldots,9$. Triplet, sextet and fermion excitations have energies $2,1,3/2$ respectively. The zero point energies cancel.

Expand the ground state about the free vacuum $\ket{0}$ as $\ket{\Omega}=\sum_{k\geq 0}q^k\ket{\Omega^{(k)}}$, with $\braket{0}{\Omega}=1$. Since the energy vanishes to all orders we simply have, for $k>0$,
\be
    \ket{\Omega^{(k)}}=-\frac{1}{H_0}\Pi_\perp
    \left(H_1\ket{\Omega^{(k-1)}}+H_2\ket{\Omega^{(k-2)}}\right),
    \label{eqn:recursion-oscillators}
\ee
where $\Pi_\perp$ projects out the vacuum and $\ket{\Omega^{(-1)}}=0$. Each string of creation operators thus has an energy denominator equal to the sum of its oscillator energies. In expectation values we divide by $\braket{\Omega}{\Omega}$.

For $SU(2)$ we keep all color contractions. We obtain the two radii in \S\ref{sssec:accuracy-two} by differentiating the ground state energy with respect to the two squared boson masses at fixed interactions. Away from the supersymmetric point we subtract $\sum_{j=1}^k E^{(j)}\ket{\Omega^{(k-j)}}$ inside the parentheses in~\eqref{eqn:recursion-oscillators}. Projecting onto the free vacuum fixes $E^{(k)}$. Since the error in the Rayleigh quotient is quadratic in the wavefunction error, a wavefunction correct through $q^8$ gives the energy up to $O(q^{18})$ and both radii through $x^8$.

\paragraph{Taking the planar limit.}\label{par:recursion-planar}
Differentiating a double trace such as $\Tr Z^2\Tr Z^4$ cuts open one trace and leaves the other intact. In a planar single-trace expectation value we can replace the intact trace by its expectation value. We can use this simplification \emph{before} solving the Schr\"odinger equation.

Strip off the free bosonic Gaussian $\Phi_0$ and represent $f_A^\dagger$ by $\bar\theta_A$ and $f_A$ by $N^{-1}\partial_{\bar\theta_A}$ as in \S\ref{sssec:fermions}. Writing $\epsilon_i$ for the frequency of $Z^i$, we have
\be
    \widehat H_0=\Phi_0^{-1}H_0\Phi_0
    =\sum_i\Tr\left(\epsilon_i Z^i\partial_i-\frac{1}{2N}\partial_i^2\right)
    +\frac32\sum_A\Tr\bar\theta_A\partial_{\bar\theta_A} .
    \label{eqn:recursion-free-drift}
\ee
Matrix derivatives have their indices transposed and Grassmann derivatives act from the left. Let $u_w=\Tr w/N$, where the letters of $w$ are the nine $Z^i$ and the eight $\bar\theta_A$. We keep only traces with an even number of fermions, since an odd trace left over after cutting open another trace has vanishing expectation value. Write the wavefunction as $\Phi_0\exp(N^2 F(u)+O(1))$, allowing arbitrary products of traces in $F$.

Take $b\,u_{Z^2}u_{Z^4}$ in $F$. Cutting open $u_{Z^2}$ leaves $b\,u_{Z^4}$, which we replace by $b\,m(Z^4)$. For this cut the double trace is equivalent to the single trace $b\,m(Z^4)u_{Z^2}$. Cutting the other trace gives an effective coupling $b\,m(Z^2)$ for $u_{Z^4}$. In general the effective single-trace coupling is $p_w=\left.\partial F/\partial u_w\right|_{u=m}$.

Treating the $p_w$ as independent variables and writing $p\cdot u=\sum_w p_w u_w$ over cyclically inequivalent words, we define
\be
    \mathcal H(u,p)=\lim_{N\to\infty}\frac{1}{N^2}
    e^{-N^2 p\cdot u}\widehat H e^{N^2 p\cdot u},\qquad
    \widehat H=\Phi_0^{-1}(H/\omega)\Phi_0 ,
    \label{eqn:recursion-planar-hamiltonian}
\ee
where the derivatives act on the exponential at fixed $p$ and we take the limit at fixed $u$.

Two derivatives acting on the same trace split it in two. Acting on different traces they join them. For example, keeping only the $p$ conjugate to $u=\Tr (Z^i)^2/N$, we get from~\eqref{eqn:recursion-free-drift}
\be
    \mathcal H_0=p(2\epsilon_i u-1)-2p^2 u .
    \label{eqn:recursion-one-width}
\ee
The term $-p$ comes from splitting the trace into two empty traces. Replacing $pu$ by $F(u)$ gives the same result with $p=F'(u)$, up to a term $-2uF''(u)/N^2$.

Thus the planar Schr\"odinger equation is $\mathcal H(u,F'(u))=0$. We need only the point $u_w=m(w)$ and the first derivatives of $F$ there. We can determine both from the stationarity conditions
\be
    \frac{\partial\mathcal H}{\partial p_w}=0,\qquad
    \frac{\partial\mathcal H}{\partial u_w}=0 .
    \label{eqn:recursion-stationary}
\ee
Differentiating~\eqref{eqn:recursion-planar-hamiltonian} with respect to $p_w$ inserts the commutator of $\widehat H$ with $u_w$. Setting $p=F'(u)$ and restoring the Gaussian gives $[H/\omega,u_w]$ acting on the ground state, divided by the wavefunction. By factorization its value at $u=m$ is the expectation value of the commutator, which vanishes. This proves the first equation. Differentiating the Schr\"odinger equation with respect to $u_w$ now gives the second, since the term involving $F''$ vanishes by the first.

\paragraph{The recursion in free cumulants.}\label{par:recursion-appell}
Even the free vacuum has infinitely many nonzero moments. Define $C_w$ from $u_w$ by the same non-crossing expansion~\eqref{eqn:moment-cumulant} that defines $\kappa(w)$ from $m(w)$. Thus $C_w=\kappa(w)$ at $u=m$ for words in bosons and creation operators. In the free vacuum only $C^0_{Z^i Z^i}=v_i=1/(2\epsilon_i)$ survive, since two creation operators cannot contract.

We define $\xi_w$ by writing the same differential in the two sets of variables, with $|w|$ the length of $w$,
\be
    \sum_{w\ {\rm cyclic}}p_w\,du_w
    =\sum_{w\ {\rm ordered}}\frac{\xi_w}{|w|}\,dC_w .
    \label{eqn:recursion-conjugates}
\ee
The left hand side counts each cyclic word once. The right includes every distinct ordered string, with $\xi_w$ graded cyclic like $C_w$. For $123=Z^1Z^2Z^3$ the equal contributions of $123,231,312$ cancel the $1/3$. The string $ZZ$ occurs only once, giving $\xi_{ZZ}\,dC_{ZZ}/2$.

Cutting open $p\cdot u$ at a letter $a$ gives
\be
    N\partial_a(p\cdot u)=\sum_v \xi_{av} W_v,\qquad
    W_\emptyset=1,\qquad W_{av}=aW_v-\sum_{v=bc}C_{ab}W_c .
    \label{eqn:recursion-open-words}
\ee
Here we differentiate at fixed $p$ before changing variables. Either word in $v=bc$ may be empty. The $W_v$ are the free Appell polynomials~\cite{Anshelevich:2004Appell}. To see the origin of the subtractions, differentiate~\eqref{eqn:moment-cumulant} with respect to a matrix. To isolate the one-block contribution we must remove all blocks that miss the differentiated letter. Starting at the left end of the open string, subtract the block containing the first letter and repeat on what remains. For one boson $W_{ZZZ}=Z^3-2C_{ZZ}Z$ since the odd moments vanish. At the free point this is planar Wick ordering.

Let $E_w$ be the sum of the free oscillator energies in $w$, $w^R$ the reversed word and $v_w$ the product of the $v_i$ along $w$, with $v_w=0$ for words containing fermions. In a real bosonic basis the quadratic part of the free Hamiltonian about $C=C^0$, $\xi=0$ is
\be
    \mathcal H_0^{(2)}=\sum_{w\ {\rm ordered}}\frac{E_w}{|w|}
    \left(\xi_w(C_w-C_w^0)-v_w\xi_w\xi_{w^R}\right).
    \label{eqn:recursion-quadratic}
\ee
The splitting term in~\eqref{eqn:recursion-free-drift} removes two identical bosons and multiplies the moments of the two intervening strings. This accounts for precisely the partitions in which the two bosons form a block of their own, leaving just $E_w(C_w-C_w^0)$ in the equation for the cumulant. For the term quadratic in $\xi$ we evaluate the trace of the two open strings in~\eqref{eqn:recursion-open-words} in the free vacuum. Their letters must contract in reverse order. Cutting at $Z^i$ removes one $v_i$ and contributes a factor $1/2$, giving $1/(2v_i)=\epsilon_i$. Summing over cuts gives the second term in~\eqref{eqn:recursion-quadratic}.

Suppose we have computed $C$ and $\xi$ through order $q^{k-1}$. Substitute these series in the differential of $\mathcal H$ and write the coefficient of $q^k$ as $\sum_w(A_w\,dC_w+B_w\,d\xi_w)/|w|$. The unknown corrections at order $q^k$ enter this coefficient only through the differential of~\eqref{eqn:recursion-quadratic}. Setting the sum of the two contributions to zero as in~\eqref{eqn:recursion-stationary} gives
\be
    \xi_w^{(k)}=-\frac{A_w}{E_w},\qquad
    C_w^{(k)}=-\frac{B_w}{E_w}+2v_w\xi_{w^R}^{(k)} .
    \label{eqn:recursion-update}
\ee
We are dividing by precisely the same oscillator energies as in~\eqref{eqn:recursion-oscillators}. At first order the three cyclic rotations of $123$ in the Myers term each contribute $-2i$, giving $A_{123}=-6i$. Reversing the order gives $A_{132}=6i$. The energy denominator is six. Thus $\xi_{123}^{(1)}=i$ and $C_{123}^{(1)}=2(1/4)^3(-i)=-i/32$. The first few terms for the two radii are
\be
    \omega r=\frac14-\frac{5}{32}x+\frac{171}{512}x^2+\ldots,\qquad
    \omega s=\frac12-\frac38 x+\frac{53}{64}x^2+\ldots .
    \label{eqn:recursion-widths}
\ee

To extend~\eqref{eqn:recursion-widths} through $q^{18}$ we need only a fraction of the words at each order. Connecting $L$ legs costs at least $L-2$ powers of $q$, counting a quartic vertex twice. Conversely, a vertex of length $M>L$ needs at least $M-L$ further powers to contribute at length $L$. Indeed, when contracting two open strings in~\eqref{eqn:recursion-open-words}, each block must touch both strings. A block with $a$ letters on one and $b$ on the other costs at least $a+b-2\geq|a-b|$ powers of $q$. An explicit cubic or quartic interaction can account for one or two extra letters at the same cost per letter. Thus a term $q^k$ at length $L$ first contributes to a radius at order $q^{k+L-2}$ or later. Through $x^\ell$ we need only
\be
    L-2\leq k\leq 2\ell+2-L,\qquad k=L-2\pmod{2}.
    \label{eqn:recursion-triangle}
\ee
Increasing $\ell$ by one adds just one coefficient at each length. We compute these in order of decreasing length, starting with the leading term at $L=\ell+2$ and ending with the two radii. At $\ell=2$ this means computing the quartics at order $q^2$, the cubics at order $q^3$ and the widths at order $q^4$.

\paragraph{Putting back the annihilation operators.}\label{par:recursion-annihilators}
So far we have computed moments of bosons and creation operators. Now take a word ending in $f_A$. Acting on the ket, $f_A$ cuts open a trace in the exponent, so by~\eqref{eqn:recursion-open-words}
\be
    m(U f_A)=\sum_v \xi_{\bar\theta_A v}\,m(U W_v).
    \label{eqn:recursion-annihilator}
\ee
Each application removes one annihilation operator. If another differentiates a trace in the coefficient of $W_v$ the result is suppressed by $1/N^2$. For the two-point functions we use~\eqref{eqn:resummed-propagators} and $m(f_A f_A^\dagger)=1-n$. For longer words graded cyclicity allows us to bring any annihilation operator to the end of a \emph{cumulant}, as explained below~\eqref{eqn:fermion-contact}.

In expanding the right hand side of~\eqref{eqn:recursion-annihilator}, we subtract blocks lying entirely in $v$ when forming $W_v$ and blocks lying entirely in $U$ when passing from $m(U f_A)$ to $\kappa(U f_A)$. Thus each remaining block must connect the two strings. By planarity the blocks meet the two strings in opposite orders, giving
\be
    \kappa(U f_A)=
    \sum_{r\geq 1}\ \sum_{U=U_1\cdots U_r}\ \sum_{V_1,\ldots,V_r}
    \xi_{\bar\theta_A V_r\cdots V_1}\prod_{j=1}^r\kappa(U_j V_j).
    \label{eqn:recursion-mixed}
\ee
The $U_j$ and $V_j$ are nonempty and the $V_j$ contain no annihilation operators. Each extra letter in a $V_j$ beyond the first costs at least two powers of $q$, one in $\xi$ and one in $\kappa$. This makes the sum finite at any given order.

For planar BMN we took $\ell=9$ in~\eqref{eqn:recursion-triangle}, so $k\leq20-L$. After removing $q^{L-2}$ the series runs through $x^{11-L}$, giving $12-L$ coefficients including leading zeroes. We have ten for the radii and four for the eight-boson cumulants. For words of length four or more containing both creation and annihilation operators we stopped one order earlier. For two- and three-point functions involving annihilation operators we used the Ward identities of Appendix~\ref{app:ward-identities}.

We choose letters of definite charge under four commuting rotations, one in $SO(3)$ and three in $SO(6)$. Only \emph{neutral} words, with each total charge zero, can have nonzero expectation values. We identify words under Weyl transformations (permutations of the two spin labels and the four $SU(4)$ labels, with the appropriate signs) and graded cyclicity. We count $m(f_A^\dagger f_A)$ and $m(f_A f_A^\dagger)$ separately because of the contact term.

For resummation we take the Hermitian adjoint if annihilation operators outnumber creation operators. For equal numbers we keep both partners if they remain distinct under Weyl transformations and graded cyclicity. We keep all words through length six, at most two fermions at length seven and only bosons at length eight. Of these $15{,}287$ representatives, five are quadratic and six cubic, leaving the $15{,}276$ of \S\ref{sssec:accuracy-positivity}. Figure~\ref{fig:bmn-moment-errors} includes all lengths but omits the $58$ vanishing moments.

\paragraph{A four-fermion example.}\label{par:recursion-four-fermions}
Consider the four creation operators in $B$ in~\eqref{eqn:observable-words}, denoting them in order by $a_1,\ldots,a_4$. No two of them have a nonzero two-point function. Thus
\be
    B=\kappa(a_1 a_2 a_3 a_4)=-\frac{x}{12}+\frac{49x^2}{192}+\ldots .
    \label{eqn:recursion-four-moment}
\ee
There is just one tree to subtract. Two creation operators can couple only to a sextet. Since $a_1$ and $a_2$ have the same spin they cannot form the required $SU(2)$ singlet. Pairing $a_1$ with $a_3$ would give a crossing. We therefore join the cubic for $a_2 a_3$ to that for $a_4 a_1$ along a sextet propagator. Moving $a_1$ past the other three fermions gives a minus sign. Using the rescaled matrices $Z^i$ we find
\be
    \begin{aligned}
    B_{\rm tree}&=-\frac{1}{\omega s}\sum_{i=4}^9
    \kappa(a_2 a_3 Z^i)\kappa(a_4 a_1 Z^i)
    =-\frac{x}{16}+\frac{3x^2}{16}+\ldots,\\
    I(a_1 a_2 a_3 a_4)&=B-B_{\rm tree}=-\frac{x}{48}+\frac{13x^2}{192}+\ldots .
    \end{aligned}
    \label{eqn:recursion-four-vertex}
\ee
The leading term in the tree is three times that in the irreducible vertex.

\paragraph{The bosonic two-matrix model.}\label{par:recursion-bosonic}
We now describe how we obtained the longer series in \S\ref{ssec:analytic-bosonic}. Set $\omega=1$ and write $X_1=X$, $X_2=Y$. For a real wavefunction the kinetic energy per $N^2$ is $\frac18\sum_i m(J_i^2)$, where $J_i=-N^{-1}\partial_i\log|\Psi|^2$~\cite{Agarwal:2003Fisher,Frenkel:2026Shape}. Expand $J_i$ in the same open words as in~\eqref{eqn:recursion-open-words},
\be
    J_i=\sum_a L_{ia}W_a,\qquad G_{ab}=m(W_a^\dagger W_b),\qquad
    \sum_b G_{ab} L_{ib}=\delta_{a,X_i}.
    \label{eqn:recursion-bosonic-gram}
\ee
The last equality follows by integrating by parts. Differentiating $W_a^\dagger$ cuts it into two shorter Appell polynomials. Each has vanishing expectation value unless it is empty, so the only contribution comes from the one-letter word $X_i$.

We can impose~\eqref{eqn:recursion-bosonic-gram} by extremizing
\be
    \mathcal L=V(C)+\frac18\left(2\sum_i L_{i,X_i}
    -\sum_{i,a,b} L_{ia}G_{ab}(C)L_{ib}\right)
    \label{eqn:recursion-bosonic-functional}
\ee
with respect to $L$. At the extremum $\mathcal L$ equals the energy, so we also extremize with respect to the cyclic cumulants $C$. At order $x^j$ we need words of length at most $2j+2$, including the index $i$ in $L_{ia}$. Solving both sets of equations through order eleven leaves an error of order $x^{12}$ in $L$ and $C$. The error in~\eqref{eqn:recursion-bosonic-functional} is quadratic, so this gives the energy through order twenty-three.

To get $r_4$ at the same time we use the potential energy
\be
    V=\frac12 r_2+x\left(\frac{A-D}{2}+\eta A\right),\qquad
    A=\sum_{i,j}m(X_i^2 X_j^2),\qquad D=\sum_{i,j}m(X_i X_j X_i X_j)=4r_4 ,
    \label{eqn:recursion-bosonic-source}
\ee
keeping terms to first order in $\eta$. Thus $\partial_\eta e=xA$ and $2\partial_x e=A-D$ at $\eta=0$. The coefficients in~\eqref{eqn:bosonic-energy-series} are now functions of $\eta$. Restoring $\omega$ we find
\be
    \omega r_2=\sum_{j\geq0}(1-3j)e_j(0)x^j,\qquad
    \omega^2 r_4=\frac14\sum_{j\geq0}\left(e'_{j+1}(0)-2(j+1)e_{j+1}(0)\right)x^j .
    \label{eqn:recursion-bosonic-moments}
\ee
This is why we have one fewer order for $r_4$ than for $r_2$.

\section{Numerical implementation of the resummation}\label{app:resummation}

We work through the example of \S\ref{ssec:recipe}, $m(f_A T^2 f_A^\dagger)/r$ at $\mu=2$, and compute both error estimates for the result in~\eqref{eqn:mixed-moment-example}. In the planar calculation we set $\lambda=1$, so $x=\omega^{-3}$ with $\omega=\mu/6$.

\paragraph{The protected coordinate.}\label{par:implementation-protected}
To expand the series in $t$ we need the series for $x(t)$ at $t=0$. To evaluate the result at $\mu=2$ we need $t$ at $x=27$, well outside the radius of convergence of~\eqref{eqn:protected-coordinate}.

Both follow from the localization saddle. At positive $x$, with $\int P(q)\,dq=1$, the conventions of \S\ref{ssec:analytic-bmn} give~\cite{Asano:2018Spherical}
\be
    \frac{2q}{x}=\operatorname{P.V.}\!\int dq'\,P(q')
    \left(\frac{1}{v}-\frac{2v}{1+v^2}+\frac{v}{4+v^2}\right),\qquad v=q-q'.
    \label{eqn:implementation-saddle}
\ee
Write $\mathcal D_p=(4/x)^p\langle q^{2p}\rangle=(4\omega)^p D_{2p}$, so that $\mathcal D_0=1$ and $\mathcal D_1=1-t$.
We multiply~\eqref{eqn:implementation-saddle} by $q^{2p-1}$ and average, symmetrizing the first term in $q,q'$ and expanding the other two in powers of $v$. This gives
\be
    \mathcal D_p=\sum_{i=0}^{p-1}\mathcal D_i\mathcal D_{p-1-i}
    +2\sum_{j\geq1}\left(-\frac{x}{4}\right)^j(2-4^{-j})
    \sum_{i=0}^{j-1}\binom{2j-1}{2i}\mathcal D_i\mathcal D_{p+j-1-i}.
    \label{eqn:implementation-protected-recursion}
\ee
At zeroth order we recognize the recursion for the Catalan numbers. To find $\mathcal D_p$ through order $n$ it suffices to know $\mathcal D_{p+j}$ through order $n-j$ for $1\leq j\leq n$. Computing $\mathcal D_1$ this way and inverting $t=1-\mathcal D_1$ gives
\be
    x(t)=\frac87 t+\frac{1012}{343}t^2+\frac{83458}{16807}t^3+\cdots .
    \label{eqn:implementation-inverse}
\ee

At finite $x$ we solve~\eqref{eqn:implementation-saddle} numerically. Let $R$ be the right endpoint and $y=q/R$. Expanding the density of $y$ in Chebyshev polynomials of the second kind gives the resolvent $G(z)=\langle 1/(z-y)\rangle$,
\be
    P_R(y)=\frac{2}{\pi}\sqrt{1-y^2}\sum_{j=0}^{M-1}c_j U_{2j}(y),\qquad
    G(z)=2\sum_{j=0}^{M-1}c_j\left(z-\sqrt{z^2-1}\right)^{2j+1},
    \label{eqn:implementation-resolvent}
\ee
where we choose the branch for which $G$ vanishes at infinity.
For a trial value of $R$ we impose~\eqref{eqn:implementation-saddle} at $y_l=\cos((l+1/2)\pi/(2M))$ for $l=0,\ldots,M-1$. This gives the linear equations
\be
    \operatorname{Re}\left[G(y_l+i0)-2G(y_l+i/R)+G(y_l+2i/R)\right]
    =\frac{2R^2 y_l}{x}
    \label{eqn:implementation-collocation}
\ee
for the $c_j$. By orthogonality the integral of $P_R$ is $c_0$. We vary $R$ until $c_0=1$ and compute $D_{2p}=(\omega R)^{2p}\langle y^{2p}\rangle$ by Gauss--Chebyshev quadrature. At $\mu=2$ we find $R\simeq2.703017$, $t\simeq0.76245513$ and
\be
    (D_2,D_4,D_6,D_8)\simeq(0.17815865,0.06732155,0.03265291,0.01799162) .
    \label{eqn:implementation-localization-values}
\ee
We used $M=160$ at all $26$ masses in \S\ref{ssec:ground-state-shape}. Increasing $M$ to $224$ changed each of these four moments by a fraction less than $10^{-12}$ even at $\mu=0.1$.

To study the singularity at $t=1$ in \S\ref{ssec:analytic-infinite} we rescale $q$ by the leading term $L=(8x)^{1/4}$ in $R$. Setting $n=1$ in the density and endpoint expansions in eqs.~(A.47)--(A.50) of~\cite{Asano:2026NS5}, we find for the density of $z=q/L$
\be
    \frac{8}{3\pi}(1-z^2)^{3/2}
    +\frac{8}{\pi^2 L}\sqrt{1-z^2}
        \left(\frac23+z\log\frac{1-z}{1+z}\right)+o(L^{-1}).
    \label{eqn:implementation-endpoint-density}
\ee
This expansion holds under the integral against any fixed power of $z$. The logarithm of $L$ in the endpoint cancels the one in the density at this order. Integrating from $-1$ to $1$ gives
\be
    \langle z^2\rangle=\frac16-\frac{4}{5\pi L}+o(L^{-1}),\qquad
    \langle z^4\rangle=\frac1{16}-\frac{68}{105\pi L}+o(L^{-1}).
    \label{eqn:implementation-endpoint-moments}
\ee
Substituting in $1-t=32\langle z^2\rangle/L^2$ and $D_{2p}=(\omega L)^{2p}\langle z^{2p}\rangle$ gives~\eqref{eqn:bmn-protected-endpoint}. At finite $\mu$ we use the numerical solution of~\eqref{eqn:implementation-collocation} throughout.

\paragraph{Resumming a single series.}\label{par:implementation-scalar}
To estimate the errors in \S\ref{ssec:accuracy} we also use the map of the cut plane to the unit disk mentioned in \S\ref{ssec:localization},
\be
    v=\frac{\sqrt{1+x/\rho}-1}{\sqrt{1+x/\rho}+1},\qquad x=\frac{4\rho v}{(1-v)^2}.
    \label{eqn:alternative-coordinate}
\ee
Both $u$ and $v$ give $x=az/(1-z)^h$, with $(a,h)=(3\sqrt{3}\rho/2,3/2)$ for $z=u$ and $(4\rho,2)$ for $z=v$. We use $\rho=0.1709578287086$ from~\eqref{eqn:bmn-cut-location}.
If $\omega^d O=\sum_j c_j x^j$, substituting $\omega^{-d}=x^{d/3}$ and expanding as in~\eqref{eqn:bmn-frequency-observables} gives
\be
    O=(az)^{d/3}\sum_{k\geq0} b_k z^k,\qquad
    b_k=\sum_{j=0}^k a^j c_j\frac{\big(h(j+d/3)\big)_{k-j}}{(k-j)!},
    \label{eqn:implementation-scalar-map}
\ee
where $(b)_j$ denotes the rising factorial. We know $W$ and $K$ through $x^9$, with $d=1,-1$ respectively, and the two combinations in~\eqref{eqn:ordering-inputs} through $x^8$, with $d=2,1$. For the second combination we divide by $D_2$ as a power series before changing variables. In $u$, for example, we resum $\Omega W$, $\Omega^2\bar C$ and $\Omega(C_{66}-C_{33})/D_2$, then divide out the powers of $\Omega$.

After removing any leading power of $z$, let $n$ be the last known order. We form the $[p/q]$ Pad\'e approximants with $p+q=n$, $q>0$ and $|p-q|\leq2$. We discard singular fits and approximants with poles within $0.03$ of $[0,1]$ using the tests below~\eqref{eqn:implementation-denominator}. We take the median to reduce sensitivity to outliers and restore the leading power. If none survive we use the truncated series.

For $(C_{66}-C_{33})/D_2$ at $\mu=2$ the $[4/4]$ approximant has a pole at $u\simeq0.09462$ on the way to $u\simeq0.93802$. The surviving $[5/3]$ and $[3/5]$ approximants give $0.450120$ and $0.450110$ including the prefactor in~\eqref{eqn:implementation-scalar-map}. Their average gives our central value $0.450115$. The largest shift in~\eqref{eqn:accuracy-errors} comes from using the four-point moments in~\eqref{eqn:implementation-difference}, which give $0.447804$ for the ratio. We therefore quote $0.4501(23)$. Together with $\bar C=0.12531(13)$ this fixes the cubic vertices in our example.

\paragraph{Subtracting and adding back the trees.}\label{par:implementation-trees}
Write $w=aU$ and consider the vertex to which the first letter $a$ is attached. By planarity the $m$ other legs of this vertex each lead to a consecutive string of letters in $U$. Thus for $|w|\geq3$,
\be
    \kappa(aU)=\sum_{m=2}^{|U|}\ \sum_{U=U_1\cdots U_m}\ \sum_{b_1,\ldots,b_m}
    I(ab_1\cdots b_m)\prod_{i=1}^m H_{b_i}(U_i),
    \label{eqn:implementation-rooted-tree}
\ee
where each $U_i$ is nonempty. A leg can end on a single external letter or connect to the rest of the tree through an inverse propagator,
\be
    H_b(c)=\delta_{bc},\qquad
    H_b(V)=\sum_c(G^{-1})_{bc}\kappa(cV)\quad\text{for } |V|\geq2 .
    \label{eqn:implementation-branches}
\ee
Here $G$ has bosonic entries $r,s$ and fermionic blocks~\eqref{eqn:fermion-propagator}. In our example $a=f_A$, $U_1=T$ and $U_2=T f_A^\dagger$ give the factor $(G_F^{-1})_{\bar\theta_B\theta_B}=1/(1-n)$ in~\eqref{eqn:fermion-tree}. The term with $m=|U|$ is $I(w)$. All other terms involve only shorter words, so we can solve~\eqref{eqn:implementation-rooted-tree} in order of increasing length, first for $I$ in perturbation theory and then for $\kappa$ after resummation.

\paragraph{Resumming several vertices together.}\label{par:implementation-vertices}
For a word $w$ of length $L\geq 4$ containing $b_3$ triplet and $b_6$ sextet matrices we write
\be
    \frac{I(w)}{r^{b_3/2}s^{b_6/2}}=x^{\nu_w}F_w(x),\qquad \nu_w=\frac{L-2}{2}.
    \label{eqn:reduced-vertex}
\ee
The exponent of $\sqrt{x}$ is the minimum number of cubic interactions needed to connect $L$ external legs, counting a quartic interaction twice.
Thus $F_w$ is a power series in $x$ whose constant term may vanish.
Using the inverse series~\eqref{eqn:implementation-inverse} we expand
\be
    B_w(t)=\left(\frac{7x(t)}{8t}\right)^{\nu_w}F_w(x(t)).
    \label{eqn:protected-vertex}
\ee
Since $7x(t)/(8t)$ starts with one, $B_w$ contains only integer powers of $t$ even for odd $L$.
Writing $R_w$ for our rational approximation to $B_w$, we obtain
\be
    I_{\rm resum}(w)=r^{b_3/2}s^{b_6/2}\left(\frac{8t}{7}\right)^{\nu_w}R_w(t).
    \label{eqn:resummed-vertex}
\ee
For $w=f_A T^2 f_A^\dagger$ at $\mu=2$ we evaluate $R_w$ at $t=0.76246$ and multiply by $8rt/7$. In the error estimates with $v$ in place of $t$ we replace $8t/7$ throughout by $4\rho v$. When we also replace $u$ by $v$ we use $(4\rho v)^{-1/3}$ in place of $\Omega=(\alpha u)^{-1/3}$.

Subtracting trees often cancels the first few coefficients. At fixed order and length we set to zero any vertex coefficient smaller in magnitude than $2\times10^{-13}$ times the largest absolute cumulant coefficient in oscillator units.
Grouping words by $L$, $b_3$, the numbers of fermions and annihilation operators, and the number of known coefficients gives $47$ groups. Within each group we factor out $t^\ell$. We choose the first order $\ell$ at which the norm of the coefficient vector exceeds $10^{-14}$ times its maximum over orders, weighting squared entries by $N_w$, the number of ordered strings represented by $w$ as in~\eqref{eqn:accuracy-displacement}.

Write $t^{-\ell}B_w=\sum_{j=0}^d b_{wj}t^j$ through the last known order $d$. In a joint fit $[p/q]$ we choose a common denominator $Q=1+\sum_{k=1}^q Q_k t^k$ using orders $p+1$ through $d=p+q$, with $q>0$ and $|p-q|\leq2$. Writing $[t^j]$ for the coefficient of $t^j$, we minimize
\be
    \sum_w N_w\sum_{j=p+1}^d\left|[t^j]\big(Q t^{-\ell} B_w\big)\right|^2.
    \label{eqn:common-denominator}
\ee
For one series this gives the usual Pad\'e equations. For several series we solve the equations in the least squares sense,
\be
    \sum_{k=1}^q \sqrt{N_w}\, b_{w,j-k}Q_k=-\sqrt{N_w}\,b_{wj},\qquad
    p<j\leq d,\qquad b_{wi}=0\quad(i<0).
    \label{eqn:implementation-denominator}
\ee
A common $Q$ need not make all these coefficients vanish. To reproduce the known series we keep the numerator $[Q t^{-\ell}B_w]_{\leq d}$ through degree $d=p+q$. Thus $p$ specifies where the fit begins and the numerator may have degree higher than $p$.
All $q$ singular values of the matrix multiplying the $Q_k$ in~\eqref{eqn:implementation-denominator} must exceed $10^{-11}$ times the largest. Every zero of $Q$ must lie at least $0.03$ from $[0,1]$ in the complex plane. Averaging the surviving functions with equal weights preserves the linear relations imposed by symmetry. If none survive we use the truncated series. We then restore $t^\ell$ to obtain $R_w$.
Of $109$ fits only two fail, both for one triplet and four creation operators. The $[4/2]$ and $[3/3]$ denominators have zeros at $t\simeq0.151$ and $0.757$ respectively, leaving only $[2/4]$.

For our example, taking $w=f_{\uparrow 1}T^2 f^\dagger_{\uparrow 1}$, we find
\be
    \begin{aligned}
    F_w(x)&=-\frac{5}{768}x+\frac{197}{12288}x^2+\cdots,\\
    B_w(t)&\simeq-\frac{5}{672}t-\frac{1151}{65856}t^2+0.0319443t^3\\
         &\hspace{2em}{}-0.0458793t^4+0.0809103t^5-0.1695134t^6 .
    \end{aligned}
    \label{eqn:implementation-mixed-series}
\ee
This group has fifteen representatives in the convention of Appendix~\ref{app:perturbative-recursion}, each of multiplicity $32$. For this word $N_w=8\times4$ counts eight fermion species and four cyclic positions. All fifteen constant terms vanish. Factoring out $t$ leaves $d=5$ and two denominators $Q_{pq}$,
\be
    Q_{32}\simeq1+2.838053t+1.452734t^2,\qquad
    Q_{23}\simeq1+3.043694t+2.063303t^2+0.344901t^3 .
    \label{eqn:implementation-mixed-denominators}
\ee
For each denominator we keep $Q B_w/t$ through degree five, divide by $Q$ and restore $t$. Multiplying by $8t/7$ gives $-0.00787010$ and $-0.00782828$ for $I(w)/r$. Averaging and adding back the pairing and the tree in~\eqref{eqn:fermion-tree} gives, before fitting,
\be
    \frac{m(w)}{r}\simeq 0.650786(59)+0.005711(49)-0.00785(57)\simeq0.64865(50) .
    \label{eqn:implementation-mixed-unfitted}
\ee

\paragraph{The two determinations of the cubic vertices.}\label{par:implementation-cubic}
We can now compare the two estimates of $C_{66}-C_{33}$ in step~\ref{step:reconstruction} of \S\ref{ssec:recipe}. For two distinct sextet matrices $X,Y$ and two distinct triplet matrices $T,U$, the moments we have just computed give
\be
    m(X^2Y^2)-m(XYXY)-m(T^2U^2)+m(TUTU).
    \label{eqn:implementation-difference}
\ee
At $\mu=2$ this gives $0.0798(14)$, close to the $0.08019(41)$ obtained by multiplying our Pad\'e estimate of the ratio by $D_2$. At $\mu=0.1$ the corresponding numbers are $0.0081(96)$ and $0.025(17)$. At this mass even the sign of the difference is uncertain from~\eqref{eqn:implementation-difference} alone.

Let $\delta$ be the difference between~\eqref{eqn:implementation-difference} and the Pad\'e estimate, in that order. Solving~\eqref{eqn:ordering-inputs} and~\eqref{eqn:ward-cubic-solution} at fixed $\bar C$, $r$ and $s$ gives
\be
    \delta C_{66}=\frac{\delta}{3},\qquad
    \delta C_{63}=-\frac{\delta}{6},\qquad
    \delta C_{33}=-\frac{2\delta}{3}.
    \label{eqn:implementation-cubic-shift}
\ee
For $\mathcal O_{\rm alt}$ in~\eqref{eqn:accuracy-errors} we recompute the cubic vertices with these shifts and put the trees back together. Only the middle term of~\eqref{eqn:implementation-mixed-unfitted} changes. The four moments in~\eqref{eqn:implementation-difference} are unchanged since the only cubic vertex in a tree with four external bosons is the Myers vertex, already fixed by $r$ and $s$.

\paragraph{The final fit.}\label{par:implementation-fit}
At $\mu=2$ the five numbers we hold fixed in the fit are
\be
    \begin{aligned}
        s&=0.45236(18),\qquad C_{66}=0.15471(14),\qquad C_{63}=0.10928(16),\\
        m(X^4)&=0.42204(75),\qquad m(T^4)=0.15138(20).
    \end{aligned}
    \label{eqn:implementation-fourth}
\ee
We keep the two fourth moments at the values obtained by resumming the vertices. The mixed moments of $X$ and $T$ must then adjust to reproduce $D_4$ (see~\eqref{eqn:ward-four-bosons}). At lengths six and eight we impose $D_6$ and $D_8$ but allow the individual moments to vary, including those of a single matrix.

The identities of Appendix~\ref{app:ward-identities} leave $449$ variables. We first solve~\eqref{eqn:positivity-fit} by least squares with weights chosen to minimize $\epsilon_\kappa$ in~\eqref{eqn:accuracy-displacement}. If any of the $52$ reduced matrices has a negative eigenvalue we repeat the fit subject to~\eqref{eqn:ward-blocks}, requiring every eigenvalue to be at least $2\times10^{-7}$ in the normalization of Appendix~\ref{app:ward-identities}.

For $w=f_A T^2 f_A^\dagger$ at $\mu=2$ the first fit moves $I(w)/r$ from $-0.00785(57)$ to $-0.00800(12)$. The smallest eigenvalue is $6.11\times10^{-5}$. On dropping one order it becomes $-1.44\times10^{-4}$. Thus the second fit leaves the central value unchanged but enters the error estimate.

Putting $\mathcal O=m(w)/r$ and using the value of $r$ obtained in each calculation, we find after both fits
\be
    \begin{aligned}
    \mathcal O_{u,t}&\simeq0.64849431,\qquad
    \mathcal O_{\rm prev}\simeq0.64841097,\\
    \mathcal O_{u,v}&\simeq0.64849964,\qquad
    \mathcal O_{v,v}\simeq0.64854534,\qquad
    \mathcal O_{\rm alt}\simeq0.64854952.
    \end{aligned}
    \label{eqn:implementation-mixed-errors}
\ee
Dropping one order gives the largest change. By~\eqref{eqn:accuracy-errors} we have $\delta_{\rm opt}\simeq0.000083$ and $\delta_{\rm pess}\simeq0.000167$, giving the $0.64849(17)$ in~\eqref{eqn:mixed-moment-example}.

For the four creation operators in Appendix~\ref{app:perturbative-recursion} there are no pairings to put back. The tree in~\eqref{eqn:recursion-four-vertex} is $-C_{66}^2/(2s)$ by~\eqref{eqn:ward-cubic-solution}. At $\mu=2$ we find
\be
    B=\underbrace{-0.026456(47)}_{\text{tree}}
      +\underbrace{(-0.00642(12))}_{\text{irreducible vertex}}
      \simeq-0.03288(15).
    \label{eqn:implementation-four-creation}
\ee
Here too the tree is fixed in each fit, while the irreducible vertex is free to move.

\paragraph{The $SU(2)$ comparison.}\label{par:implementation-two-colors}
For the separate $N=2$ calculation of \S\ref{ssec:accuracy} we put $a=e^y$ in~\eqref{eqn:two-color-inverse} and use Gauss--Legendre quadrature with $600$ points on $-71\leq y\leq5$. We do the same for the inverse transform of~\eqref{eqn:two-color-borel} with index $3/2$. At infinite coupling $Z(x)\sim 1/x$ and $u(ax)\to1$ for any fixed $a>0$, so that
\be
    F_n(\infty)=\frac{2\Gamma(3/2)}{\Gamma(5/2)}P_n(1)=\frac43 P_n(1).
    \label{eqn:implementation-two-color-limit}
\ee
The estimates of $R$ in~\eqref{eqn:two-color-operators} are $0.289347$, $0.355263$ and $0.325151$ at orders six, seven and eight. Applying~\eqref{eqn:bosonic-shanks} to $R$ and then taking $\sqrt{135R/4}$ gives a limiting radius of $3.3604(272)$.

\section{Ward identities and positivity constraints}\label{app:ward-identities}

The Ward identities determine some moments directly, such as the occupation number $n=m(f^\dagger f)$ once we know the sextet radius $s$. For longer words they relate moments we have resummed independently. We derive these identities and use them to construct the positivity matrices of \S\ref{ssec:positivity}.

\paragraph{The supersymmetry transformations.}\label{par:ward-transformations}
Set $\lambda=1$ in the supercharges~\eqref{eqn:ward-supercharge} and write $\Pi^i=iP^i$ and $\omega=\mu/6$. Denoting the graded commutator with $iQ_\alpha$ by $\delta_\alpha$, we get from~\eqref{eqn:ward-canonical}
\be
    \begin{aligned}
    \delta_\alpha X^i&=(\gamma^i\psi)_\alpha,\\
    \delta_\alpha\psi_\beta&=\left(\Pi^i\gamma^i+\omega_i X^i\gamma^i\Gamma
       +X^i X^j\gamma^{ij}\right)_{\alpha\beta},\\
    \delta_\alpha\Pi^i&=-\omega_i(\gamma^i\Gamma\psi)_\alpha
       -\big(\gamma^{ij}[X^j,\psi]\big)_\alpha .
    \end{aligned}
    \label{eqn:ward-variations}
\ee
Here $i$ is fixed in the first and last lines. Vary each letter of a word $w$ containing an odd number of fermions, picking up a minus sign for each preceding fermion. Since the supercharges annihilate the vacuum, $m(\delta_\alpha w)=0$.

\paragraph{The quadratic and cubic moments.}\label{par:ward-short}
Consider first $w=X^i\psi_\beta$ for a fixed $i$. Let $v_i=m((X^i)^2)$, equal to $r$ or $s$. By rotational invariance and the anticommutation relations, $m(\psi_\alpha\psi_\beta)=(\mathbf 1/2+(n-1/2)\Gamma)_{\alpha\beta}$, where the positive chirality components are the creation operators as in \S\ref{ssec:strong-coupling-fermions}. With the two spinor indices suppressed, the Ward identity reads
\be
    0=\left(\frac12+m(X^i\Pi^i)\right)\gamma^i
     +\left(n-\frac12+\omega_i v_i\right)\gamma^i\Gamma
     +\sum_{j,k}m(X^i X^j X^k)\gamma^{jk}.
    \label{eqn:ward-xpsi}
\ee
The coefficient of $\gamma^i$ gives $m(X^i\Pi^i)=-1/2$ and hence $m(\Pi^i X^i)=1/2$. For $i$ in the sextet the cubic moment vanishes, fixing $n$. For $i=1$ we have $\gamma^1\Gamma=i\gamma^{23}$, so the last two terms can cancel. We find
\be
    n=\frac12-\omega s,\qquad
    m(X^a X^b X^c)=-\frac{i\omega}{2}(2r-s)\epsilon_{abc},\qquad a,b,c=1,2,3 .
    \label{eqn:ward-occupation-myers}
\ee
Both vanish for the free values $r=1/(4\omega)$ and $s=1/(2\omega)$. We need the first correction to the radii to get even the leading term in the Myers moment.

To get the remaining cubic moments without momenta take $w=X^i X^j\psi_\beta$. Write $(F_i)_{\alpha\beta}=m(X^i\psi_\alpha\psi_\beta)$. Varying the two $X$'s gives $-\gamma^i F_j^{\mathsf T}+\gamma^j F_i$. The minus sign comes from moving the first fermion around the trace, with a contact term proportional to $m(X^j)=0$. Thus for fixed $i,j$,
\be
    \begin{aligned}
    0={}&-\gamma^i F_j^{\mathsf T}+\gamma^j F_i+\sum_k m(X^i X^j\Pi^k)\gamma^k\\
       &+\sum_k\omega_k m(X^i X^j X^k)\gamma^k\Gamma
        +\sum_{k,l}m(X^i X^j X^k X^l)\gamma^{kl}.
    \end{aligned}
    \label{eqn:ward-xxpsi}
\ee
There are two possible spinor structures for a vector in either multiplet. Write $F_i=h_d\gamma^i+\tilde h_d\gamma^i\Gamma$, with $d=3,6$ the dimension of the multiplet. Taking $i=j$ in the triplet and reading off the coefficient of $\Gamma$ gives $2\tilde h_3=0$. For distinct $i,j$ in the sextet the coefficient of $\gamma^{ij}\Gamma$ gives $-2\tilde h_6=0$.

Now take any two distinct directions in multiplets of dimensions $d,e$ and read off the coefficient of $\gamma^{ij}$. The momentum term in~\eqref{eqn:ward-xxpsi} is proportional to a single gamma matrix and drops out of this projection. The last term gives $m(X^i X^j X^i X^j)-m((X^i)^2(X^j)^2)=-C_{de}$. The Myers moment contributes only if both directions are in the triplet. Thus
\be
    h_d+h_e=-C_{de}+\delta_{d3}\delta_{e3}\,\omega^2(2r-s).
    \label{eqn:ward-cubic-relations}
\ee
Taking successively two sextet directions, one of each and two triplet directions gives
\be
    h_6=-\frac{C_{66}}2,\qquad h_3=\frac{C_{66}}2-C_{63},\qquad
    C_{66}-2C_{63}+C_{33}=\omega^2(2r-s).
    \label{eqn:ward-cubic-solution}
\ee
Contracting $F_i$ with $\gamma^i$ and summing over the multiplet gives $Y_d=16d\,h_d$, reproducing~\eqref{eqn:observable-yukawa}.

This explains the qualification about the energy check in \S\ref{ssec:accuracy}. Substituting~\eqref{eqn:accuracy-virial} for $K$ and using~\eqref{eqn:ward-occupation-myers} and the two Yukawa energies gives
\be
    E=2V_2+\frac52 V_3+3V_4+V_f+\frac32 V_Y
     =9\left(C_{66}-2C_{63}+C_{33}-\omega^2(2r-s)\right).
    \label{eqn:ward-energy}
\ee
The last identity in~\eqref{eqn:ward-cubic-solution} sets this to zero. In~\eqref{eqn:accuracy-energy-numbers} we resummed $K$ independently, before relating the quartic moments to the Yukawa energies.

\paragraph{The longer words.}\label{par:ward-long}
Let $\ell(w)$ be the level defined in \S\ref{ssec:positivity}. With the weights $1,3/2,2$ for $X,\psi,\Pi$ respectively, every term in~\eqref{eqn:ward-variations} raises the level by $1/2$, except for the mass terms which lower it by $1/2$. To work through level $L$ we thus take all fermionic $w$ with $\ell(w)\leq L-1/2$ in~\eqref{eqn:bootstrap-ward}. Since $\mathcal G$ in~\eqref{eqn:bmn-gauss} annihilates the ground state, we also impose
\be
    m(w\mathcal G)=0,\qquad \ell(w)\leq L-3 .
    \label{eqn:ward-gauss}
\ee

Cyclicity now gives contact terms. For letters $a,b$ let $c_{ab}$ be the coefficient of $\delta^i_l\delta^k_j/N$ in their graded commutator~\eqref{eqn:ward-canonical}. Moving $a$ to the end of the trace gives at large $N$
\be
    m(aw)=(-1)^{|a||w|}m(wa)+
        \sum_{w=U b V}(-1)^{|a||U|}c_{ab}\,m(U)m(V),
    \label{eqn:ward-cyclic}
\ee
where $|a|,|U|,|w|$ count fermions modulo two. Contracting $a$ with $b$ cuts the trace in two and we have used factorization. For a sextet matrix $X$ and $\Pi=iP_X$ this gives
\be
    m(\Pi X^5)-m(X^5\Pi)=2m(X^4)+s^2 .
    \label{eqn:ward-product-example}
\ee
Of the five places at which we can contract $\Pi$, the first and last give the fourth moment, the middle one gives $s^2$ and the other two give zero.

These products are the only nonlinear terms. At $L=8$ the total level after a contraction is at most five. Each nonempty trace with nonzero expectation value has level at least two, so in a product of two such traces each has level at most three. Their moments are linear combinations of $1,r,s$.

Following~\cite{Lin:2025MatrixTheory} we include the six-fermion moments at level nine, imposing only cyclicity, rotational invariance and Hermitian conjugation $m(w^\dagger)=m(w)^*$. The only nontrivial products are then pairs of fermion bilinears.

Once localization fixes $s-r=D_2$, all nontrivial products are linear in $1,s$ and $q=s^2$. We fix $s$ and hence $q$ in the fit, but keep them separate below when deriving a bound independent of the resummation.

For table~\ref{tab:ward-counts} we keep neutral traces (zero total charge under each of the four commuting rotations) and identify those related by the Weyl group as in Appendix~\ref{app:perturbative-recursion}. For the remaining rotational identities we act with each simple raising operator of weight $\alpha$ on words of weight $-\alpha$. The resulting linear combination of neutral words must have vanishing expectation value. We take real parts in a basis where the equations have real coefficients.\footnote{In particular $X^1$ and $(X^2\mp iX^3)/\sqrt{2}$ can be taken as the three triplet letters. Then $m(X^1(X^2-iX^3)(X^2+iX^3))/2=\omega(2r-s)/2$ is real. Taking the real part of a positive semidefinite Hermitian matrix preserves positivity.}
\begin{table}[htbp]
    \centering
    \begin{tabular}{@{}lrr@{}}
        \toprule
        & $7$ & $8+$\\
        \midrule
        Traces after Weyl identifications & $21{,}634$ & $195{,}373$\\
        Additional products of traces & $6$ & $42$\\
        After cyclicity, adjoints, rotations and Gauss' law & $637$ & $3{,}537$\\
        After supersymmetry & $90$ & $465$\\
        After localization and reducing the products & $85$ & $456$\\
        \bottomrule
    \end{tabular}
    \caption{Variables in the Ward identities, including the empty trace. Level $8+$ adds the six-fermion moments to those through level eight. The last line includes $q$ and uses $D_2,D_4,D_6$ at level seven and also $D_8$ at level $8+$.}
    \label{tab:ward-counts}
\end{table}

Initially each distinct product in~\eqref{eqn:ward-cyclic} has its own variable. Supersymmetry at level $8+$ gives the largest system, $570{,}542$ equations in $3{,}537$ variables.\footnote{We normalize the nonzero rows of the matrix of these equations to unit length and then do the same for the columns. Calling the resulting matrix $R$, we keep the eigenvectors of $R^{\mathsf T}R$ with eigenvalue below $10^{-10}$. At $\mu=2,1,0.5$ the first 465 eigenvalues are smaller than $10^{-14}$ in absolute value and the next is larger than $0.035$.} Finally we impose localization and express the products in terms of $1,s,q$.

At level $8+$ we fix the five inputs $s$, $C_{66}$, $C_{63}$, $m(X^4)$ and $m(T^4)$ as in \S\ref{ssec:recipe}. Fixing the empty trace to one and $q$ to $s^2$ leaves $456-5-1-1=449$ variables.

In particular this fixes the four-boson moments. For distinct matrices $U,V$ in multiplets of dimensions $d,e$, let $A=m(U^2V^2)$ and $B=m(UVUV)$. We know $A-B=C_{de}$ by~\eqref{eqn:ward-cubic-solution}. The other combination is
\be
    2A+B=\begin{cases}
        m(U^4) & d=e,\\
        \big(m(X^4)+m(T^4)-D_4\big)/2 & d\neq e .
    \end{cases}
    \label{eqn:ward-four-bosons}
\ee
The first line follows by rotating $U$ to $(U+V)/\sqrt{2}$ and the second from~\eqref{eqn:protected-moments}. Rotational invariance then gives the whole four-point function.

\paragraph{Positivity.}\label{par:ward-positivity}
For a first example involving momenta, take the two words $X^i,\Pi^i$. Projecting the variation of $\Pi^i\psi_\beta$ onto $\gamma^i$ gives the momentum squared $p_d=m((P^i)^2)$ in each multiplet,
\be
    p_3=2\omega^2s+4(C_{66}+C_{63}),\qquad
    p_6=\omega^2s+2C_{66}+6C_{63}.
    \label{eqn:ward-kinetic}
\ee
Indeed $m([X^j,\psi_\alpha]\psi_\beta)=(F_j+F_j^{\mathsf T})_{\alpha\beta}$, so each $j\neq i$ contributes $-2h_e$ to $p_d$, with $e$ the dimension of the multiplet containing $j$. Since $(\Pi^i)^\dagger=-\Pi^i$, it follows from~\eqref{eqn:ward-xpsi} and positivity that
\be
    \begin{pmatrix}v_i&-1/2\\-1/2&p_d\end{pmatrix}\succeq0,\qquad
    rp_3\geq\frac14,\qquad sp_6\geq\frac14 .
    \label{eqn:ward-uncertainty}
\ee
Both inequalities are saturated in the free theory. At $\mu=2$ our estimates give $0.31710(36)$ and $0.45930(58)$ for the two products, and at $\mu=0.1$ they give $0.4098(43)$ and $0.4624(46)$. These numbers are already fixed before we impose positivity, since~\eqref{eqn:ward-kinetic} only involves quantities we hold fixed in the fit.

The $195{,}373$ traces in table~\ref{tab:ward-counts} include momenta and enter the identities for the Gram matrix entries $M_{ij}=m(w_i^\dagger w_j)$. We now count the open words $w_i$ labeling the rows and columns.

At level $8+$ we take all open words through level four. The coefficient of $z^{2\ell}$ in
\be
    \frac{1}{1-9z^2-16z^3-9z^4}
    \label{eqn:ward-word-count}
\ee
counts the words at level $\ell$ since we can append any of nine coordinates, sixteen fermions or nine momenta. Through level four we get $21{,}468$ words including the identity. Adding $16^3$ three-fermion words of level $9/2$ gives $25{,}564$. Their overlaps with words of even fermion parity vanish and all other words of odd parity have level at most $7/2$. Thus only pairs of three-fermion words require level nine.

For each highest weight $\Lambda$ take a basis $W_{\Lambda a}$ of the linear combinations of words of weight $\Lambda$ annihilated by all four simple raising operators. If there are $n_\Lambda$ such basis vectors we need only impose
\be
    M^\Lambda_{ab}=m(W_{\Lambda a}^\dagger W_{\Lambda b}),\qquad
    M^\Lambda\succeq0,\qquad a,b=1,\ldots,n_\Lambda .
    \label{eqn:ward-blocks}
\ee
By Schur's lemma this block occurs $\dim\Lambda$ times. For example, $X^i,\Pi^i$ for a triplet direction belong to a block of size 62 repeated three times. All copies of the triplet can mix within the block, regardless of level or fermion number.

Altogether there are 52 blocks with $\sum_\Lambda n_\Lambda\dim\Lambda=25{,}564$. The singlet, triplet and sextet blocks have sizes 39, 62 and 50. Gauss' law accounts for a common null vector in the first and two in each of the others. The corresponding operators are
\be
    \mathcal G,\qquad X^i\mathcal G,\qquad \mathcal G X^i-X^i .
    \label{eqn:ward-null}
\ee
For the last one, commuting $\mathcal G$ through $X^i$ and acting on the vacuum leaves $-\mathbf 1\,\Tr X^i/N$, whose norm squared vanishes in the planar limit by factorization. After removing these null vectors the three sizes are 38, 60 and 48. The largest block is the $(\mathbf 3,\mathbf 6)$ of size 70.

\begin{table}[htbp]
    \centering
    \begin{tabular}{@{}crrrr@{}}
        \toprule
        Representation & Size & Negative & Equalities only & With positivity\\
        \midrule
        $(\mathbf 1,\mathbf 1)$ & $38$ & $2$ & $-1.51\times10^{-3}$ & $2.00\times10^{-7}$\\
        $(\mathbf 3,\mathbf 1)$ & $60$ & $2$ & $-7.11\times10^{-4}$ & $2.00\times10^{-7}$\\
        $(\mathbf 1,\mathbf 6)$ & $48$ & $1$ & $-1.69\times10^{-5}$ & $4.59\times10^{-4}$\\
        \bottomrule
    \end{tabular}
    \caption{The three blocks with negative eigenvalues after fitting the identities alone at $\mu=0.1$ in our preferred resummation. For each $SU(2)\times SU(4)$ representation we give the size of the reduced block and the number of its negative eigenvalues. The last two columns give its smallest eigenvalue before and after imposing positivity.}
    \label{tab:ward-blocks}
\end{table}

After fitting the identities alone, all 52 blocks are positive semidefinite at $\mu=2$. At $\mu=1$ and $0.5$ only the singlet has a negative eigenvalue, one at each mass. At $\mu=0.1$ five eigenvalues in three blocks are negative (table~\ref{tab:ward-blocks}). Imposing positivity on all blocks together moves the sextet well above the $2\times10^{-7}$ cutoff of Appendix~\ref{app:resummation}. Only the singlet and triplet reach it.

Normalization affects the eigenvalues but preserves the number of negative ones. We choose the coefficient vectors of the $W_{\Lambda a}$ in the open-word basis to be orthonormal in the usual Euclidean inner product. We write each block as $\sum_k z_k M_k$ in the $456$ variables of table~\ref{tab:ward-counts}, before fixing the inputs.\footnote{For this normalization we use $r$ and its square in place of $s$ and $q$. For example, the square of $r$ is represented by $q-2D_2s+D_2^2m(\mathbf 1)$.} We rescale row and column $a$ by $(\sum_{b,k}|(M_k)_{ab}|^2)^{-1/4}$, omitting zero rows, and project out the common kernel of the rescaled $M_k$.

\paragraph{A bound independent of the resummation.}\label{par:ward-bound}
For the bound on $C_{66}/s^2$ in~\eqref{eqn:sextet-bootstrap-bound} we leave the five inputs free and use only $D_2,D_4,D_6$ from localization. At level seven the $5{,}727$ open words through level $7/2$ give 31 blocks, the largest of size 27. Now $s^2$ appears both in~\eqref{eqn:ward-product-example} and in the denominator of the ratio.

Rescale all moments by $h>0$, so $m(\mathbf 1)=h$ and $r=s-D_2 h$. Products scale as $h^2$, so we divide them by $h$ to make them scale like single moments. Thus $q$ now represents $s^2/h$ and $rs/h=q-D_2s$. We relax $hq=s^2$ to $hq\geq s^2$ with $h,q\geq0$, or equivalently
\be
    \begin{pmatrix}h&s\\s&q\end{pmatrix}\succeq0 .
    \label{eqn:ward-lift}
\ee
All 32 matrix inequalities are now linear and homogeneous. Dividing any physical solution with $h=1$ by $s^2$ gives a feasible point with $q=1$ and $C_{66}$ equal to the original ratio. Maximizing $C_{66}$ at $q=1$ therefore bounds that ratio from above even though the relaxation allows violations of factorization.

One can check such a bound without finding the maximum. It suffices to give positive semidefinite matrices $Z_a$ such that, identically in the 85 variables,
\be
    bq-C_{66}=\sum_{a=1}^{32}\Tr\big(Z_a M_a\big),
    \label{eqn:ward-dual}
\ee
where $M_a$ includes~\eqref{eqn:ward-lift}. Each term on the right is nonnegative for any allowed set of moments. We find, rounding upwards,
\be
    \frac{C_{66}}{s^2}\ \lesssim\
    \begin{cases}
        0.89242 & \mu=2,\\
        0.93276 & \mu=1,\\
        0.99772 & \mu=0.5 .
    \end{cases}
    \label{eqn:ward-ratio-bounds}
\ee
We checked~\eqref{eqn:ward-dual} treating the entries of the reduced numerical matrices as exact rational numbers.\footnote{Let $A$ map the 85 variables to the entries of all 32 matrices, and $e$ be the vector of residual coefficients in~\eqref{eqn:ward-dual}. We checked that the smallest singular value of $A$ exceeds $1/2$ and that the smallest eigenvalue of every $Z_a$ exceeds $2^{-31}$. The correction $A(A^{\mathsf T}A)^{-1}e$ to the entries of the $Z_a$ has norm at most $2\|e\|<2^{-31}$, so we can satisfy the equality exactly while preserving positivity.} Both the reduction of the identities and the localization inputs were numerical, so the last few digits of~\eqref{eqn:ward-ratio-bounds} are approximate.

\paragraph{Bounds on an eight-letter moment.}\label{par:ward-eight}
To bound $\chi(Q)$ in~\eqref{eqn:fermion-eight-spinor}, take the seven operators
\be
    [\psi]_+,\quad [\mathcal T\psi]_+,\quad [\mathcal S\psi]_+,\quad
    [\mathcal T^2\psi]_+,\quad [\mathcal T\mathcal S\psi]_+,\quad
    [\mathcal S\mathcal T\psi]_+,\quad [\mathcal S^2\psi]_+
    \label{eqn:fermion-short-spinors}
\ee
and set $O_1,\ldots,O_7$ equal to these operators in order, with $O_8=Q$. In $P_{ab}=m(O_a^\dagger O_b)$ and $R_{ab}=m(O_b O_a^\dagger)$ only $P_{88}$ and $R_{88}$ are unknown. Their sum $g=P_{88}+R_{88}$ follows from~\eqref{eqn:fermion-legs}.

Let $P_0,R_0$ be the first $7\times7$ blocks and $p,q$ the first seven entries of the respective last columns. Projecting $Q$ onto the shorter operators in each inner product gives $P_{88}\geq p^\dagger P_0^{-1}p$ and $R_{88}\geq q^\dagger R_0^{-1}q$. Since $\chi(Q)=2P_{88}/g-1=1-2R_{88}/g$, we obtain
\be
    \frac{2p^\dagger P_0^{-1}p}{g}-1
    \ \leq\ \chi(Q)\ \leq\
    1-\frac{2q^\dagger R_0^{-1}q}{g}.
    \label{eqn:fermion-eight-bound}
\ee

Since the prediction with $I_8=0$ and the upper bound depend on the same shorter moments, we subtract the bound from the prediction in each resummation before estimating the error.

To estimate $m(fU F V)$ by projection, take bosonic words $U,V$ and a fermion creation or annihilation operator $F$. Recall that $\mathcal B(A F B)=m(fA F B)-m(A F B f)$. The sum of these two moments is $\delta_{F,f^\dagger}m(A)m(B)$ by~\eqref{eqn:ward-cyclic}. Expanding $U,V$ in the orthonormal bosonic polynomials $A,B$ of \S\ref{ssec:strong-coupling-fermions} gives
\be
    2m(fU F V)-\delta_{F,f^\dagger}m(U)m(V)
    =\sum_{A,B}m(A^\dagger U)m(B^\dagger V)\,\mathcal B(A F B).
    \label{eqn:fermion-eight-projection}
\ee
In the estimate we keep terms with $\deg A+\deg B\leq4$ and omit overlaps requiring more than eight bosons.

\section{The localization saddle at negative coupling}\label{app:negative-coupling}

We derive the results of \S\ref{ssec:analytic-bmn} by varying the endpoint $a$ until the density touches its image at $a=1/2$. We follow the change at the edge and show why the leading logarithms cancel in the first derivatives of the moments.

\paragraph{The saddle at fixed endpoint.}\label{par:negative-saddle}

At positive $x$ let $G(q)=\langle(q-q')^{-1}\rangle$ be the resolvent of the unit-normalized distribution and $\widehat G$ its principal value. To compare with eq.~(7.1) of~\cite{Kazakov:1998KP}, set $\beta=\gamma=1/2$ and identify their eigenvalue with $q/2$, so their resolvent is $F(u)=2G(2u)$. With $x=8g_{\rm KKN}^2$ we obtain
\be
    \frac{2q}{x}=\widehat G(q)-G(q+i)-G(q-i)+\frac12\big[G(q+2i)+G(q-2i)\big].
    \label{eqn:negative-resolvent}
\ee
This is precisely our planar saddle equation~\eqref{eqn:implementation-saddle}. The negative coupling calculation in \S6 of~\cite{Kazakov:1998KP} concerns the four-dimensional reduction, where the shifts by $\pm i$ have half the relative weight and the shifts by $\pm2i$ are absent.

Continuing to $x=-\tau$ and $q=iy$ gives~\eqref{eqn:bmn-continued-saddle} with $\int\sigma\,dy=\tau$. To isolate all three poles at $v=0,\pm1$ at once we write
\be
    K(v)=\frac{\pi}{\sin(\pi v)}+H(v),\qquad
    w=\sin(\pi y),\qquad b=\sin^2(\pi a).
    \label{eqn:negative-split}
\ee
The remainder $H$ is analytic on $[-1,1]$. Averaging the first term at $y'$ and $-y'$ gives $\pi w\cos(\pi y')/(w^2-w'^2)$ with $w'=\sin(\pi y')$. Thus for an even density, writing $g(w)=\sigma(y)$,
\be
    \operatorname{P.V.}\!\int_{-a}^a dy'\,\frac{\pi\sigma(y')}{\sin\pi(y-y')}
    =\operatorname{P.V.}\!\int_{-\sqrt b}^{\sqrt b}dw'\,\frac{g(w')}{w-w'} .
    \label{eqn:bmn-sine-transform}
\ee
Since $g(w)=\sigma(\arcsin(w)/\pi)$, we still need the Jacobian $dy/dw$ in the moments.

To compute $dM_{2j}/d\tau$ we replace $2y$ in~\eqref{eqn:bmn-continued-saddle} by $2f_j(y)$ with $f_j(y)=y^{2j+1}/(2j+1)$. Call the solution $\sigma_j$, so $\sigma_0=\sigma$. We chose these forces because $f'_j(y)=y^{2j}$, the weight in the moment $M_{2j}$. This lets us express its derivative in terms of just two solutions, $\sigma_0$ and $\sigma_j$, in~\eqref{eqn:bmn-moment-response}.

Moving the term involving $H$ to the left gives a one-matrix saddle with effective force $2F_j$,
\be
    F_j(y)=f_j(y)-\frac12\int_{-a}^a H(y-y')\sigma_j(y')\,dy'.
    \label{eqn:bmn-regular-force}
\ee

First hold the force fixed. For any odd $F$, let $g_b$ vanish at both endpoints and solve~\eqref{eqn:bmn-sine-transform} with the integral set equal to $2F(\arcsin(w)/\pi)$. Its Cauchy transform is
\be
    \int_{-\sqrt b}^{\sqrt b}\frac{g_b(w)\,dw}{\zeta-w}
    =\frac{\sqrt{\zeta^2-b}}{\pi}
      \int_{-\sqrt b}^{\sqrt b}
      \frac{2F(\arcsin(w)/\pi)\,dw}{(\zeta-w)\sqrt{b-w^2}} .
    \label{eqn:negative-cauchy}
\ee
Choose the square root to behave as $\zeta$ at infinity. The average of the limits from above and below the cut gives the required force. At infinity the constant term vanishes by oddness. Integrating the coefficient of $1/\zeta$ by parts gives
\be
    \int_{-\sqrt b}^{\sqrt b}g_b(w)\,dw
    =\frac{2}{\pi^2}\int_{-\sqrt b}^{\sqrt b}dw\,\sqrt{b-w^2}\,
        \frac{F'(\arcsin(w)/\pi)}{\sqrt{1-w^2}} .
    \label{eqn:negative-gmass}
\ee
At fixed $F$ the average across the cut is independent of $b$. The Cauchy transform of $\partial_b g_b$ is therefore proportional to $1/\sqrt{\zeta^2-b}$, since multiplying by $\sqrt{\zeta^2-b}$ removes the cut and leaves a bounded function at infinity. Differentiating~\eqref{eqn:negative-gmass} fixes the normalization,
\be
    \left.\frac{\partial g_b(w)}{\partial b}\right|_F
    =\frac{J(b;F)}{\pi^3\sqrt{b-w^2}},\qquad
    J(b;F)=\int_{-\sqrt b}^{\sqrt b}\frac{F'(\arcsin(w)/\pi)\,dw}{\sqrt{(b-w^2)(1-w^2)}} .
    \label{eqn:bmn-endpoint-response}
\ee
At fixed $w$ the density vanishes when $b=w^2$. Integrating from this endpoint gives
\be
    \sigma_j(y)=\frac{1}{\pi^3}\int_{w^2}^{b}\frac{J(s;F_j)}{\sqrt{s-w^2}}\,ds.
    \label{eqn:negative-density}
\ee
Throughout this integral we hold $F_j$ fixed at its value for the final endpoint $b$.

\paragraph{Varying the coupling.}\label{par:negative-response}

When the coupling varies, $F_j$ changes along with $b$. Write $P_{ij}=\int dy\, f_i'(y)\sigma_j(y)$, so $P_{i0}=M_{2i}$ and $P_{00}=\tau$. Call the same integrals with $H$ set to zero $B_{ij}$. In this case the forces are fixed. Changing variables to $w$ and using~\eqref{eqn:bmn-endpoint-response} gives
\be
    \frac{dB_{ij}}{db}=\frac{J(b;f_i)J(b;f_j)}{\pi^4},\qquad B_{ij}(0)=0.
    \label{eqn:negative-bare}
\ee
One factor of $J$ comes from varying the density and the other from integrating it against $f_i'$.

Write $H(v)=\sum_{k\geq1}h_k v^{2k-1}$. Keeping the even part in $y'$ gives
\be
    \frac{H(y-y')+H(y+y')}{4}
    =\sum_{i,j\geq0}L_{ij} f_i(y) f_j'(y'),\qquad
    L_{ij}=\frac{(2i+2j+1)!}{2(2i)!(2j)!}h_{i+j+1}.
    \label{eqn:negative-L}
\ee
Thus $L$ is symmetric. If $F_j=\sum_i f_i C_{ij}$, linearity and~\eqref{eqn:bmn-regular-force} give $P=BC$ and $C=1-LP$. It follows that
\be
    C=(1+LB)^{-1},\qquad
    \frac{dP}{db}=(1+BL)^{-1}\frac{dB}{db}(1+LB)^{-1}
                =C^{\mathsf T}\frac{dB}{db}C .
    \label{eqn:negative-dressed}
\ee
The two factors of $C$ replace $f_i,f_j$ in~\eqref{eqn:negative-bare} by $F_i,F_j$. Reading off the first column and writing $J_j=J(b;F_j)$ gives
\be
    \frac{d\tau}{db}=\frac{J_0^2}{\pi^4},\qquad
    \frac{dM_{2p}}{db}=\frac{J_0 J_p}{\pi^4},\qquad
    \frac{dM_{2p}}{d\tau}=\frac{J_p}{J_0}.
    \label{eqn:bmn-moment-response}
\ee

It remains to check that the inverse in~\eqref{eqn:negative-dressed} exists all the way to contact. The partial fraction expansion of $\pi/\sin(\pi v)$ gives
\be
    h_k=4^{-k}-2\big(3^{-2k}-4^{-2k}+5^{-2k}-\cdots\big),\qquad 0<h_k<4^{-k}.
    \label{eqn:negative-h}
\ee
In the basis $\tilde f_i=4^i f_i$ we have $|\tilde f_i'|\leq1$ throughout the interval. The entries of $\tilde L$ are nonnegative and sum to at most $\frac12\sum_{k\geq1}(2k-1)4^{-k}=5/18$, as we see by differentiating~\eqref{eqn:negative-L} with respect to $y$ at $y=y'=1/2$. Putting $w=\sqrt{s}\cos\theta$ and applying Cauchy--Schwarz gives
\be
    |J(s;\tilde f_i)|^2\leq J(s;f_0)^2
    \leq\pi\int_0^\pi\frac{d\theta}{1-s\cos^2\theta}
    =\frac{\pi^2}{\sqrt{1-s}} .
    \label{eqn:negative-J-bound}
\ee
Thus $|\tilde B_{ij}|\leq 2/\pi^2$ by~\eqref{eqn:negative-bare}, and the largest absolute column sum of $\tilde L\tilde B$ is at most $5/(9\pi^2)$. The geometric series for the inverse converges even at contact. The coefficients of $F_0$ differ from those of $f_0$ by less than $0.06$ in total absolute value, so $F'_0>0$. Hence the density is positive in the interior and $\tau$ increases strictly with $b$.

Since $\arcsin w$ has nonnegative Taylor coefficients, the bounds on $\tilde B$ hold for $|b|<1$ with $|b|$ in place of $b$. The moments are therefore analytic and we can invert $\tau(b)$ for $0<b<1$ by~\eqref{eqn:bmn-moment-response}.

To exclude a closer complex singularity, put $x=-\tau$ in~\eqref{eqn:implementation-protected-recursion}. The Taylor coefficients of $1-t(-\tau)$ are then nonnegative. By Pringsheim's theorem a finite radius of convergence requires a singularity at that radius on the positive real $\tau$ axis. It suffices to exhibit the singularity at $\tau=\rho$.

\paragraph{The critical density.}\label{par:negative-density}

Let $\delta=1-b$, $\ell=\log(1/\delta)$ and denote the force at contact by $F_j^\star$. Integrating~\eqref{eqn:negative-J-bound} from $b$ to $1$ bounds the change in $\tilde B_{ij}$ by $O(\sqrt\delta)$ uniformly in $i,j$. The bound on the inverse then gives $F'_j-(F_j^\star)'=O(\sqrt\delta)$ uniformly in $y$ for fixed $j$. We can therefore use $F_j^\star$ even for the finite part of $J_j$.

Set $c_j=(F_j^\star)'(1/2)$. Subtracting this constant from the numerator of $J_j$ leaves an integral which converges at $b=1$. The part proportional to $c_j$ is $2c_j$ times the complete elliptic integral of the first kind with parameter $b$. Thus
\be
    J_j=c_j\log\frac{16}{\delta}+r_j+o(1),\qquad
    r_j=2\int_0^{\pi/2}d\theta\,
    \frac{(F_j^\star)'(1/2-\theta/\pi)-c_j}{\sin\theta}.
    \label{eqn:negative-J-finite}
\ee
Let $d=a-|y|$ be the distance to the nearest edge. For fixed $a<1/2$ we have $b-w^2\simeq\pi\sin(2\pi a)d$ as $d\to0$. Replacing $J(s;F_0)$ by $J_0$ in~\eqref{eqn:negative-density} gives $\sigma(a-d)\sim 2J_0\sqrt{b-w^2}/\pi^3$. Combining $db/da=\pi\sin(2\pi a)$ with~\eqref{eqn:bmn-moment-response} proves~\eqref{eqn:bmn-edge-amplitude}. The square root coefficient vanishes at contact because $J_0$ grows only logarithmically. Writing $\epsilon=1/2-a$ and integrating~\eqref{eqn:bmn-moment-response} gives
\be
    \rho-\tau\sim\frac{c_0^2}{\pi^4}\delta\ell^2
    \sim\frac{4c_0^2}{\pi^2}\epsilon^2\log^2(1/\epsilon).
    \label{eqn:negative-gap}
\ee
This is the same dependence on the gap as in eqs.~(6.29)--(6.30) of~\cite{Eynard:1995More} for the $O(2)$ model. For the density compare eqs.~(4.3), (4.12) and \S4.2 of~\cite{Kostov:1992Multicritical}, with $n=2$ and $m=1$.

At $a=1/2$ we have $1-w^2=\sin^2(\pi d)$. We must now keep the logarithm \emph{inside} the integral in~\eqref{eqn:negative-density}. Putting $s=w^2+(1-w^2)u^2$ and using $\int_0^1du\,\log(1-u^2)=2\log 2-2$ gives
\be
    \sigma(1/2-d)=\frac{4c_0}{\pi^2}\,d\log\!\left(\frac{2e^{1+r_0/(2c_0)}}{\pi d}\right)+o(d)
    \simeq 0.399801\,d\log\!\left(\frac{1.74281}{d}\right).
    \label{eqn:bmn-critical-density}
\ee
At large $p$, $(y/a)^{2p}$ samples a region of width $a/(2p)$ near each endpoint. Thus $M_{2p}/(\tau a^{2p})$ falls as $p^{-3/2}$ at fixed $a<1/2$ and as $p^{-2}\log p$ at contact.

\paragraph{The branch point of the protected moments.}\label{par:negative-moments}

The leading logarithms of~\eqref{eqn:negative-J-finite} cancel in $J_p/J_0$. Keeping the finite parts in~\eqref{eqn:bmn-moment-response} gives
\be
    \frac{dM_{2p}}{d\tau}=v_p+\frac{w_p}{\ell}+o(1/\ell),\qquad
    v_p=\frac{c_p}{c_0},\qquad w_p=\frac{r_p-v_p r_0}{c_0}.
    \label{eqn:bmn-endpoint-logs}
\ee
For $z=(\rho-\tau)/\rho$, \eqref{eqn:negative-gap} gives $\ell=\log(1/z)+O(\log\log(1/z))$. Integrating~\eqref{eqn:bmn-endpoint-logs} and expanding the denominator in $\mathcal D_p=(2\mu/3)^p D_{2p}=4^p M_{2p}/\tau^{p+1}$ (Appendix~\ref{app:resummation}) gives, with $\mathcal D_p^\star=\mathcal D_p(-\rho)$,
\be
    \mathcal D_p=\mathcal D_p^\star+
    \left[(p+1)\mathcal D_p^\star-\left(\frac4\rho\right)^p v_p\right]z
    -\left(\frac4\rho\right)^p w_p\,\frac{z}{\log(1/z)}
    +o\!\left(\frac{z}{\log(1/z)}\right).
    \label{eqn:negative-all-moments}
\ee

For the second and fourth moments we need only $j=0,1,2$. At $x=-\rho$ we find
\be
\begin{array}{c|rrr}
    j & M_{2j}(-\rho) & c_j & r_j\\ \hline
    0 & 0.17095782871 & 0.986469252 & 0.013966317\\
    1 & 0.00964917519 & 0.249194581 & -0.851686697\\
    2 & 0.00112053587 & 0.062403628 & -0.288735890
\end{array}
\label{eqn:negative-numbers}
\ee
We obtained these numbers by integrating~\eqref{eqn:negative-bare} and using~\eqref{eqn:negative-dressed}. As an independent check we expanded $\sigma_j(a\cos\theta)$ in $\sin((2k+1)\theta)$ and imposed the saddle equation at $\theta_l=(l+1/2)\pi/(2m)$, with $k,l=0,\ldots,m-1$. Increasing $m$ from $512$ to $1{,}024$ changed $\rho$ by less than $6\times10^{-12}$. The circles in Fig.~\ref{fig:bmn-negative-edge} show this direct solution of~\eqref{eqn:bmn-continued-saddle} with $1{,}024$ modes.

For $p=1$ we have $w_1\simeq-0.866945$, so the coefficient of $z/\log(1/z)$ in $1-t$ is nonzero. This gives~\eqref{eqn:bmn-protected-branch} and completes the argument for the radius of convergence. To compute the derivatives in Fig.~\ref{fig:bmn-branch}, set $R=J_1/J_0$. Then
\be
    t'(x)=\frac{4}{\tau^2}\left(R-\frac{2M_2}{\tau}\right),\qquad
    -t''(x)=\frac{4}{\tau^2}\left(\frac{dR}{d\tau}-\frac{4R}{\tau}+\frac{6M_2}{\tau^2}\right).
    \label{eqn:negative-derivatives}
\ee
When differentiating $R$ with respect to $b$ we can hold both effective forces fixed. Indeed the row vector of $J_i$'s is $jC$ with $j_i=J(b;f_i)$. Since $C'=-CLB'C$ and $B'=j^{\mathsf T}j/\pi^4$, $jC'$ is proportional to $jC$ and drops out of the ratio.

We differentiate the integrals at fixed $\theta$ and divide by $d\tau/db$. The elliptic integral contributes $c_i/\delta$ to leading order. After the endpoint subtraction the remaining integrand is smooth in $\sqrt{1-b\cos^2\theta}$ near $\theta=0$, so differentiating it gives at most a logarithm after integration. Thus $dR/db\sim-w_1/(\delta\ell^2)$ and
\be
    -t''(x)\sim\frac{20.2844\ldots}{\rho^2 z\log^2(1/z)}.
    \label{eqn:negative-curvature}
\ee

Finally, for $p=2$ we obtain
\be
    (2\mu/3)^2D_4
    =3.58821\ldots-23.8666\ldots\,z+160.7259\ldots\,\frac{z}{\log(1/z)}\big(1+o(1)\big).
    \label{eqn:discussion-fourth-moment}
\ee
If this moment were analytic in $t$, matching its linear term to~\eqref{eqn:bmn-protected-branch} would fix the coefficient of $z/\log(1/z)$ to $23.8666\times20.2844/3.269319\simeq148.08$. The excess $160.73-148.08$ survives the change of variables. Writing $h=t-t_\star\sim3.269319\,z$ and dividing by $(1-t)^2$ gives $A\simeq2.0575$, $B\simeq-1.070$ and $C\simeq(160.73-148.08)/(3.269319(1-t_\star)^2)\simeq2.22$ in~\eqref{eqn:bmn-negative-fourth-ratio}.

\section{Additional numerical results}\label{app:numerical-results}

\begin{figure}[p]
    \centering
    \includegraphics[width=.90\linewidth]{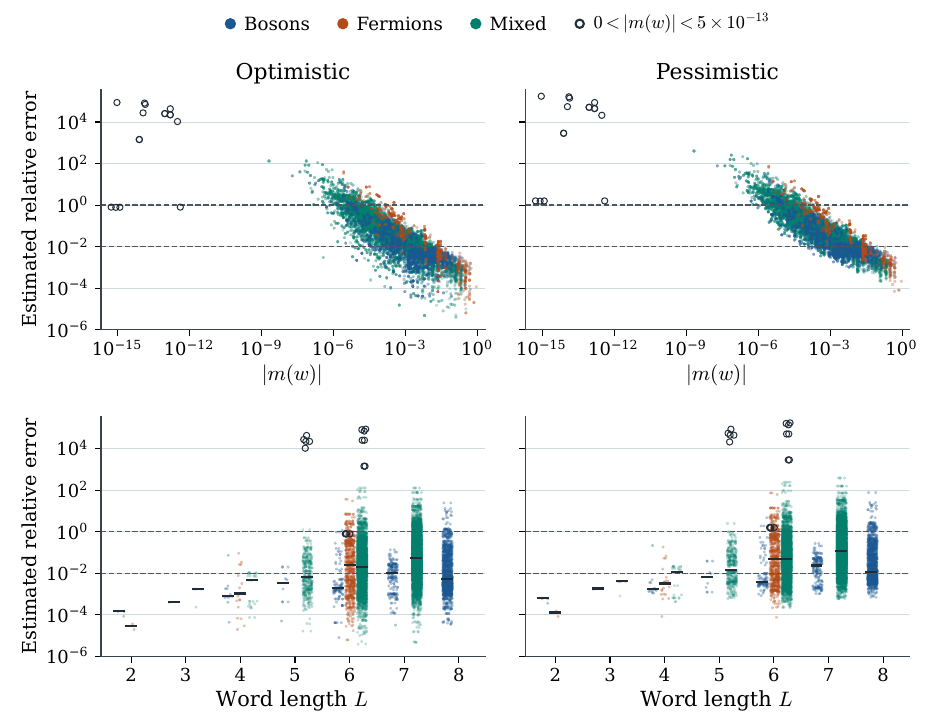}
    \caption{Estimated relative errors at $\mu=2$ for the $15{,}229$ words with nonzero fitted moment. The other $58$ vanish identically in the fit. Open circles mark the $16$ nonzero moments with $|m(w)|<5\times10^{-13}$, whose relative errors are sensitive to numerical precision. Dashed lines mark relative errors of $0.01$ and $1$. In the lower panels we group words by length and field content, spreading the points horizontally and marking each median in black.}
    \label{fig:bmn-moment-errors}
\end{figure}

\begin{figure}[p]
    \centering
    \includegraphics[width=.90\linewidth]{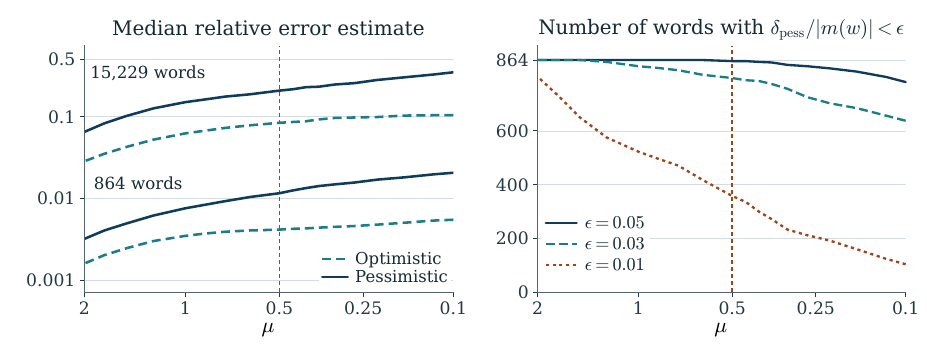}
    \caption{Left, median relative errors for all $15{,}229$ nonzero moments in Fig.~\ref{fig:bmn-moment-errors} and for the $864$ selected at $\mu=2$. Right, the number of selected words with pessimistic relative error below $\epsilon$. We join the results at $18$ masses from $\mu=2$ to $0.1$. The vertical line marks $\mu=0.5$.}
    \label{fig:bmn-error-scan}
\end{figure}

\begin{figure}[!htp]
    \centering
    \includegraphics[width=\linewidth]{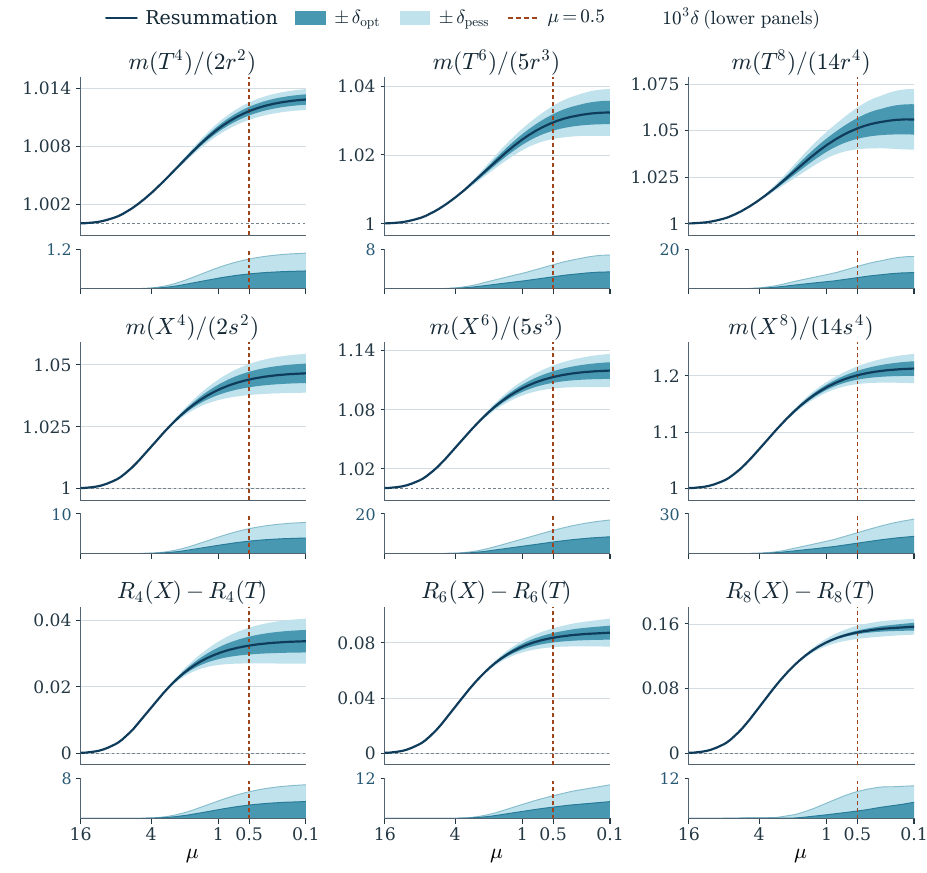}
    \caption{The ratios $R_{2p}$ of~\eqref{eqn:observable-normalized-powers} for one triplet and one sextet matrix, and their differences. At $\mu=0.1$ we find $R_8(T)=1.056(16)$ and $R_8(X)=1.213(26)$. The difference $0.1566(98)$ has a smaller estimated error than either ratio, though it is sensitive to the choice of expansion parameter (see \S\ref{ssec:ground-state-shape}).}
    \label{fig:scan-powers}
\end{figure}

\begin{figure}[p]
    \centering
    \includegraphics[width=\linewidth]{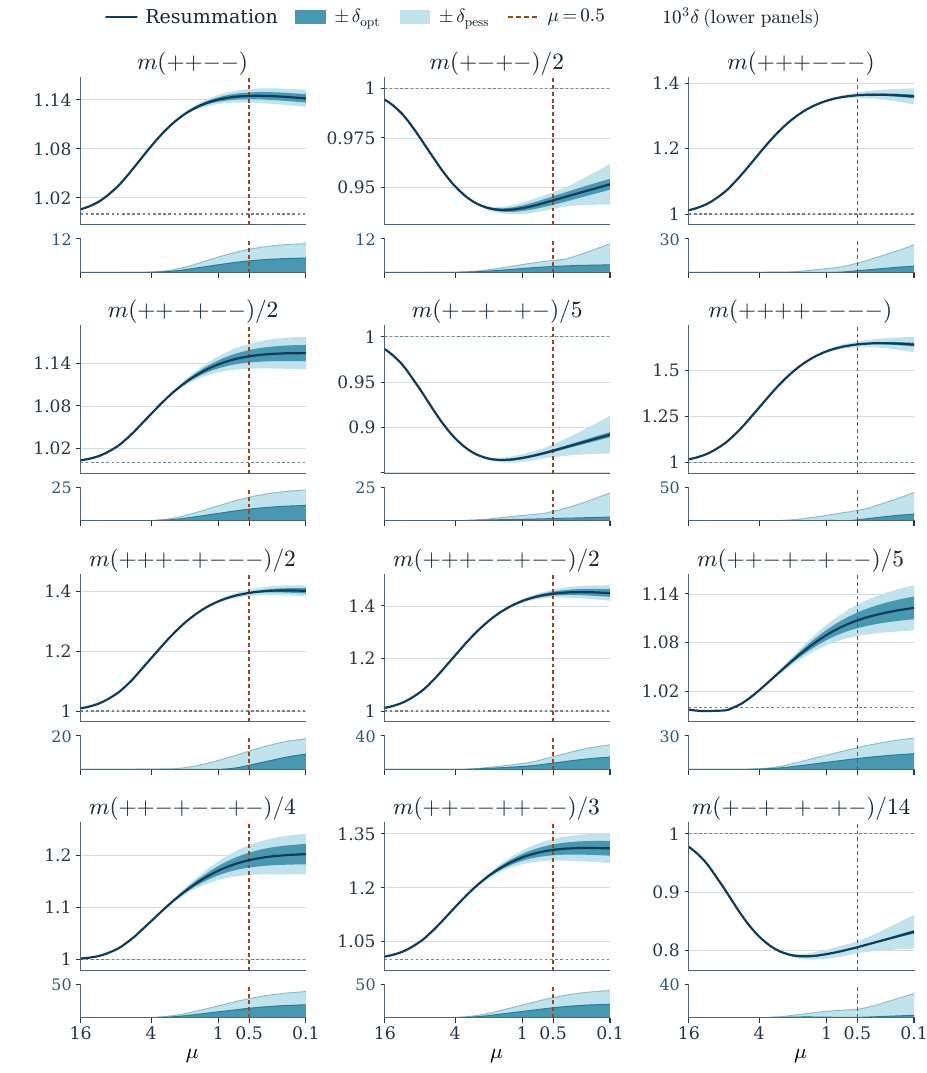}
    \caption{Orderings of equal numbers of $Z=(X+iY)/\sqrt{2s}$ and $Z^\dagger$, denoted by $+$ and $-$ respectively. Cyclic rotations and simultaneous interchange of all signs leave two inequivalent orderings at length four, three at length six and seven at length eight. Dividing by the number of non-crossing pairings of opposite signs makes all twelve curves start at one. At $\mu=0.1$ we find $m(Z^4(Z^\dagger)^4)=1.640(42)$ and $m((ZZ^\dagger)^4)/14=0.832(29)$.}
    \label{fig:scan-orderings}
\end{figure}

\begin{figure}[p]
    \centering
    \includegraphics[width=\linewidth]{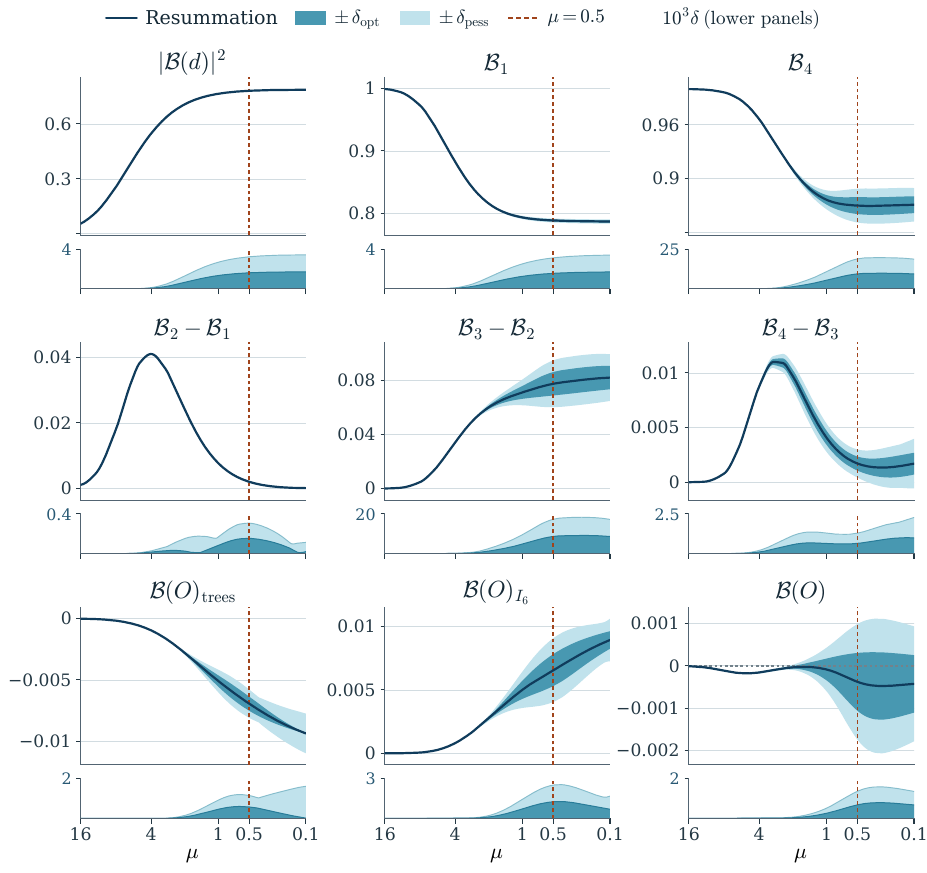}
    \caption{The cross polarizations of \S\ref{ssec:strong-coupling-fermions}. At $\mu=4$ the quadratic terms add $\mathcal B_2-\mathcal B_1=0.041009(27)$ and the cubic terms $\mathcal B_3-\mathcal B_2=0.03405(13)$. By $\mu=3$ the cubic terms contribute more. In the last row we take $O=A_T f^\dagger A_X$ with $A_U=(U^2-m(U^2))/\sqrt{m(U^4)-m(U^2)^2}$ for a triplet matrix $T$ and a sextet matrix $X$. Here $\mathcal B(O)$ is proportional to the single cumulant $\kappa(fT^2f^\dagger X^2)$. From left to right we plot the trees of shorter vertices, the irreducible vertex and their sum. At $\mu=0.1$ the first two give $-0.0094(16)$ and $+0.0089(17)$, leaving $-0.0004(14)$.}
    \label{fig:scan-polarization}
\end{figure}

\begin{figure}[p]
    \centering
    \includegraphics[width=\linewidth]{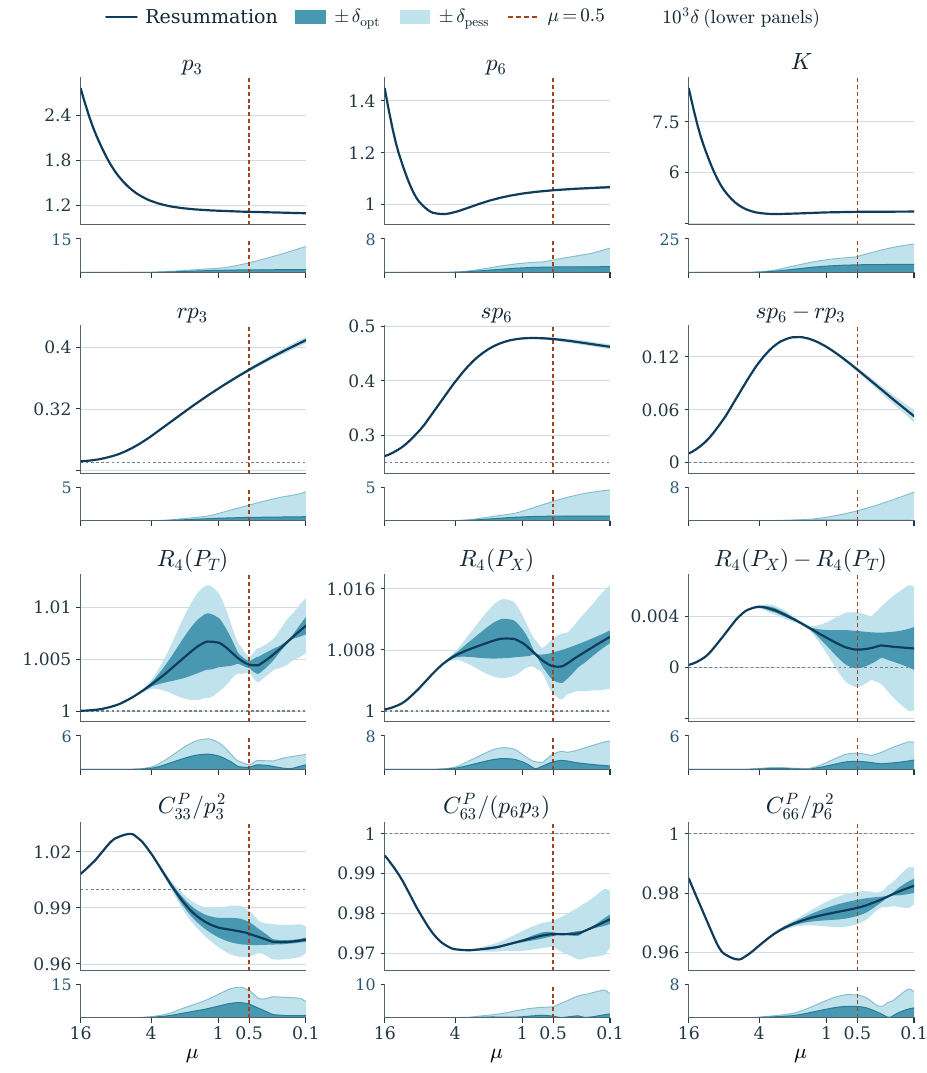}
    \caption{Momentum variances $p_3=m(P_T^2)$ and $p_6=m(P_X^2)$, the kinetic energy $K=(3p_3+6p_6)/2$ and the uncertainty products of~\eqref{eqn:ward-uncertainty}. Here we use~\eqref{eqn:ward-kinetic} after imposing the Ward identities, whereas in~\eqref{eqn:accuracy-energy-numbers} we resummed $K$ separately. In the last two rows we replace the coordinates in $R_4$ and $C_{ab}$ by their conjugate momenta, denoting the resulting squared commutators by $C^P_{ab}$.}
    \label{fig:scan-momenta}
\end{figure}

\begin{figure}[p]
    \centering
    \includegraphics[width=\linewidth]{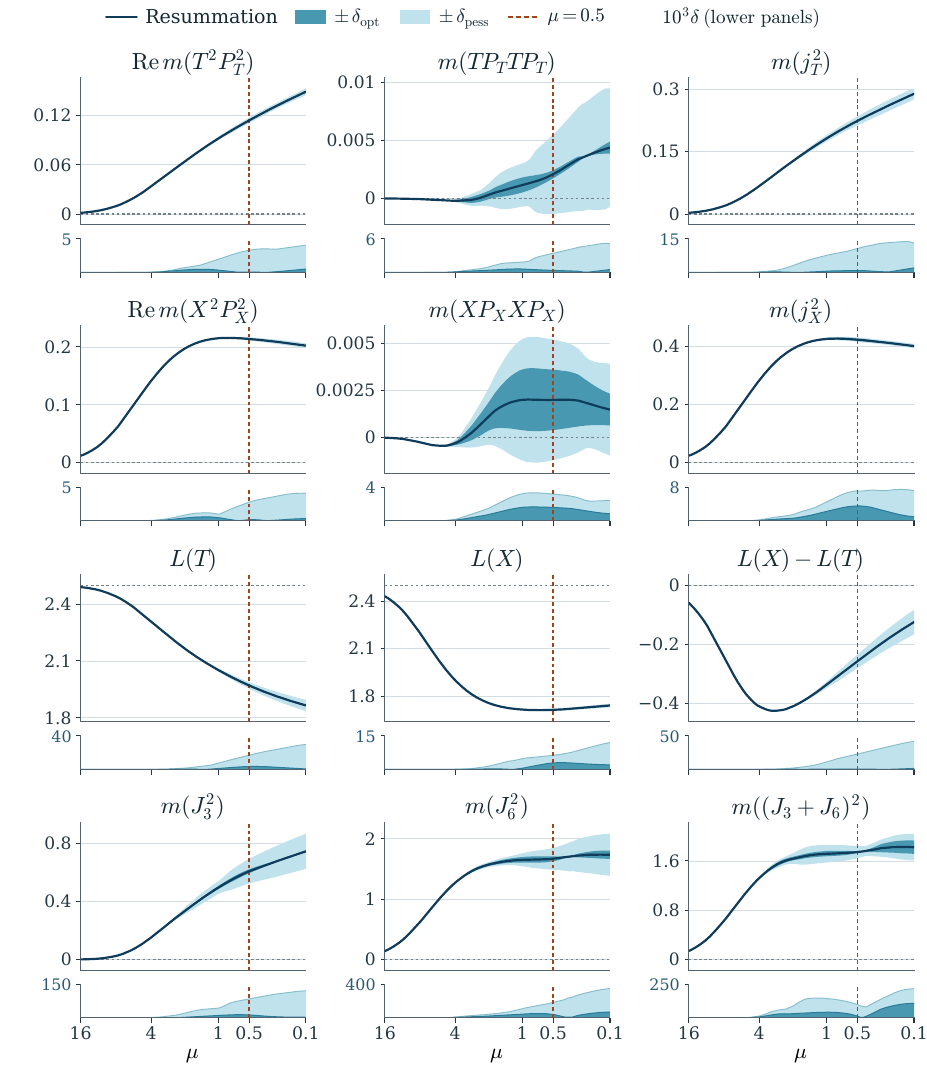}
    \caption{Two momentum insertions. In each of the first two rows we give the two orderings entering~\eqref{eqn:scan-momentum-charge} and twice their difference. In the third we plot $L(U)=m(P_U U^4 P_U)/(m(P_U^2)m(U^4))$. In the free theory $P_U$ acting on the vacuum is proportional to $U$ acting on the vacuum, so $L(U)=m(U^6)/(m(U^2)m(U^4))=5/2$. In the last row $J_3$ and $J_6$ are the sums of $j_U$ over the triplet and sextet respectively. By Gauss' law~\eqref{eqn:ward-gauss} the last panel gives $m(J_F^2)$ for the fermionic color charge $J_F=\sum_{\alpha=1}^{16}\psi_\alpha\psi_\alpha-8\,\mathbf 1$.}
    \label{fig:scan-mixed-momenta}
\end{figure}

We compare relative errors for all nonzero moments and for the $864$ words selected in \S\ref{ssec:single-trace-test} (Figs.~\ref{fig:bmn-moment-errors} and~\ref{fig:bmn-error-scan}). Figures~\ref{fig:scan-powers}--\ref{fig:scan-mixed-momenta} give further examples of bosonic moments, cross polarizations and moments with momentum insertions.

\paragraph{Relative errors after the fit.}\label{par:observable-errors}
We divide the errors of~\eqref{eqn:accuracy-errors} by the absolute value of the fitted moment. At $\mu=2$ we estimate a smaller absolute error for $M_{11}$ than for $M_{20}$ in~\eqref{eqn:observable-ordering}. Yet their relative errors are $0.018$ and $0.00073$ respectively, since the pairing makes $M_{20}$ about $95$ times as large.

At $\mu=2$ the median pessimistic relative error is $0.0032$ for the selected words and $0.0652$ for all $15{,}229$ nonzero moments. The $1{,}921$ moments with relative error above one all have magnitude below $10^{-3}$.

At $\mu=0.1$ the two medians rise to $0.021$ and $0.35$. Of the $864$ selected words, $782$ still have pessimistic relative errors below $0.05$. For $80$ of the $82$ exceptions the largest shift comes from varying $C_{66}-C_{33}$.

\paragraph{Fermionic moments.}\label{par:scan-fermions}
Consider the six-fermion moment of~\eqref{eqn:accuracy-positivity-examples} at $\mu=0.1$. In the notation of~\eqref{eqn:observable-species} the sequence $m_{\rm resum}\to m_{\rm eq}\to m_{\rm pos}$ is
\be
    m\big(f^2 h h^\dagger (f^\dagger)^2\big)\colon\qquad
    0.1300(42)\ \longrightarrow\ 0.1321(14)\ \longrightarrow\ 0.13165(87) .
    \label{eqn:scan-six-fermions}
\ee
The first arrow gives the shift on imposing the identities with the five inputs held fixed. The second gives the additional shift due to positivity. At both $\mu=0.5$ and $0.1$ the first shift is larger. The second hardly changes between the two masses, yet the final pessimistic error more than doubles.

Consider next $M_{pp}=m(fT^p f^\dagger T^p)$ in Fig.~\ref{fig:scan-positions}. A rotation by $\pi$ in the plane of a sextet direction and a triplet direction perpendicular to $T$ leaves $T$ fixed and interchanges $f$ and $f^\dagger$ up to a rotation of the spinor indices. In an $SO(9)$ invariant state, averaging over these indices and using~\eqref{eqn:ward-cyclic} would give $2M_{pp}=m(T^p)^2$.

There is a simpler reason to come close to these values even at finite $\mu$. In a non-crossing pairing, contracting $f$ with $f^\dagger$ leaves $p$ copies of $T$ on each side of the fermion line. For $p=1$ the two matrices cannot contract without crossing this line. For $p=2$ there is just one pairing on each side. Thus in this approximation
\be
    M_{11}=0,\qquad
    M_{22}=(1-n)r^2=\frac{r^2}{2}+\frac{\mu}{6}sr^2 .
    \label{eqn:scan-rotation}
\ee
At $\mu=0.1$ we find
\be
    \begin{aligned}
       M_{11}&=0.000205(75),\qquad M_{22}-r^2/2=0.00097(14),\\
       M_{22}-(1-n)r^2&=-0.00004(14).
    \end{aligned}
    \label{eqn:scan-rotation-numbers}
\ee
The small departure of $n$ from $1/2$ accounts for almost the entire difference $M_{22}-r^2/2$, since $(1/2-n)r^2=\mu sr^2/6=0.001015(18)$. The proximity of $M_{11}$ and $M_{22}$ to $0$ and $r^2/2$ therefore tells us little about the restoration of $SO(9)$.

\paragraph{Moments with momentum insertions.}\label{par:scan-momenta}

We obtain the moments in Figs.~\ref{fig:scan-momenta} and~\ref{fig:scan-mixed-momenta} from the same fits using the Ward identities of Appendix~\ref{app:ward-identities}. For distinct sextet matrices $X,Y$ and their conjugate momenta at $\mu=2$ we find
\be
    -\frac{m([X,Y]^2)}{2s^2}=0.7560(9),\qquad
    -\frac{m([P_X,P_Y]^2)}{2p_6^2}=0.9697(11) .
    \label{eqn:scan-momentum-commutators}
\ee
At $\mu=0.1$ we find $0.762(31)$ and $0.9824(62)$ respectively. Two independent Gaussian matrices give one. At both masses the momenta come much closer to this value than the coordinates.

For a matrix $U$ and its own conjugate momentum $P_U$ we have $m([U,P_U])=i$ at any coupling. Subtracting this contribution gives the part of the color charge coming from $U$,
\be
    j_U=\mathbf 1+i[U,P_U],\qquad
    m(j_U^2)=2\big(\operatorname{Re}m(U^2P_U^2)-m(UP_UUP_U)\big).
    \label{eqn:scan-momentum-charge}
\ee
Here we used $m(P_U U^2P_U)=\operatorname{Re}m(U^2P_U^2)+1/2$ from~\eqref{eqn:ward-cyclic}. Both orderings vanish in the free theory. At $\mu=2$ for $U=X$ we find $0.19783(89)$ and $0.0012(15)$ respectively, the latter consistent with zero. Taking the difference in each resummation gives $m(j_X^2)=0.3934(15)$, close to $0.4016(72)$ at $\mu=0.1$.

\paragraph{Reading Figs.~\ref{fig:scan-powers}--\ref{fig:scan-mixed-momenta}.}\label{par:scan-conventions}
We use the same $26$ masses from $\mu=16$ to $0.1$ as in Fig.~\ref{fig:scan-widths}. The vertical line marks $\mu=0.5$. The inner and outer bands show the optimistic and pessimistic errors of \S\ref{ssec:accuracy}. The narrow panels show both absolute errors multiplied by $10^3$.

Here and in \S\ref{ssec:ground-state-shape} we form differences and ratios within each resummation before estimating the errors. To keep the bands nested we interpolate the central value, $\delta_{\rm opt}$ and $\delta_{\rm pess}-2\delta_{\rm opt}$ separately using shape-preserving cubic Hermite interpolation in $\sinh^{-1}(2\sqrt{\mu})$. We have made no allowance for interpolation error.

\FloatBarrier

\nocite{Berenstein:2002BMN}
\bibliographystyle{JHEP}
\bibliography{refs}

\end{document}